\newif\ifdraft
\draftfalse

\ifdraft
\documentclass[acmsmall,screen, review, anonymous, nonacm]{acmart}
\else
\documentclass[acmsmall,screen]{acmart}
\fi

\usepackage{amsmath,amssymb,latexsym,amsthm,mathtools}
\usepackage{mathpartir} \usepackage{hyperref}
\usepackage[dvipsnames]{xcolor}
\usepackage{xspace}
\usepackage{dashrule} \usepackage{listings}
\usepackage{array}
\usepackage{subcaption}
\usepackage{cleveref}
\usepackage{multicol}
\usepackage{aliascnt}
\usepackage{stmaryrd}

\definecolor{hlcolor}{RGB}{240, 224, 240} \newcommand{\highlight}[1]{\colorbox{hlcolor}{\ensuremath{#1}}}

\usepackage{tikz}
\usetikzlibrary{arrows.meta, positioning, fit, calc}

\tikzset{
    executiongraph/.style={
        >=Stealth,
        node distance=1.2cm and 1.5cm
    },
    persisted/.style={
        draw=none,
        fill=hlcolor,
        rounded corners=2pt,
        inner sep=3pt,
        font=\sffamily
    },
    visible/.style={
        font=\sffamily
    },
    invisible/.style={
        font=\sffamily,
        text=gray
    },
    failed/.style={
        draw=BlueViolet,
        line width=0.8pt,
        rounded corners=2pt,
        dashed,
        inner sep=6pt
    },
    solidarrow/.style={->, shorten >=2pt, shorten <=2pt},
    rfarrow/.style={->, shorten >=2pt, shorten <=2pt, color=teal, dashed},
    tpoarrow/.style={->, dotted, color=red, line width=1pt, shorten >=2pt, shorten <=2pt},
    moarrow/.style={->, dotted, color=orange, line width=1pt, shorten >=2pt, shorten <=2pt},
}

\ifdraft
\newcommand{\zhilei}[1]{\color{blue} {ZLH: #1 :HZL} \color{black}}
\newcommand{\feihe}[1]{\color{red} {FH: #1 :HF} \color{black}}
\else
\newcommand{\zhilei}[1]{}
\newcommand{\feihe}[1]{}
\fi

\newcommand{\mathsc}[1]{\ensuremath{\normalfont\textsc{#1}}}

\theoremstyle{definition}
\newtheorem{theorem}{Theorem}[section]
\newaliascnt{lemma}{theorem}
\newtheorem{lemma}[lemma]{Lemma}
\aliascntresetthe{lemma}
\newaliascnt{proposition}{theorem}
\newtheorem{proposition}[proposition]{Proposition}
\aliascntresetthe{proposition}
\newaliascnt{corollary}{theorem}
\newtheorem{corollary}[corollary]{Corollary}
\aliascntresetthe{corollary}
\newaliascnt{definition}{theorem}
\newtheorem{definition}[definition]{Definition}
\aliascntresetthe{definition}
\newaliascnt{example}{theorem}
\newtheorem{example}[example]{Example}
\aliascntresetthe{example}

\crefname{theorem}{theorem}{theorems}
\Crefname{theorem}{Theorem}{Theorems}
\crefname{lemma}{lemma}{lemmas}
\Crefname{lemma}{Lemma}{Lemmas}
\crefname{proposition}{proposition}{propositions}
\Crefname{proposition}{Proposition}{Propositions}
\crefname{corollary}{corollary}{corollaries}
\Crefname{corollary}{Corollary}{Corollaries}
\crefname{definition}{definition}{definitions}
\Crefname{definition}{Definition}{Definitions}
\crefname{example}{example}{examples}
\Crefname{example}{Example}{Examples}

\newcommand{\CAS}{\ensuremath{\mathbf{CAS}}\xspace}
\newcommand{\FAA}{\ensuremath{\mathbf{FAA}}\xspace}
\newcommand{\IF}{\ensuremath{\mathbf{if}}\xspace}
\newcommand{\THEN}{\xspace\ensuremath{\mathbf{then}}\xspace}
\newcommand{\ELSE}{\xspace\ensuremath{\mathbf{else}}\xspace}
\newcommand{\WHILE}{\ensuremath{\mathbf{while}}\xspace}
\newcommand{\DO}{\ensuremath{\mathbf{do}}\xspace}
\newcommand{\FLUSH}{\ensuremath{\mathbf{flush}}\xspace}
\newcommand{\LOAD}{\ensuremath{\mathbf{load}}\xspace}
\newcommand{\STORE}{\ensuremath{\mathbf{store}}\xspace}
\newcommand{\MFENCE}{\ensuremath{\mathbf{mfence}}\xspace}

\newcommand{\po}{\ensuremath{\color{olive}\mathtt{po}\color{black}}\xspace}

\newcommand{\ppo}{\ensuremath{\color{gray}\mathtt{ppo}\color{black}}\xspace}
\newcommand{\rf}{\ensuremath{\color{teal}\mathtt{rf}\color{black}}\xspace}
\newcommand{\rfe}{\ensuremath{\color{teal}\mathtt{rf}\color{black}_{\external}}\xspace}
\newcommand{\mo}{\ensuremath{\color{orange}\mathtt{mo}\color{black}}\xspace}

\newcommand{\fr}{\ensuremath{\color{blue}\mathtt{fr}\color{black}}\xspace}
\newcommand{\tpo}{\ensuremath{\color{red}\mathtt{tpo}\color{black}}\xspace}

\newcommand{\external}{\ensuremath{\mathtt{e}}}

\newcommand{\writeE}{\ensuremath{\mathtt{W}}\xspace}
\newcommand{\readE}{\ensuremath{\mathtt{R}}\xspace}
\newcommand{\flushE}{\ensuremath{\mathtt{FL}}\xspace}
\newcommand{\fenceE}{\ensuremath{\mathtt{F}}\xspace}
\newcommand{\RMW}{\ensuremath{\mathtt{RMW}}\xspace}
\newcommand{\RexE}{\ensuremath{\mathtt{R\text{-}ex}}\xspace}

\newcommand{\propW}{\ensuremath{\mathtt{PropW}}\xspace}
\newcommand{\propFL}{\ensuremath{\mathtt{PropFL}}\xspace}
\newcommand{\persist}{\ensuremath{\mathtt{Persist}}\xspace}

\newcommand{\type}{\ensuremath\mathtt{typ}\xspace}
\newcommand{\location}{\ensuremath{\mathtt{loc}}\xspace}

\newcommand{\valr}{\ensuremath{\mathtt{val}_\mathtt{R}}\xspace}
\newcommand{\valw}{\ensuremath{\mathtt{val}_\mathtt{W}}\xspace}

\newcommand{\lab}{\ensuremath\mathtt{lab}\xspace}
\newcommand{\tid}{\ensuremath\mathtt{tid}\xspace}
\newcommand{\src}{\ensuremath\mathtt{src}\xspace}
\newcommand{\num}{\ensuremath\mathtt{num}\xspace}
\newcommand{\inum}{\ensuremath\#\xspace}

\newcommand{\origin}{\ensuremath\mathtt{origin}\xspace}

\newcommand{\threadset}{\ensuremath\mathcal{T}\xspace}
\newcommand{\nodeset}{\ensuremath\mathcal{N}\xspace}
\newcommand{\pnodeset}{\ensuremath\mathcal{N}_P\xspace}
\newcommand{\mnodeset}{\ensuremath\mathcal{N}_M\xspace}
\newcommand{\initset}{\ensuremath\mathtt{I}\xspace}
\newcommand{\labelset}{\ensuremath\operatorname{Lab}\xspace}
\newcommand{\plabel}{\ensuremath{\operatorname{PLab}}\xspace}
\newcommand{\variables}{\ensuremath{\mathcal{L}}\xspace}
\newcommand{\values}{\ensuremath{\mathcal{V}}\xspace}
\newcommand{\registers}{\ensuremath{\mathcal{R}}\xspace}
\newcommand{\sbuffer}{\ensuremath{\mathsc{SBuffer}}\xspace}
\newcommand{\pbuffer}{\ensuremath{\mathsc{PBuffer}}\xspace}
\newcommand{\cache}{\ensuremath{\mathsc{Cache}}\xspace}
\newcommand{\memory}{\ensuremath{\mathsc{Mem}}\xspace}
\newcommand{\eventset}{\ensuremath\mathcal{E}\xspace}
\newcommand{\egraph}{\ensuremath\mathsc{EGraph}\xspace}

\newcommand{\obs}{\ensuremath\mathit{obs}\xspace}
\newcommand{\domain}{\ensuremath\mathit{dom}\xspace}

\newcommand{\add}{\ensuremath\mathtt{Add}\xspace}
\newcommand{\assigns}{\ensuremath{\coloneq}\xspace}
\newcommand{\node}{\ensuremath\mathtt{node}\xspace}
\newcommand{\owner}{\ensuremath\mathtt{owner}\xspace}
\newcommand{\region}{\ensuremath\mathtt{region}\xspace}
\newcommand{\volatile}{\ensuremath\mathtt{volatile}\xspace}
\newcommand{\traces}{\ensuremath\mathcal{T}\xspace}
\newcommand{\tp}{\ensuremath\mathit{tp}\xspace}

\newcommand{\otherwise}{\ensuremath\operatorname{otherwise}\xspace}

\newcommand{\splitline}{
    \color{lightgray}
    \hdashrule{\linewidth}{1pt}{3pt}
    \color{black}
}
\newcommand{\bottomline}{
    \vspace{0.3em}
    \hrule
}
\newcommand{\topline}{
    \hrule
    \vspace{0.3em}
}

\newcommand{\observe}[2][]{  \ifx\\#1\\    \xRightarrow{#2}  \else    \xRightarrow{#2}_{\raisebox{6pt}{$\scriptstyle #1$}}  \fi
}

\newcommand{\DSM}{\ensuremath{\textup{DTSO}}\xspace}
\newcommand{\SP}{\ensuremath{\DSM^\textup{SP}}\xspace}
\newcommand{\PTSO}{\ensuremath{\DSM^\textup{Px86}}\xspace}
\newcommand{\DSMLWB}{\ensuremath{\DSM^{\textup{LWB}}}\xspace}
\newcommand{\DSMPSN}{\ensuremath{\DSM^{\textup{PSN}}}\xspace}
\newcommand{\DSMPRE}{\ensuremath{\DSM^{\textup{PRE}}}\xspace}
\newcommand{\DSMNT}{\ensuremath{\DSM^{\textup{NT}}}\xspace}
\newcommand{\DSMNC}{\ensuremath{\DSM^{\textup{NC}}}\xspace}

\newcommand{\CXL}{\ensuremath{{\textup{CXL0}}}\xspace}

\newcommand{\DDSM}{\ensuremath{\textup{DDTSO}}\xspace}

\newcommand{\ODSM}{\ensuremath{\DSM^{\texttt{opdl}}}\xspace}

\newcommand{\instrumented}[1]{\color{Purple}\textit{i}\color{black}#1}
\newcommand{\iM}{\ensuremath{\instrumented{M}}\xspace}
\newcommand{\iT}{\ensuremath{\instrumented{t}}\xspace}
\newcommand{\iDSM}{\ensuremath{\instrumented{\DSM}}\xspace}
\newcommand{\iPTSO}{\ensuremath{\instrumented{\PTSO}}\xspace}

\newenvironment{concurrentcode}
{
    \begin{center}
    \renewcommand{\arraystretch}{1.1}     \ttfamily                             \begin{tabular}{>{\raggedright\arraybackslash}l || >{\raggedright\arraybackslash}l}
}
{
    \end{tabular}
    \end{center}
}

\newcommand{\expected}[1]{\color{Purple}#1\color{black}}

\makeatletter
\newcommand{\target}[2]{  \hypertarget{#1}{#2}  \expandafter\gdef\csname targettext@#1\endcsname{#2}  \immediate\write\@auxout{    \unexpanded{\expandafter\gdef\csname targettext@#1\endcsname{#2}}  }
}

\newcommand{\link}[1]{  \ifcsname targettext@#1\endcsname
    \hyperlink{#1}{\csname targettext@#1\endcsname}\xspace
  \else
    \hyperlink{#1}{\textbf{??#1??}}\xspace   \fi
}
\makeatother

\begin{document}

\title{Failure Semantics for Disaggregated Shared Memory}
\subtitle{Modeling Partial Failures on TSO Architectures}

\author{Zhilei Han}
\email{hzl21@mails.tsinghua.edu.cn}
\orcid{0000-0001-9171-4997}
\affiliation{  \institution{School of Software, BNRist, Tsinghua University}
  \city{Beijing}
  \country{China}
  \postcode{100084}
}
\affiliation{  \institution{Key Laboratory for Information System Security, MoE}
  \city{Beijing}
  \country{China}
}

\author{Fei He}
\email{hefei@tsinghua.edu.cn}
\orcid{0000-0002-4266-875X}
\affiliation{  \institution{School of Software, BNRist, Tsinghua University}
  \city{Beijing}
  \country{China}
  \postcode{100084}
}
\affiliation{  \institution{Key Laboratory for Information System Security, MoE}
  \city{Beijing}
  \country{China}
}

\begin{abstract}
  The emerging disaggregated shared memory (DSM) systems
  guarantee high-speed, cache-coherent concurrent accesses for shared data,
  which enable machines to directly communicate using standard load/store semantics.
  However, such systems also exhibit unprecedented behaviors, as DSM combines the weak consistency model of shared memory concurrency and the partial failure model of distributed computing.
  In particular, the failures in DSM systems induce unique program behaviors that are otherwise unobservable.
  Despite the growing industrial and research interests, the underlying failure semantics for DSM remains largely unexplored,
  which poses great challenges for programming DSM systems correctly.

  In this paper, we aim to bridge the gap by proposing formal models for the failure semantics of disaggregated shared memory.
  We extend the existing framework for specifying memory consistency models to support partial failures, and develop an operational model, \DSM, and the corresponding declarative model, \DDSM, for DSM systems on TSO architectures.
  In addition, we apply our framework for a comprehensive study of diverse assumptions on DSM semantics in the literature.
  We formulate a plethora of alternative models based on these assumptions, and formally reason about their relative strength.
  It is shown that DSM systems subject to partial failures are strictly weaker than systems concerning only full-system failures, and therefore correctness of established systems might no longer hold on DSM.
  We believe this work serves as an initial step towards formalizing memory models with partial failures, and facilitates future development of formal methods for DSM systems.
\end{abstract}




\maketitle

\section{Introduction}
\label{sec:intro}

Distributed systems traditionally favor message passing over shared memory, largely due to the high cost of remote memory access.
Disaggregated shared memory (DSM) is an emerging type of shared memory systems that promises high-speed, cache-coherent concurrent accesses across machines.
With its fine-grained and low-latency load/store semantics, DSM makes distributed programming as straightforward as multi-threaded programming on a single machine~\cite{maRevisitingDistributedProgramming}.

The development of Compute Express Link (CXL) in recent years have enabled DSM systems managed by hardware~\cite{dassharmaIntroductionComputeExpress2024,CXL40Specification2025}.
While the real-world implementation of DSM is still missing,
the promising possibilities for future distributed computing have led to growing interest and investment in DSM from industry and academia~\cite{chenNextGenComputingSystems2025,chenSwarmEfficientLogical2026,zhongMyCXLPool2025,skhynixSKHynixPresents2024,jiangStructeraScalingAI2026}.
For instance, it has been successfully utilized in distributed databases, achieving considerable throughput improvement compared to traditional systems~\cite{yangPolarDBMPMultiPrimaryCloudNative2024, yangUnlockingPotentialCXL2025,huangTigonDistributedDatabase2025}.
Researchers have also developed systems such as RPCs~\cite{maHydraRPCRPCCXL2024,zhangPartialFailureResilient2023,maharTelepathicDatacentersFast2024} and KV caches~\cite{maSACDisaggregatedKV2026, yoonTraCTDisaggregatedLLM2025} based on this new paradigm.

\begin{figure}[t]
  \includegraphics[width=0.8\linewidth]{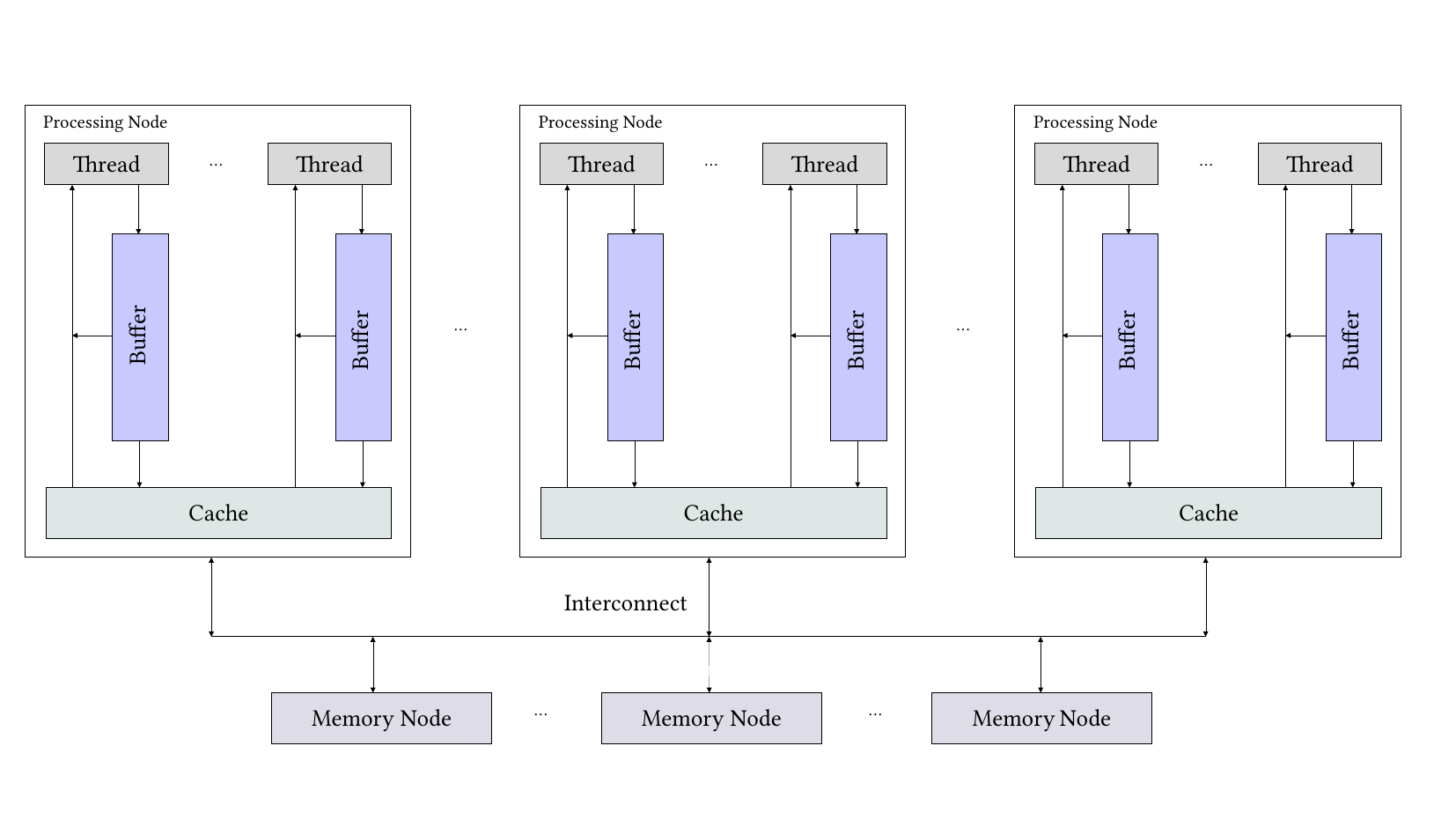}
  \caption{A distributed system with disaggregated shared memory and multiple x86 machines.}
  \Description{A distributed system with disaggregated shared memory and x86 machines.}
  \label{fig:cxl-architecture}
\end{figure}

For an overview of the memory hierarchy in a DSM system, \Cref{fig:cxl-architecture} illustrates a distributed system composed of multiple x86 machines and a shared memory pool.
The memory pool consists of several memory nodes disaggregated from each other and the machines.
Each machine is represented as a processing node comprising one or more threads with a shared local cache.
The processing nodes access the shared memory through an \emph{interconnect} with standard load/store instructions, and the interconnect ensures that the caches in all processing nodes are coherent.
Note that all processing nodes comply with the x86-TSO model locally~\cite{sewellX86TSORigorousUsable2010}.
The TSO ordering is supposed to be preserved globally across the nodes~\cite{guoCXLMCModelChecking2026,leeVerifyingCrashConsistency2025}, so it is expected that such systems are constrained by a weak memory consistency model.

From a high-level perspective, the system in~\Cref{fig:cxl-architecture} seems very similar to a conventional multi-threaded program running on a single machine, where the caches are simply transparent.
However, the distributed nature of a DSM system means that it is subject to \emph{system failures},
which have been an important research topic for distributed systems~\cite{skeenFormalModelCrash1983,gartnerFundamentalsFaulttolerantDistributed1999}.
It is widely known that failures in distributed systems can lead to inconsistency and may induce unexpected and even fatal outcomes~\cite{kirtiFaulttoleranceApproachesDistributed2024, amiriResilientDependabilityManagement2023}.
While a conventional single-machine program may fail as well, it only encompasses a single \emph{failure domain}, i.e. its components fail in an all-or-nothing fashion.
On the contrary, a distributed system may comprise multiple failure domains at node-level granularity.
For instance, the processing and memory nodes in~\Cref{fig:cxl-architecture} all belong to its own failure domain, and thus fail independently.
In other words, DSM systems employ a \emph{partial failure model}, which is different from the typical \emph{full-system failure model} employed by conventional programs.

A considerable body of research has investigated full-system failures in a single-machine program in recent years.
In particular, several studies have formalized the failure semantics of conventional multi-threaded programs with non-volatile main memory (NVMM)
where weak program behaviors are induced by full-system failures
~\cite{raadExtendingIntelx86Consistency2022,raadPersistencySemanticsIntelx862020,raadPersistenceSemanticsWeak2018,khyzhaTamingX86TSOPersistency2021,choRevampingHardwarePersistency2021, raadWeakPersistencySemantics2019}.
In these models, store values are cached in buffers and non-deterministically written back to the main memory.
Upon a failure, all values are lost unless written to NVMM, i.e. only values that have persisted survive the failure.

In contrast, partial failures in DSM systems have significantly different impacts on the failure semantics.
For instance, consider the sequential program $x = 1; \FLUSH\ x; y = 1$.
If we assume that the variables $x$ and $y$ belong to distinct volatile memory nodes, it is possible to observe the memory state $\langle x \mapsto 0, y \mapsto 1 \rangle$, since the memory node on which $x$ resides might fail after the $\FLUSH\ x$ instruction, resetting the value of $x$ in main memory to $0$.
On the contrary, this behavior is unobservable under conventional programs.
In general, since each node in DSM systems fails independently, a value might survive a failure even if it does not persist, as long as it is cached by some non-failing node.
This shows the intrinsic complexity of DSM as its failure semantics deviates from existing models.

Programming a DSM system is thus highly challenging and error-prone as it combines the weak consistency model of shared memory concurrency with the partial failure model of distributed computing.
One of the challenges stems from the lack of formal models.
Despite the proliferation of DSM-based distributed systems in recent years, we observe that they make divergent and inconsistent assumptions about the underlying semantics.
For instance, it is envisioned that the interconnect should provide hardware-managed cache coherence.
However, due to the high cost of cache-line back-invalidation, this feature has not been implemented in actual hardware yet~\cite{zhuLupinToleratingPartial2024, niCxlallocSafeEfficient2026, wangConcordiaDistributedShared2021, zhongMyCXLPool2025}.
While some studies on DSM systems assume the underlying hardware supports full-fledged cache coherence~\cite{assaProgrammingModelDisaggregated2026,zhangPartialFailureResilient2023,maHydraRPCRPCCXL2024,zhuLupinToleratingPartial2024,huangPIPMPartialIncremental2026,guoCXLMCModelChecking2026,leeVerifyingCrashConsistency2025}, others expect only limited support~\cite{huangTigonDistributedDatabase2025,jainMemorySharingCXL2024}, or no support at all~\cite{zhongMyCXLPool2025,yangUnlockingPotentialCXL2025}.
Another aspect on which existing works differ is the persistency model of DSM systems.
Some assume a strict persistency model~\cite{leeVerifyingCrashConsistency2025}, while others assume a relaxed persistency model~\cite{zhangPartialFailureResilient2023,guoCXLMCModelChecking2026}.

As an increasing number of systems tailored for DSM emerge, it is crucial to model the unique failure semantics of DSM systems.
The main goal of this paper is to bridge this gap by proposing formal models for disaggregated shared memory on TSO architectures.
We base our models on TSO because
it is known that the TSO ordering is preserved globally across the system~\cite{guoCXLMCModelChecking2026,leeVerifyingCrashConsistency2025}.
Although the ideas in this paper can be applied to other architectures, we note that at the time of writing, it is not clear whether other local memory consistency models would be invalidated by potential reorderings caused by the interconnect, especially when the nodes are heterogeneous~\cite{dassharmaIntroductionComputeExpress2024,lefortVCXLGenAutomatedSynthesis2026}.
To our knowledge, there is currently no work that studies the failure semantics of DSM.
The CXL0 model recently proposed by~\citeauthor{assaProgrammingModelDisaggregated2026}~\citeyearpar{assaProgrammingModelDisaggregated2026} is most relevant to this topic, but it is a general programming model for the CXL interconnect that abstracts away the intra-node semantics\footnote{In fact, CXL0 has an informally discussed variant for DSM. However, as we will demonstrate in~\Cref{sec:dsm-cache-fill}, there is a semantics gap between this model and DSM systems.}.

Our first contribution is to formalize the failure semantics of DSM systems both operationally and declaratively.
We generalize the established framework for specifying memory consistency models to take memory disaggregation and partial failures into account.
In particular, we introduce a layer of distributed nodes on top of the existing operational framework, and model the system failures at the node-level granularity.
For failures of processing nodes, their effects are constrained to the memory hierarchy within the failed nodes, i.e. local buffers and caches, leaving the disaggregated shared memory unchanged.
Likewise, we extend the existing declarative framework to preserve events belonging to non-failing nodes between consecutive execution graphs.
Our operational model, \DSM, and declarative model, \DDSM, are presented as instances of this framework and as extensions of the x86-TSO model~\cite{sewellX86TSORigorousUsable2010}.
We then formally prove that these models are equivalent.
It is anticipated that our models serve as the initial step towards developing  other memory models subject to partial failures and formal methods for DSM systems.

Our second contribution is a comprehensive study of the diverse assumptions about DSM implementations in the literature, including but not limited to the aforementioned aspects.
For each one of these assumptions, we utilize our framework to formalize an alternative model, and reason about its relative strength w.r.t. our model with a state-based notion of refinement~\cite{lampson1994implementing}.
It is crucial to establish refinement between these models so as to understand the safety guarantees of existing DSM systems.
Suppose that a system has been designed against a model $M_1$ and proven to be correct w.r.t. it.
We can safely assume it remains correct under the semantics of model $M_2$ if we have proven that $M_2$ refines $M_1$.
We also compare our models with existing persistency models for NVMM.
It is shown that \DSM is weaker than existing models for NVMM.
We believe these refinement results are also useful for evaluating and developing DSM systems.

\paragraph{Outline}
The remainder of this paper is organized as follows.
In~\Cref{sec:operational-framework}, we present the operational framework for disaggregated systems with partial failures and introduce our notion of refinement.
\Cref{sec:dsm-memory-subsystems} builds on this framework and presents the operational model \DSM.
In~\Cref{sec:declarative-framework} we present a generalized declarative framework.
The declarative model \DDSM is given in~\Cref{sec:ddsm-semantics}.
\Cref{sec:variants} studies a variety of alternative models based on existing assumptions, and applies our framework to compare them with our model.
We discuss related works in~\Cref{sec:related} and conclude the paper in~\Cref{sec:conclusion}.

\paragraph{Supplementary Materials}
The accompanying Rocq proofs mechanize the various operational models and their refinement relations.

\section{An Operational Framework for Partial Failures}
\label{sec:operational-framework}

This section presents a generalized framework for specifying the operational semantics of systems subject to partial failures.
As is standard for specifying memory models, we describe the operational semantics of programs running on a disaggregated architecture by separating the \emph{program} subsystem from the \emph{memory} subsystem.
The program subsystem captures the memory-irrelevant program execution, while the memory subsystem characterizes the internals of the memory hierarchy.

\subsection{Preliminaries}
\label{sec:preliminaries}

\subsubsection{Languages} To keep our presentation concise, consider the simple concurrent programming language given in~\Cref{fig:syntax}.
Let \values be a set of values, \registers a set
of registers or local variables (denoted $a, b$ etc.), and \variables a set of locations or shared variables (denoted $x, y$ etc.).
$\mathsc{Exp}$ stands for some interpreted language for expressions over $\registers \cup \values$.
$\threadset \subseteq \mathbb{N}^{+}$ is a finite set of thread identifiers,
while $\nodeset \subseteq \mathbb{N}^{+}$ is a finite set of node identifiers.
We assume thread and node identifiers are disjoint.

A node in $\nodeset$ can either be a \emph{processing node} or a \emph{memory node}.
The set of processing nodes (resp. memory nodes) is denoted by $\pnodeset$ (resp. $\mnodeset$).
A processing node $\eta \in \pnodeset$ is characterized by a finite number of threads running on it, while no threads could run on a memory node.
Therefore, each thread $\tau \in \threadset$ belongs to a certain node in $\pnodeset$, denoted by
$\node (\tau)$.
Since a processing node may comprise multiple threads,
$\node(\cdot)$ might not be injective.
Likewise, for any shared variable $x \in \variables$, it must reside on a certain memory node in $\mnodeset$, denoted by $\region (x)$\footnote{Machine-scoped shared variables residing on local DRAMs can be modeled straightforwardly with standard methods, but they are largely orthogonal to the discussion in this paper. Without loss of generality, we assume all variables are allocated on disaggregated memory nodes.}.
Besides, a memory node $\eta \in \mnodeset$ can either be volatile (e.g. DRAM) or non-volatile (e.g. NVMM), denoted by the predicate $\volatile(\eta)$.

The command $\LOAD(a, x)$ denotes an atomic \emph{read} from the shared variable $x$, storing the read value into the local variable $a$, while $\STORE(x, e)$ denotes an atomic \emph{write} of the value of $e$ to $x$.
$\CAS$ and $\FAA$ represent atomic Read-Modify-Write (RMW) instructions.
The command $a \assigns \CAS(x, e_1, e_2)$ denotes a compare-and-swap operation.
The current value of $x$ is compared
with $e_1$, and
if they are equal, $x$ is updated to $e_2$ and $a$ to $1$.
Otherwise, $x$ remains unchanged and $a$ is updated to $0$.
The command $a \assigns \FAA(x, e)$ denotes an atomic fetch-and-add operation that atomically increments
$x$ by $e$ and updates $a$ with the old value of $x$.
Finally, $\MFENCE$ is the memory barrier and $\FLUSH\,x$ denotes an explicit persist operation that forces
all cached values of $x$ to be written back to the main memory\footnote{Following existing works~\cite{assaProgrammingModelDisaggregated2026,raadPersistentOwickiGriesReasoning2020}, in this paper we only consider a single general synchronous flush primitive (e.g. \texttt{clflush} under x86-TSO) to simplify the formalisms.
}.

A program is a mapping from a finite set of thread identifiers to commands.
For convenience, when presenting a program, we write $a \assigns x$ and $x \assigns e$ for $\LOAD(a, x)$ and $\STORE(x, e)$, and omit the return value $a$ in a RMW instruction when it is irrelevant.
We also write $c_1 \parallel c_2 \parallel \ldots \parallel c_n$ for the concurrent program $P$ with $\domain(P)=\{\tau_1, \tau_2, \ldots, \tau_n\}$ and
$P(\tau_i)=c_i$ for each $1 \leqslant i \leqslant n$.

\begin{figure}
	\hrule \vspace{1em}
	\begin{minipage}[t]{0.3\textwidth}
		\textbf{Domains}\\[0.8em]
		\begin{tabular}{ll}
			$a \in \registers$    & Registers          \\
			$x \in \variables$    & Shared Variables   \\
			$v \in \values$       & Values             \\
			$\tau \in \threadset$ & Thread Identifiers \\
			$\eta \in \nodeset$   & Node Identifiers
		\end{tabular}
	\end{minipage}
	\hfill
	\begin{minipage}[t]{0.65\textwidth}
		\textbf{Command and Program Syntax}
		\begin{align*}
			\mathsc{Exp} \ni e \Coloneqq{}       & v \mid a \mid e \oplus e \mid \ldots                  \\
			\mathsc{Command} \ni c  \Coloneqq{}  & c ; c \mid \IF~e~  \THEN~c~
			\ELSE~c \mid \WHILE~e~\DO~c \mid \bot \mid                                                             \\
			                                     & a \assigns e \mid \STORE(x, e) \mid \LOAD(a,x) \mid  \MFENCE \mid        \\
			                                     & \FLUSH~x \mid a \assigns \CAS (x, e, e) \mid a \assigns \FAA (x, e) \\
			P \in \mathsc{Program}  \triangleq{} & \threadset \xrightarrow{\text{fin}} \mathsc{Command}
		\end{align*}
	\end{minipage}
	\vspace{1em}
	\hrule
	\caption{A concurrent programming language.}
	\Description{A concurrent programming language.}
	\label{fig:syntax}
\end{figure}

\subsubsection{Labeled Transition System}
\label{sec:lts}

As standard, we leverage a labeled transition system (LTS) to model both program and memory subsystems.
Unlike existing works that only consider failure-free executions, or executions where failures always reset the whole system to some initial state,
we model the effects of system failures directly as transitions in the LTS, be it partial or full-system, as defined in~\Cref{def:lts}.

\begin{definition}\label{def:lts}
  A (failable) labeled transition system (LTS) is a tuple $S = (Q, \Sigma, Q_0, T, \Omega)$,
  where $Q$ is a set of states,
  $\Sigma$ a finite alphabet of \emph{labels},
  $Q_0 \subseteq Q$ a set of initial states,
  $T \subseteq Q \times \Sigma \times Q$ a set of labeled transitions,
  and $\Omega \subseteq Q \times 2^\nodeset \times Q$ a set of failure transitions.

If $(q, \Xi, q') \in \Omega \Rightarrow \Xi = \nodeset$ holds for all $q, q' \in Q$ and $\Xi \subseteq \nodeset$, we say the system operates under a \emph{full-system failure model}.
Otherwise, it operates under a \emph{partial failure model}.
\end{definition}

We use $Q_S, \Sigma_S, Q_{0, S}, T_S$ and $\Omega_S$ to denote the corresponding components of $S$.
The subscript is omitted in an unambiguous context.

\subsubsection{Reachability}

Given an LTS $S$, we write $\xrightarrow{l}_S$ for the relation $\{ (q, q') \mid (q, l, q') \in T \}$ where $l \in \Sigma$.
Likewise, for a set of failed nodes $\Xi \subseteq \nodeset$, we write $\xrightarrow{\Xi}_S$ for the relation $\{ (q, q') \mid (q, \Xi, q') \in \Omega \}$.
Given a sequence of labels $t = l_1 l_2 \ldots l_n \in (\Sigma \cup 2^\nodeset)^{\ast}$, we write $\xrightarrow{t}_{S}$ for the relation $\xrightarrow{l_1}_S ; \ldots ; \xrightarrow{l_n}_S$.
The sequence is called a \emph{trace} if $q \xrightarrow{t}_{S} q'$ for some $q, q' \in Q$.
If there is no $\Xi \subseteq \nodeset$ in $t$, we say the trace is \emph{failure-free}.
A state $q$ is \emph{reachable} under $S$ if $q_0 \xrightarrow{t}_{S} q$ for some trace $t$ and $q_0 \in Q_0$.

Let $\varepsilon$ be a special label in
$\Sigma$ representing a silent transition.
For any failure-free trace $t = l_1 l_2 \ldots l_n \in (\Sigma \setminus \{ \varepsilon \} )^{\ast}$, $t$ is called an \emph{observable trace} of $S$,
and we write $\observe[S]{t}$ for the relation
$$\left\{ (q, q') \mid q \xrightarrow{\varepsilon^{\ast}}_S \xrightarrow{l_1}_S \xrightarrow{\varepsilon^{\ast}}_S \cdots \xrightarrow{\varepsilon^{\ast}}_S \xrightarrow{l_n}_S \xrightarrow{\varepsilon^{\ast}}_S q' \right\}$$

For a given failure-free trace $t$, $\obs (t)$ stands for the observable trace $t'$ obtained by removing all silent transitions $\varepsilon$ from $t$.

\subsection{Program Subsystem}

\label{sec:program-subsystem}

\begin{figure}[t]
  \topline
  \raggedright\textbf{Thread Transitions:} $\mathsc{Command} \times (\registers \rightarrow \values)\xrightarrow{\labelset \cup \{\varepsilon\}}\mathsc{Command} \times (\registers \rightarrow \values)$
  \[
    \inferrule{
      s(e) = v
    }{
      (\STORE(x,e),\, s) \xrightarrow{\writeE(x, v)} (\bot, s)
    } \ (\target{cmd-Store}{\textsc{Store}})
    \quad
    \inferrule{
      s(e) = v
    }{
      (a \assigns e,\, s) \xrightarrow{\varepsilon} (\bot, s[a \mapsto v])
    } \ (\target{cmd-Assign}{\textsc{Assign}})
    \]\[
    \inferrule{
      \phantom{x}
    }{
      (\LOAD(a,x),\, s) \xrightarrow{\readE(x, v)} (\bot, s[a \mapsto v])
    } \ (\target{cmd-Load}{\textsc{Load}})
    \quad
    \inferrule{
      \phantom{x}
    }{
      (\FLUSH\, x,\, s) \xrightarrow{\flushE(x)} (\bot, s)
    } \ (\target{cmd-Flush}{\textsc{Flush}})
    \]\[
    \inferrule{
      s(e_1) = v_1 \quad s(e_2) = v_2
    }{
      (a \assigns \CAS(x, e_1, e_2),\, s) \xrightarrow{\RMW(x, v_1, v_2)} (\bot, s[a \mapsto 1])
    } \ (\target{cmd-CAS1}{\textsc{CAS1}})
    \quad
    \inferrule{
      (c_1, s) \xrightarrow{l} (c_1', s')
    }{
      (c_1 ; c_2,\, s) \xrightarrow{l} (c_1' ; c_2,\, s')
    } \ (\target{cmd-Seq1}{\textsc{Seq1}})
    \]\[
    \inferrule{
      s(e_1) \neq v
    }{
      (a \assigns \CAS(x, e_1, e_2),\, s) \xrightarrow{\RexE(x, v)} (\bot, s[a \mapsto 0])
    } \ (\target{cmd-CAS2}{\textsc{CAS2}})
    \quad
    \inferrule{
      \phantom{x}
    }{
      (\bot ; c_2,\, s) \xrightarrow{\varepsilon} (c_2, s)
    } \ (\target{cmd-Seq2}{\textsc{Seq2}})
    \]
    \[
    \inferrule{
      s(e)=v_1
    }{
      (a \assigns \FAA(x, e),\, s) \xrightarrow{\RMW(x, v_2, v_1 + v_2)} (\bot, s[a\mapsto v_2])
    } \ (\target{cmd-Cond1}{\textsc{FAA}})
    \quad
    \inferrule{
    }{
      (\MFENCE, s) \xrightarrow{\fenceE} (\bot, s)
    } \ (\target{cmd-Fence}{\textsc{Fence}})
    \]
    \[
    \inferrule{
      s(e) \neq 0
    }{
      (\IF\, e\, \THEN\, c_1\, \ELSE\, c_2,\, s) \xrightarrow{\varepsilon} (c_1, s)
    } \ (\target{cmd-Cond1}{\textsc{Cond1}})
    \quad
    \inferrule{
      s(e) = 0
    }{
      (\WHILE\, e\, \DO~c,\, s) \xrightarrow{\varepsilon} (\bot, s)
    } \ (\target{cmd-Loop1}{\textsc{Loop1}})
    \]\[
    \inferrule{
      s(e) = 0
    }{
      (\IF\, e\, \THEN\, c_1\, \ELSE\, c_2,\, s) \xrightarrow{\varepsilon} (c_2, s)
    } \ (\target{cmd-Cond2}{\textsc{Cond2}})
    \quad
    \inferrule{
      s(e) \neq 0
    }{
      (\WHILE\, e\, \DO~c,\, s) \xrightarrow{\varepsilon} (c ; \WHILE\, e\, \DO~c,\, s)
    } \ (\target{cmd-Loop2}{\textsc{Loop2}})
    \]
    \splitline
  \raggedright\textbf{Program Transitions:}
\[
  \inferrule{q (\tau) \xrightarrow{l}_{P(\tau)} q'}
            {q \xrightarrow{\tau, l}_{P} q [\tau \mapsto q']} \ (\target{cmd-PAR1}{\textsc{Par1}})
  \quad
  \inferrule{q (\tau) \xrightarrow{\varepsilon}_{P(\tau)} q'}
            {q \xrightarrow{\varepsilon}_{P} q [\tau \mapsto q']} \ (\target{cmd-PAR2}{\textsc{Par2}})
\]
    \splitline
    \textbf{Failure Transitions:}
    \[
    \inferrule{
    }{
      q \xrightarrow{\Xi}_P q'
    }
    \quad \text{where} \quad
    q' = \lambda \tau . \left\{
      \begin{array}{cc}
    	q (\tau)                 & \node (\tau) \not\in \Xi \\
    	(P (\tau), \lambda a. 0) & \node (\tau) \in \Xi
    \end{array} \right.
    \]
    \bottomline
  \caption{The program subsystem of the language in~\Cref{fig:syntax}.}
  \Description{The program subsystem of the language in~\Cref{fig:syntax}.}
  \label{fig:cmd-rules}
\end{figure}

To model a program with an LTS, we introduce event labels that signify shared memory access.

\begin{definition}\label{def:memory-event-label}
	An event label $l \in \labelset $ is one of the following:
	$\readE (x, v_{\mathtt{R}})$ for memory load,
	$\writeE (x, v_{\mathtt{W}})$ for memory store,
	$\RMW (x, v_{\mathtt{R}}, v_{\mathtt{W}})$ for read-modify-write,
	$\RexE (x, v_{\mathtt{R}})$ for failed compare-and-swap,
	$\fenceE$ for memory barrier,
	or $\flushE (x)$ for flush,
	where $x \in \variables$ and $v_{\mathtt{R}}, v_{\mathtt{W}} \in \values$.
	The functions $\type, \location, \valr$ and $\valw$ return the
	event type ($\readE, \writeE$ etc.), location ($x$), read value ($v_{\mathtt{R}}$) and written value ($v_{\mathtt{W}}$) of an event label
	respectively, if any.

	A program event label is
	either a pair $\langle \tau, l \rangle$ with $\tau \in \threadset$ and $l \in \labelset$, or $\varepsilon$ for a silent transition. The set of all program event labels is denoted by $\plabel$.
	The functions $\type, \location, \valr, \valw$ are also lifted to \plabel.
\end{definition}

The program subsystem of a concurrent program $P \in \mathsc{Program}$ is modeled as an LTS with
$\Sigma = \plabel$, $Q = \threadset \rightarrow (\mathsc{Command}  \times (\registers \rightarrow \values))$ and $Q_0 = \{ \lambda
\tau . (P (\tau), \lambda a. 0) \}$.
A state of the LTS, referred to as a \emph{program state}, maps each thread to a pair consisting of its current command $c$ and local state $s$. The initial state assigns each thread its initial command and sets all local variables to $0$.
In the discussions below, we abuse the notation $P$ to denote the corresponding LTS of program $P$ in an unambiguous context.

The transitions are defined by the rules in~\Cref{fig:cmd-rules}.
Thread transitions capture the execution of individual commands, while
program transitions are obtained by interleaving
thread-local transitions.
Most rules follow standard small-step operational semantics.
In particular, commands that access shared memory emit corresponding event labels, through which the program subsystem synchronizes with the memory subsystem.
Note that a failed \CAS command emits a dedicated $\RexE$ label instead of an $\readE$ label because RMW instructions also serve as memory fences~\cite{khyzhaTamingX86TSOPersistency2021}.

Failure transitions reset each failed thread to its initial configuration.
Since threads only run on processing nodes, the failure of memory nodes does not alter the program state.
In particular, we assume a null recovery procedure, as each failed thread simply restarts from the very beginning.
However, recovery routines can be modeled straightforwardly by a consistency check against the memory state when the thread restarts.

\subsection{Memory Subsystem}

\label{sec:memory-subsystem}

In the program subsystem, the values returned by \LOAD and RMW operations are left unspecified. The memory subsystem determines the actual values observed by these read operations.
Like the program subsystem, a memory subsystem is modeled as an LTS $M$ with $\Sigma_M = \plabel$.

The precise definition of the memory subsystem depends on the assumptions made about the underlying memory hierarchy.
Accordingly, we introduce several memory subsystems for DSM in the following sections.

\paragraph{Synchronized System}

The complete operational semantics of a program is obtained by composing the program and memory subsystems.
Given a program $P$ and a memory subsystem $M$, the operational semantics of
$P$ under $M$ is represented by an LTS, written $P \times M$, with $Q =
Q_P \times Q_M$, $\Sigma = \plabel$ and $Q_0 = Q_{0, P} \times Q_{0,
M}$. The labeled transitions of $P \times M$ are obtained by synchronizing the program and memory subsystems on non-silent transitions, while allowing silent transitions to occur independently:
\[
     \inferrule{q_m \xrightarrow{\varepsilon}_{M} q_m'}
     {(q, q_m) \xrightarrow{\varepsilon}_{P \times M} (q, q_m')}
     \quad
     \inferrule{q \xrightarrow{\varepsilon}_{P} q'}
     {(q, q_m) \xrightarrow{\varepsilon}_{P \times M} (q', q_m)}
     \quad
     \inferrule{q \xrightarrow{\tau, l}_{P} q' \quad q_m
     \xrightarrow{\tau, l}_{M} q_m'}
     {(q, q_m) \xrightarrow{\tau, l}_{P \times M} (q', q_m')}
\]
Besides, the failure transitions of $P \times M$ are synchronized in a similar manner:
\[
\inferrule{
  q \xrightarrow{\Xi}_{P} (q')
  \quad
  q_m \xrightarrow{\Xi}_{M} (q_m')
}{
  (q, q_m) \xrightarrow{\Xi}_{P \times M} (q', q_m')
}
\]

\paragraph{Refinement}
We next define reachability of a program state and the notion of \emph{refinement}, from which we could compare the strength of different memory subsystems.
It is clear that if $M_1 \preccurlyeq M_2$ has been established, any safety property that holds under $M_2$ is also valid under $M_1$\footnote{
As is standard for formalizing weak memory models, we focus on reachable states.
Modeling other observational effects (e.g. I/O, dynamic configuration of nodes) is beyond the scope of this paper.
}.

\begin{definition}\label{def:reachability}
  A program state $q \in Q_P$ is reachable under the memory subsystem $M$ if
  $(q, q_m)$ is reachable under $P \times M$ for some $q_m \in Q_M$.
\end{definition}

\begin{definition}[Refinement]
  \label{def:refinement}
  Given two memory subsystems $M_1$ and $M_2$, we say $M_1$ refines $M_2$, written $M_1 \preccurlyeq M_2$, if for any program $P$, every program state $s \in Q_P$ reachable under $M_1$ is also reachable under $M_2$.
  If $M_1$ and $M_2$ refine each other, $M_1$ and $M_2$ are equivalent.
  $M_1$ strictly refines $M_2$, written $M_1 \prec M_2$, if $M_1$ refines $M_2$ and they are not equivalent.
\end{definition}

\section{The \DSM Memory Subsystem}

\label{sec:dsm-memory-subsystems}

\begin{figure*}[th!]
	\topline
	\raggedright\textbf{Memory Transitions:} $(\sbuffer \times \cache \times \memory) \xrightarrow{\plabel}(\sbuffer \times \cache \times \memory)$
	\[
		\inferrule{
			B(\tau) = b \\\\ b = b_1 \cdot \writeE(x, v) \cdot b_2 \\\\
			\writeE(x, \_) \not\in b_2
		}{
			(B, C, m) \xrightarrow{\tau,\, \readE(x, v)} (B, C, m)
		} \ (\target{DSM-LRead}{\textsc{LRead}})
		\quad
		\inferrule{
			B(\tau) = b \quad \writeE(x, \_) \not\in b \\\\
			\exists \xi. C(\xi)(x)=v \quad \eta = \node(\tau) \\\\
			C' = C[\eta \mapsto (C(\eta)[x \mapsto v])]
		}{
			(B, C, m) \xrightarrow{\tau,\,\readE(x, v)} (B, C', m)
		} \ (\target{DSM-CRead}{\textsc{CRead}})
	\]\[
		\inferrule{
			B(\tau) = b \quad \writeE(x, \_) \not\in b \\\\
			\forall \xi. C(\xi)(x)=\bot \quad m(x) = v \quad \eta = \node(\tau) \\\\
			C' = C[\eta \mapsto (C(\eta)[x \mapsto v])]
		}{
			(B, C, m) \xrightarrow{\tau,\,\readE(x, v)} (B, C', m)
		} \ (\target{DSM-MRead}{\textsc{MRead}})
		\quad
		\inferrule{
			B' = B[\tau \mapsto B(\tau) \cdot l] \\\\
			\type(l) \in \{ \writeE, \flushE \}
		}{
			(B, C, m) \xrightarrow{\tau,\, l} (B', C, m)
		} \ (\target{DSM-WFlush}{\textsc{Write/Flush}})
	\]\[
		\inferrule{
			\operatorname{get}(C, m)(x) = v_1 \quad B(\tau) = \varepsilon \\\\
			C' = \operatorname{update}(C, \node(\tau), x, v_2)
		}{
			(B, C, m) \xrightarrow{\tau,\, \RMW(x, v_1, v_2)} (B, C', m)
		} \ (\target{DSM-RMW}{\textsc{RMW}})
		\quad
		\inferrule{
			\operatorname{get}(C, m)(x) = v \\\\
			B(\tau) = \varepsilon \quad \eta = \node(\tau) \\\\
			C' = C[\eta \mapsto (C(\eta)[x \mapsto v])]
		}{
			(B, C, m) \xrightarrow{\tau,\, \RexE(x, v)} (B, C', m)
		} \ (\target{DSM-RMWFail}{\textsc{RMW-Fail}})
	\]\[
		\inferrule{
			B(\tau) = \varepsilon
		}{
			(B, C, m) \xrightarrow{\tau,\, \fenceE} (B, C, m)
		} \ (\target{DSM-Fence}{\textsc{Fence}})
	\]
	\splitline
	\[
		\inferrule{
			B(\tau) = \writeE(x, v) \cdot b \\\\
			B' = B[\tau \mapsto b] \\\\
			C' = \operatorname{update}(C, \node(\tau), x, v)
		}{
			(B, C, m) \xrightarrow{\varepsilon} (B', C', m)
		} \ (\target{DSM-PropW}{\textsc{PropW}})
		\quad
		\inferrule{
			B(\tau) = \flushE(x) \cdot b \\\\ B' = B[\tau \mapsto b] \\\\
			\forall \xi.\; C(\xi)(x) = \bot
		}{
			(B, C, m) \xrightarrow{\varepsilon} (B', C, m)
		} \ (\target{DSM-PropFL}{\textsc{PropFL}})
	\]
	\splitline
	\[
		\inferrule{
			\exists \eta.\; C(\eta)(x) = v \\
			m' = m[x \mapsto v] \\
			\forall \xi.\; C'(\xi)(x) = \bot
		}{
			(B, C, m) \xrightarrow{\varepsilon} (B, C', m')
		} \ (\target{DSM-Persist}{\textsc{Persist}})
	\]
	\splitline
	\[
		\operatorname{get} (C, m) = \lambda x. \left\{ \begin{array}{ll}
			v     & \exists \eta. C (\eta) (x) = v \\
			m (x) & \otherwise
		\end{array} \right.
		\qquad
		\operatorname{update} (C, \eta, x, v) = \lambda \xi . \left\{ \begin{array}{ll}
			C (\xi) [x \mapsto \bot] & \xi \neq \eta \\
			C (\eta) [x \mapsto v]   & \xi = \eta
		\end{array} \right.
	\]
	\splitline
	\textbf{Failure Transitions:}
	\[
		\inferrule{
		}{
		(B, C, m) \xrightarrow{\Xi} (\operatorname{reset}_B (B, \Xi), \operatorname{reset}_C (C, \Xi), \operatorname{reset}_m(m, \Xi))
		}\quad\text{where}
	\]
	\[ \operatorname{reset}_B (B, \Xi) = \lambda \tau . \left\{ \begin{array}{cc}
			\varepsilon & \node (\tau) \in \Xi \\
			B (\tau)    & \otherwise
		\end{array} \right.
		\quad
		\operatorname{reset}_C (C, \Xi) = \lambda \xi . \left\{ \begin{array}{cc}
			\lambda x. \bot & \xi \in \Xi \\
			C (\xi)         & \otherwise
		\end{array} \right. \]
	\[
		\operatorname{reset}_m (m, \Xi) = \lambda x . \left\{ \begin{array}{cc}
			0    & \region(x) \in \Xi \land \volatile(\region(x)) \\
			m(x) & \otherwise
		\end{array} \right. \]
	\bottomline
	\caption{Transition rules for the \DSM memory subsystem.}
	\Description{Transition rules for the \DSM memory subsystem.}
	\label{fig:dsm-rules}
\end{figure*}

In this section, we present \DSM, a memory subsystem for disaggregated shared memory where
each processing node locally conforms to the x86-TSO memory model~\cite{sewellX86TSORigorousUsable2010}.
As illustrated in~\Cref{fig:cxl-architecture},
the memory hierarchy of this system consists of per-thread store buffers, per-node caches, and a main memory distributed across memory nodes.

\DSM can be regarded as an extension of the standard TSO model with an intermediate cache layer between store buffers and the main memory.
This additional layer has two important consequences.
First, since the caches are coherent, the inter-node memory accesses still comply with a global x86-TSO memory consistency model~\cite{leeVerifyingCrashConsistency2025,guoCXLMCModelChecking2026}.
Second, the caches play a role analogous to the \emph{persistence buffer} in Px86~\cite{raadPersistencySemanticsIntelx862020}, which stores pending writes to the main memory.
Consequently, \DSM also exhibits weak persistency behavior.
However, unlike existing models, \DSM operates under a partial failure model.
Since failures occur at the granularity of nodes rather than the entire system,
values can be loaded into caches through read operations and survive failures of other nodes.
As a result, \DSM admits persistency behaviors that cannot arise under a full-system failure model.

\begin{definition}
	\label{def:dsm-components}
	A \emph{store buffer} $b$ is a finite sequence of event labels $l$ with $\type (l) \in \{ \writeE, \flushE \}$.
	A global store buffer mapping $B \in \sbuffer$ assigns to each thread $\tau \in \threadset$ a store buffer $b$.

	A \emph{cache} $c$ is a mapping $\variables \rightarrow \values \uplus \{ \bot \}$, where $\bot$ represents an invalidated cache line.
	A global cache mapping $C \in \cache$ assigns to each processing node $\eta \in \pnodeset$ a cache $c$\footnote{For simplicity, we follow existing works and assume each cache line contains a single variable, so that writes persist atomically at the location granularity~\cite{izraelevitzBriefAnnouncementPreserving2016,marmanisSMTBasedVerificationPersistency2023,khyzhaTamingX86TSOPersistency2021}.
		Systems with multi-word cache lines can be mapped to this model straightforwardly. }.

	The \emph{main memory} $m \in \memory$ is a mapping $\variables \rightarrow \values$.
\end{definition}

Using these definitions, the memory subsystem $\DSM$ is characterized by an LTS with $Q = \sbuffer \times \cache \times \memory$, $Q_0 = \{ (\lambda \tau . \varepsilon, \lambda \eta . \lambda x. \bot, \lambda x. 0) \}$ and $\Sigma = \plabel$.
Its labeled and failure transitions over triples $(B, C, m)$ are given in~\Cref{fig:dsm-rules}.

Most transitions in \DSM are defined as in standard TSO operational semantics, except that writes are propagated to the cache before they persist to the main memory.
Another distinction is that the read transitions are characterized by three separate rules, which represent reading from the store buffer (\link{DSM-LRead}), the cache (\link{DSM-CRead}) and the main memory (\link{DSM-MRead}), respectively.
Reading from the store buffer does not fill the cache, whereas in the latter two cases, the read value is also stored in the cache.

The~\link{DSM-CRead} rule only checks that a value exists in \emph{some} cache, because
\DSM guarantees inter-node cache coherence, as formulated in~\Cref{lem:dsm-cache-coherence}.
Accordingly, writes under \DSM can invalidate stored values in the cache of other processing nodes, as shown by the definition of the \emph{update} function utilized by the \link{DSM-PropW} and \link{DSM-RMW} rules.
Note that for generality, in~\Cref{fig:dsm-rules} we present \DSM with an MOESI-style cache coherence protocol, where a dirty cache line can be shared by multiple nodes.
A more constrained model with MESI-style protocols will be studied in~\Cref{sec:dsm-lwb}.

\begin{lemma}[Cache Coherence]
	\label{lem:dsm-cache-coherence}
	The following property is an invariant under $\DSM$:
	\[
		\forall \eta, \xi \in \pnodeset. \forall x \in \variables. ~ C (\eta) (x) \neq
		\bot \wedge C (\xi) (x) \neq \bot \Rightarrow C (\eta) (x) = C (\xi) (x)
	\]
\end{lemma}

A notable feature of \DSM is its unique failure semantics.
Similar to Px86~\cite{raadPersistencySemanticsIntelx862020}, writes stored in the cache might persist to the main memory non-deterministically.
Unlike existing persistency models for NVMM, though, a store under \DSM could still be lost even if it has persisted, as we have shown in~\Cref{sec:intro},
since the failure transitions of $\DSM$ specify that a shared variable is reset if it resides on a failed volatile memory node.
However, there are more subtle and interesting failure semantics of \DSM, which we demonstrate with some examples\footnote{Unless otherwise specified, hereafter threads in the examples are assumed to belong to different processing nodes.}.

\begin{figure}[t]
  \centering
  \begin{subfigure}[t]{0.49\linewidth}
    \centering
	  \begin{concurrentcode}
		  x \assigns 1; & a \assigns x; \expected{// 1}               \\
                    & b \assigns x; \expected{// 0}                  \\
	  \end{concurrentcode}
    \caption{}
    \label{fig:dsm-example-a}
  \end{subfigure}
  \hfill
  \begin{subfigure}[t]{0.49\linewidth}
    \centering
	  \begin{concurrentcode}
		  y \assigns 1; & x \assigns 2;               \\
		  \FLUSH y; & a \assigns x; \expected{// 1}               \\
		  $\CAS(\text{x}, 2, 1)$;   & b \assigns y; \expected{// 0}               \\
		   & c \assigns x; \expected{// 1}
	  \end{concurrentcode}
    \caption{}
    \label{fig:dsm-example-b}
  \end{subfigure}
  \caption{Litmus tests for \DSM.}
  \Description{Litmus tests for \DSM.}
  \label{fig:dsm-examples}
\end{figure}

\begin{example}
    \label{example:dsm}
    Consider the litmus tests in~\Cref{fig:dsm-examples}.
    The behavior in~\Cref{fig:dsm-example-a} is clearly invalid under TSO semantics.
    It is also unobservable under a full-system failure model such as Px86.
    To observe the indicated behavior, suppose $x = 1$ never persists, and the first node fails before $b$ reads $x$.
    Since the value $x = 1$ is cached via the read $a \assigns x$, we need $x \assigns 1$ to execute once again after the failure, which would invalidate the stored value in the cache of the second node.
    After that, the first node fails again, and $b$ now reads the initial value $0$ from the main memory.
    Alternatively, this behavior can also be observed if $x$ resides on a volatile memory node and $x = 1$ persists.
    In that case, the memory node fails and resets the value before $b$ reads from it.

    The behavior in~\Cref{fig:dsm-example-b} is also unique to \DSM.
    Here we consider the case where $x$ and $y$ both reside on the same volatile memory node.
    After $a$ reads $x$, $y$ must have persisted to memory due to the flush.
    If the memory node fails before $b$ reads $y$, $x$ and $y$ are both reset to $0$.
    The \CAS operation is atomic and can only write $x$ once before the second thread fails.
    However, since the second processing node caches the store $x = 1$, $c$ can still read the value $1$.
\end{example}

Interestingly, the examples above indicate that under \DSM, failures alone are able to induce relaxed persistency behavior.
Therefore, \DSM is not reduced to the standard TSO model even if all memory nodes are volatile.
This contrasts with existing models for NVMM that assume a full-system failure model, where the effect of failures can only be observed in the presence of non-volatile memory~\cite{raadPersistenceSemanticsWeak2018,raadPersistencySemanticsIntelx862020,khyzhaTamingX86TSOPersistency2021,choRevampingHardwarePersistency2021,raadWeakPersistencySemantics2019,pelleyMemoryPersistency2014}.
Intuitively, this is because the nodes fail independently under the partial failure model, so a value no longer needs to reach a non-volatile device to survive a failure.
In case a processing node fails, its pending write might have been cached by another processing node that survives the failure, whether the corresponding memory node is volatile or not.
As a matter of fact, failures of processing nodes are not essential for observing relaxed persistency behavior under \DSM, as indicated by the program in \Cref{fig:dsm-example-a} where the failure of a memory node alone suffices.

It may seem that the aforementioned relaxed persistency behavior is only observable with volatile memory, but we note that \DSM exhibits weaker behavior even if the system only has non-volatile memory.
Consider the simple program in~\Cref{fig:dsm-px86-example}.
Suppose the shared variable $m$ resides on a non-volatile memory node,
which enables message passing.
It enforces that the read to $m$ is ordered after the assignment to $a$.
When running under \DSM, it is possible to observe the state $\langle a \mapsto 0, b \mapsto 1 \rangle$ if a partial failure occurs after the first thread finishes execution.
However, this state is unreachable under existing models like Px86.
Indeed, after a full-system failure, all thread-local states are reset, and the store $m \assigns 0$ resets $m$ in case the value $1$ has persisted before the failure.
$b = 1 \Rightarrow a = 1$ is thus an invariant under a full-system failure model.

\begin{figure}[t]
	\begin{concurrentcode}
		a \assigns 1; & m \assigns 0;            \\
		m \assigns 1; & b \assigns m; \expected{// 1}
	\end{concurrentcode}
  \caption{An example with weaker behavior even if the memory is non-volatile. The state $\langle a \mapsto 0, b \mapsto 1 \rangle$ is only observable under \DSM.}
  \Description{An example with weaker behavior under \DSM even if the memory is non-volatile.}
  \label{fig:dsm-px86-example}
\end{figure}

Given that the aforementioned examples have shown \DSM-unique behaviors,
it is reasonable to hypothesize that our model is strictly weaker than the existing models for NVMM that only consider full-system failures.
Indeed, we prove that the Px86 model strictly refines \DSM\footnote{
The Px86 model is intended for multi-threaded programs instead of distributed systems. To make the comparison possible, we generalize it to the distributed setting based on the alternative model presented in~\cite{khyzhaTamingX86TSOPersistency2021}.
}.
Due to space limits, we refer the reader to Appendix~\ref{sec:appendix-proofs-px86} for a formal definition of Px86 and the refinement proof.
Notably, this entails that the correctness of existing works developed for persistent memory might no longer hold on disaggregated shared memory without extra guarantees from robustness checking~\cite{hanRobustnessVerificationChecking2025,gorjiaraCheckingRobustnessWeak2022} or the compiler~\cite{leeVerifyingCrashConsistency2025,zhangHybridPersistCompilerSupport2025,bansalStaticPersistCompilerSupport2023,sohCompilerAssistedCrashConsistency2025}.

\paragraph{Reachability}

As standard for weak memory models, here we briefly note the computational complexity of checking reachability of a program state under \DSM.
Assuming finite-state programs (i.e. the domains $\threadset, \nodeset, \registers, \values$ and $\variables$ are finite), the caches introduced in \DSM are finite.
In that case, the established result for reachability under TSO extends to \DSM, i.e. the problem is non-primitive recursive~\cite{atigVerificationProblemWeak2010}.
Besides, some existing research in the literature explicitly assumes Sequential Consistency (SC) semantics for DSM~\cite{huangPIPMPartialIncremental2026,ewaisDisaggregatedMemoryDatacenter2023}.
We can easily obtain a SC-based model for disaggregated shared memory by discarding the store buffers in \DSM.
Similar to SC, checking the reachability of a program state under this model is PSPACE-complete since it is a finite transition system~\cite{kozenLowerBoundsNatural1977}.

\section{A Declarative Framework for Partial Failures}
\label{sec:declarative-framework}

Besides the operational semantics presented in the previous sections, we formulate a declarative model for systems subject to partial failures.
The standard approach to specifying the declarative semantics of a memory model is to characterize the set of consistent \emph{execution graphs}, typically by imposing constraints on partial orders over \emph{events}~\cite{alglavePartialOrdersEfficient2013,alglaveHerdingCatsModelling2014, heSatisfiabilityModuloOrdering2021, fanSatisfiabilityModuloOrdering2023, kokologiannakisGenMCModelChecker2021, kokologiannakisTrulyStatelessOptimal2022}.
Originally developed for CPU consistency, this framework has subsequently been extended to model persistency under a full-system failure model by generalizing execution graphs to \emph{execution chains}~\cite{khyzhaTamingX86TSOPersistency2021,raadPersistencySemanticsIntelx862020}.

However, existing declarative frameworks rely on an implicit assumption, namely on a per-location basis, only the last write that has persisted survives a failure and is preserved between two consecutive execution graphs in the execution chain.
This assumption no longer holds under a partial failure model.
As shown in~\Cref{sec:dsm-memory-subsystems}, persisting to the memory and surviving the failure is not the same.
An event may survive a failure even if it has not persisted, provided that it belongs to or is cached by a non-failing node.
To capture this distinction, we first propose a generalized framework for specifying declarative semantics under a partial failure model.
Our declarative model, \DDSM, is presented in~\Cref{sec:ddsm-semantics}.

\paragraph{Notations} For a given relation $r$ and set $S$, we write $r^{?}, r^{+}$ and $r^{\ast}$ for the reflexive, transitive and reflexive-transitive closure of $r$, respectively.
We write $r^{-1}$ as the inverse of $r$, $r|_S$ for the relation  $r \cap (S \times S)$, and $r_1;r_2$ for relational composition of $r_1$ and $r_2$. $[S]$ is the identity relation on $S$, i.e. $\{(x, x) \mid x \in S\}$.

\paragraph{Events}

An \textit{event} $e$ is a triple $\langle \tau, n, l \rangle$ where $n \in \mathbb{N}$ is a serial number, $l \in \labelset$ is an event label, and $\tau \in
\threadset \uplus 2^{\pnodeset} \uplus \{ \bot \}$ is called the \emph{event source}.
Intuitively, an event with the source $\bot$ is derived from the main memory, and an event with source in $2^{\pnodeset}$ is derived from the corresponding processing nodes that survive the previous system failure.
These events are initialization events, while events with source in $\threadset$ are derived from normal executions, as standard for memory consistency models.

The functions $\src, \num$ and $\lab$ return the corresponding components of an event, and the functions $\type, \location, \valr$ and $\valw$, as defined in~\Cref{def:memory-event-label}, are lifted from event labels to events (e.g. we simply write $\location(e)$ for $\location(\lab(e))$).
Besides, we define the owner of an event as follows:

\[
	\owner(e) \triangleq
	\begin{cases}
		\{\node(\src(e))\} & \src(e) \in \threadset  \\
		\src(e)            & \src(e) \in 2^{\pnodeset} \\
		\emptyset          & \src(e) = \bot
	\end{cases}
\]

We write $\eventset$ for the set of all events, and $\writeE, \readE, \flushE$ etc. for the set of all events that have the respective type.
For example, $\readE = \{ e \in \eventset \mid \type (e) = \readE \}$.
$\initset$ denotes the set of all initialization events, defined as $\initset = \{ e \in \eventset \mid \src (e) \in 2^{\pnodeset} \uplus \{\bot\} \}$.
We use sub/superscripts to restrict any set of events to a given source (e.g.  $E_{\tau} = \{ e \in E \mid \src (e) = \tau \}$), or a given location (e.g.  $E_x = \{ e \in E \mid \location (e) = x \}$).

\paragraph{Executions}

We now define a few common relations on a set of events and our generalized formulation of execution graphs.

\begin{definition}[Program Order]
  \label{def:program-order}
  Given a set of events $E$, the program order on $E$, \po, is the unique strict order such that for any events $e_1, e_2 \in E$, $(e_1, e_2) \in \po$ if and only if one of the following holds:
  \begin{itemize}
    \item $\src (e_1) = \src (e_2) \in \threadset \wedge \num (e_1) < \num (e_2)$
    \item $\src (e_1) \not\in \threadset \land \src (e_2) \in \threadset$
    \item $\src (e_1) = \bot \land \src (e_2) \in 2^{\pnodeset}$
  \end{itemize}
\end{definition}
That is, initialization events are always ordered before non-initialization events, with events in the same thread ordered w.r.t. the serial numbers.
Besides, initialization events with source $\bot$ are ordered before those with source in $2^{\pnodeset}$.

\begin{definition}[Reads-from]
	\label{def:reads-from}
	Given a set of events $E$, a relation $\rf$ on $E$ is called a \emph{reads-from}
	relation if the following holds:
	\begin{itemize}
		\item $\rf \subseteq (\writeE \cup \RMW) \times (\readE \cup \RMW \cup \RexE)$

		\item for any $r \in E \cap (\readE \cup \RMW \cup \RexE)$, there is an event $w$ such that $ (w, r) \in \rf$

		\item $\rf^{- 1}$ is a function, i.e. for any $w_1, w_2, r$, if
		      $(w_1, r) \in \rf \wedge (w_2, r) \in \rf$, then $w_1 = w_2$

		\item for every $(w, r) \in \rf$, $\location (w) = \location (r) \wedge \valw (w) = \valr (r)$
	\end{itemize}
\end{definition}

\begin{definition}[Modification Order]
\label{def:modification-order}
Given a set of events $E$, a relation $\mo$ on $E$ is called a \emph{modification order} if $\mo = \displaystyle\bigcup_{x \in \variables} \mo_x$, where $\mo_x$ is a strict total order on $E \cap (\writeE_x \cup \RMW_x)$.
\end{definition}

\begin{definition}[Execution Graph]
	\label{def:execution-graph}
	An execution graph $G \in \egraph$ is a tuple $(E, V, P, \rf, \mo)$ where
	\begin{itemize}
		\item $E \subseteq \eventset$ is a finite set of events.
		\item $V$ is a set of \emph{visible} events such that $E \cap (\initset \cup \readE \cup \RMW \cup \RexE \cup \fenceE) \subseteq V \subseteq E$.
		\item $P$ is a set of events that have \emph{persisted} such that $E \cap \initset_\bot \subseteq P \subseteq V \cap (\writeE \cup \RMW \cup \readE \cup \RexE)$.
		\item $\rf$ is a reads-from relation on $E$.
		\item $\mo$ is a modification order on $E$.
	\end{itemize}
\end{definition}

For a given execution graph $G$, we write $G. \rf$, $G.\mo$ and $G.V$ etc. to denote the corresponding components of $G$, and write $G. \po$ for the program order on $G.E$.
Additionally, we derive three components, $G.\zeta$, $G.\mu$ and $G.\theta$ as follows.
The prefix $G$ is often omitted if the context is unambiguous.
\begin{align*}
G.\zeta &\triangleq \lambda x. \operatorname{max}(\mo|_{V_x}) \\
G.\mu &\triangleq \lambda x. \operatorname{max}(\mo|_{P_x}) \\
G.\theta &\triangleq \lambda x. \displaystyle\bigcup_{e \in \operatorname{fill}(x) \setminus P}\owner(e) \quad \text{where}\\
\operatorname{fill}(x) &= \{e \mid (\zeta(x), e) \in \rf\} \cup \{\zeta(x)\}
\end{align*}

Execution graphs are abstractions of a failure-free execution.
Intuitively, the visible event set $V$ includes events that have taken effect before the system failure, which corresponds to those events that have been propagated to the cache in the operational model.
Since only writes and flushes propagate to the store buffer first, we require that $E \cap (\initset \cup \readE \cup \RMW \cup \RexE \cup \fenceE) \subseteq V$.
$\zeta (x)$ denotes the last visible store to $x$ w.r.t. the modification order.
Likewise, the set $P$ includes events that have persisted to the main memory before the failure, and the event $\mu (x)$ corresponds to the last such store to $x$.
The requirement $P \subseteq V$ ensures that an event must have been visible before it persists.
Lastly, $\theta(x)$ is derived from $\operatorname{fill}(x)$ and $P$, representing the set of processing nodes whose caches store a copy of $\zeta(x)$\footnote{At first glance, it may seem that the function $\operatorname{fill}(\cdot)$ should use $\rf \setminus \po$ instead of $\rf$, since reading from a local store buffer does not populate a cache line. However, this is not valid. Due to space limits, interested readers are referred to Appendix~\ref{appendix:additional-examples} for a counterexample.}.

Note that there are two aspects where our definition of execution graphs deviates from established formalisms.
Firstly, including $V$ in an execution graph is only necessary for systems operating under a partial failure model.
It is redundant to track which events are visible for a failure-free memory consistency model (e.g. TSO~\cite{sewellX86TSORigorousUsable2010}), or a persistency model that operates under a full-system failure model (e.g. Px86~\cite{raadPersistencySemanticsIntelx862020}).
In the former case, an execution graph can simply be assumed to be complete, so that all events have taken effect.
In the latter case, an execution graph can be partial.
Nevertheless, since every event that has not persisted is lost upon a full-system failure, whether it is visible or not, it is sound to assume all events have taken effect before the failure.
However, for DSM and systems that operate under a partial failure model, an event that is not visible before a failure occurs can still take effect after the failure as normal, provided that it belongs to a node that survives the partial failure.
It is thus necessary to record this information in the execution graph.

Secondly, the set of events that have persisted (i.e. $P$) is not constrained to durable events only as we allow reads in it.
As a comparison, in Px86, reads are not included in $P$~\cite{raadPersistencySemanticsIntelx862020}.
So in what sense does a read event \emph{persist}?
Recall that for disaggregated shared memory, reading from a remote cache or the main memory fills the local cache.
A store can survive a failure if there is a copy in the cache of a non-failing processing node.
In that regard, a read event persists if the locally stored value in its cache has been invalidated.
This is reflected in the definition of $G.\theta$ where we exclude such events in $G.P$.

Note that alternatively, we could include $G.\zeta$ and $G.\mu$ as components of an execution graph instead of $G.V$ and $G.P$, as it is more concise~\cite{khyzhaTamingX86TSOPersistency2021}.
The reason we do not formulate an execution graph in this manner is that the set $G.P$ cannot be accurately derived from $G.\mu$ and $G.\mo$, since we have allowed read events in $G.P$.

To model the behavior of DSM, we need to preserve events that have not taken effect before the failure, and also propagate stored values in the caches and values that have persisted to the post-failure execution.
The definition of reachability under a chain of execution graphs should also be altered accordingly.
Here we first define how events are preserved between consecutive executions.

\begin{definition}
\label{def:preserved-events}
For a given execution graph $G$ and a failure $\Xi \subseteq \nodeset$, the induced post-failure memory state, written $m(G, \Xi)$, is defined as follows:
\[
	m (G, \Xi) \triangleq \lambda x. \left\{ \begin{array}{ll}
		0               & \volatile(\region(x)) \land \region(x) \in \Xi \\
		\valw (\mu (x)) & \otherwise
	\end{array} \right.
\]
The preserved event set, written $\nabla(G, \Xi)$, is defined as $\displaystyle\bigcup_{x \in \variables} \nabla_x(G, \Xi)$, where
\begin{align*}
  \nabla_x(G, \Xi) &= \{(\bot, 0, \writeE(x, m(G, \Xi)(x)))\} \\
  &\cup \{(\theta(x) \setminus \Xi, 0, \writeE(x, \valw(\zeta(x)))) \mid \theta(x) \setminus \Xi \neq \emptyset\} \\
  &\cup \{e \mid e \in E_x \setminus V_x \land \node(\src(e)) \not\in\Xi\}
\end{align*}
\end{definition}

$\nabla(G,\Xi)$ includes a set of initialization events derived from $G$, which consists of the induced post-failure memory state, indicated by the source $\bot$, and the locally stored values in the cache, indicated by the initialization event with source $\theta(x) \setminus \Xi$.
It also includes non-initialization events in $G$ that have not taken effect before the failure.
In particular, suppose that $\Xi = \nodeset$, i.e. the failure is full-system.
The preserved event set is then reduced to:
\[
\nabla(G, \Xi) = \bigcup_{x \in \variables}  \{(\bot, 0, \writeE(x, m(G, \Xi))(x))\}
\]
Only the last stores that have persisted are preserved in the post-failure execution. If we further assume that all memories are non-volatile, $m(G, \Xi)(x)$ is reduced to $\valw(\mu(x))$.
This corresponds to how full-system failures are characterized by an existing model for NVMM~\cite{khyzhaTamingX86TSOPersistency2021}, and our framework can be regarded as a generalization that handles partial failures.

\begin{definition}
  For a set of events $E$, thread identifier $\tau \in \threadset$ and event label $l \in \labelset$, we write $\add(E, \tau, l)$ to denote the set $\{E \cup \{ (\tau, i, l) \} \mid i > \operatorname{max} (\{ \num (e) \mid e \in E_{\tau} \})\}$
\end{definition}

\begin{definition}\label{def:graph-generated-by}
  An execution graph $G$ is generated by a program $P$ from the initial state
  $q$ and event set $E_0$ to final state $q'$, if $G.E \cap \initset \subseteq E_0$ and $(q, E_0) \rightsquigarrow^{\ast} (q', G.E)$, where $\rightsquigarrow$ is defined by the following rules
  \[
    \inferrule{q \xrightarrow{\tau, l}_{P} q' \quad E' \in \add(E, \tau, l)}
              {(q, E) \rightsquigarrow (q', E')}
    \quad
    \inferrule{q \xrightarrow{\varepsilon}_{P} q'}
              {(q, E) \rightsquigarrow (q', E)}
  \]
\end{definition}

\begin{definition}
  \label{def:declarative-model}
  A declarative model $D$ is a subset of $\egraph$.
  If an execution graph $G \in D$, we say $G$ is $D$-consistent.
\end{definition}

We now define reachability of a program state under a declarative model.
Following existing works, reachability is defined using a series of execution graphs (also referred to as an execution \emph{chain}), where each execution graph in it signifies a failure-free execution.

\begin{definition}
  \label{def:declarative-reachability}
  For a given program $P$, a program state $q \in Q_P$ is reachable under the declarative model $D$ if there are execution graphs $G_1, \ldots, G_n \in \egraph$, program states
  $ q_1, \ldots, q_{n}, q_1', \ldots, q_{n}' \in Q_P$ and failures $\Xi_1, \Xi_2, \ldots, \Xi_{n - 1} \subseteq \nodeset$
  such that
  \begin{enumerate}
    \item $q_1 \in Q_{0, P}$ and $q_{n}' = q$

    \item $G_1$ is generated by $P$ from initial state $q_1$ and event set $E_0$ to final state $q_1'$, where $E_0 = \{(\bot, 0, \writeE(x, 0)) \mid x \in \variables\}$

    \item For all $1 < i \leqslant n$, $G_i$ is generated by $P$ from initial state $q_{i}$ and event set $\nabla(G_{i-1}, \Xi_{i-1})$ to final state $q_{i}'$.

    \item For all $1 \leqslant i \leqslant n$, $G_i$ is $D$-consistent

    \item For all $1 \leqslant i < n$, $q_{i}' \xrightarrow{\Xi_{i}}_{P} q_{i+1}$

  \end{enumerate}
\end{definition}

The notion of refinement and equivalence in~\Cref{def:refinement} is naturally lifted to declarative models.

\section{The \DDSM Declarative Model}
\label{sec:ddsm-semantics}

In this section, we present \DDSM, the declarative counterpart of \DSM.
We first define $\fr$, a common relation defined for weak memory models with per-location coherence.

\begin{definition}[From-Read]
  \label{def:from-read}
  Given an execution graph $G$ and a strict partial order $S$ on $G.E$,
  the from-read relation \fr on $G$ w.r.t. $S$ is defined by:
  \[ G.\fr (S) = \bigcup_{x \in \variables} ([E_x] ; \rf^{- 1} ; S ; [\writeE_x \cup \RMW_x]) \setminus [E] \]
\end{definition}

\begin{definition}
  \label{def:ddsm}
  An execution graph $G$ is \DDSM-consistent w.r.t. the strict order $\tpo$ on $G.E$ if all axioms in~\Cref{fig:ddsm-axioms} hold.

  An execution graph $G$ is \DDSM-consistent if it is \DDSM-consistent w.r.t. some strict order.
\end{definition}

\begin{figure}[t]
  \begin{center}
    \renewcommand{\arraystretch}{1.15}
    \begin{tabular}{>{\raggedright\arraybackslash}p{0.8\linewidth}r}
      \hline
      \textbf{\DDSM Axioms} &  \\
      \hline
      \hline
      $\tpo$ is total on $G.E \setminus \readE$ & \target{ddsm-total}{\textsc{(tso-total)}} \\
      \hline
      $G.\mo \subseteq \tpo$ & \target{ddsm-mo}{\textsc{(tso-mo)}} \\
      \hline
      $G.\rf \subseteq \tpo \cup G.\po$ & \target{ddsm-rf}{\textsc{(tso-rf)}} \\
      \hline
      $G.\po \setminus ((\writeE \cup \flushE) \times \readE) \subseteq \tpo$ & \target{ddsm-po}{\textsc{(tso-po)}} \\
      \hline
      $G.\fr(\tpo) \subseteq \tpo$ & \target{ddsm-fr}{\textsc{(tso-fr)}} \\
      \hline
      $G.\fr(\tpo) ; G.\po$ is irreflexive & \target{ddsm-coherence}{\textsc{(tso-coh)}} \\
      \hline
      $\domain(\tpo ; [G.V]) \subseteq G.V$ & \target{ddsm-visible}{\textsc{(dsm-visible)}} \\
      \hline
      $\forall x \in \variables$. $\domain([\writeE_x \cup \RMW_x \cup \readE_x \cup \RexE_x]; \tpo; [G.P_x]) \subseteq G.P$ & \target{ddsm-persist-tpo}{\textsc{(dsm-persist)}} \\
      \hline
      $\forall x \in \variables$. $\domain([\writeE_x \cup \RMW_x \cup \readE_x \cup \RexE_x]; \tpo ; [G.V \cap \flushE_x]) \subseteq G.P$ & \target{ddsm-persist-flush}{\textsc{(dsm-flush)}} \\
      \hline
    \end{tabular}
  \end{center}
  \caption{Axioms of the Declarative Model \DDSM.}
  \Description{Axioms of the Declarative Model \DDSM.}
  \label{fig:ddsm-axioms}
\end{figure}

The axioms \link{ddsm-total}, \link{ddsm-mo}, \link{ddsm-rf}, \link{ddsm-po}, \link{ddsm-fr} and \link{ddsm-coherence} describe a standard TSO model~\cite{sewellX86TSORigorousUsable2010}.
The only extension is in~\link{ddsm-po} where flushes are also taken into account as they might reorder with a later load under x86-TSO~\cite{raadPersistencySemanticsIntelx862020}.
The axioms \link{ddsm-visible}, \link{ddsm-persist-tpo}, and \link{ddsm-persist-flush} are our additions to model DSM systems.

\link{ddsm-visible} requires that the visible event set $V$ is prefix-closed w.r.t. the total store order $\tpo$.
Recall that in~\Cref{def:execution-graph}, events in $E$ except for stores and flushes are always visible.
\link{ddsm-visible} and~\link{ddsm-rf} together ensure that stores read by a remote load must be visible.
Likewise, \link{ddsm-persist-tpo} requires that any event that precedes an event in $P$ w.r.t. the per-location total store order $\tpo$ should also have persisted.
This characterizes the fact that for each variable, the persist order and visibility order should coincide.
\link{ddsm-persist-flush} characterizes the effect of flushes and the interplay of $V, P$ and $\tpo$ where any events preceding a visible flush to the same variable should have persisted.

\begin{figure}[t]
	\begin{subfigure}[t]{0.35\textwidth}
		\centering
		\begin{tikzpicture}[executiongraph]
			\node[persisted, label={left:$\bot$}] (W_x0) {$\writeE(x, 0)$};
			\node[visible] (W_x1) [below left=1.2cm and 0.2cm of W_x0] {$\writeE(x, 1)$};
			\node[visible] (R_x1) [below right=1.2cm and 0.2cm of W_x0] {$\readE(x, 1)$};

			\node[failed, fit=(W_x1), label={left:$\lightning$}] (failed_n1) {};

			\draw[solidarrow] (W_x0) -- (W_x1);
			\draw[moarrow, bend right=30] (W_x0) to node [left] {\mo} (W_x1);
			\draw[solidarrow] (W_x0) -- (R_x1);
			\draw[rfarrow] (W_x1) to node[above] {\rf} (R_x1);
		\end{tikzpicture}
		\caption{}
		\label{fig:graph-dsm-example-a-era-1}
	\end{subfigure}
	\hfill
	\begin{subfigure}[t]{0.3\textwidth}
		\centering
		\begin{tikzpicture}[executiongraph]
			\node[persisted, label={left:$\bot$}] (W_x0) {$\writeE(x, 0)$};
			\node[visible, label={left:$\eta_2$}] (W_x1) [below=0.7cm of W_x0] {$\writeE(x, 1)$};
			\node[visible] (W_x1_again) [below=0.7cm of W_x1] {$\writeE(x, 1)$};

			\node[failed, fit=(W_x1_again), label={left:$\lightning$}] (failed_n1) {};

			\draw[solidarrow] (W_x0) -- (W_x1);
			\draw[moarrow, bend left=30] (W_x0) to node [right] {\mo} (W_x1);
			\draw[solidarrow] (W_x1) -- (W_x1_again);
			\draw[moarrow, bend left=30] (W_x1) to node [right] {\mo} (W_x1_again);
		\end{tikzpicture}
		\caption{}
		\label{fig:graph-dsm-example-a-era-2}
	\end{subfigure}
	\hfill
	\begin{subfigure}[t]{0.3\textwidth}
		\centering
		\begin{tikzpicture}[executiongraph]
			\node[persisted, label={left:$\bot$}] (W_x0) {$\writeE(x, 0)$};
			\node[visible] (R_x0) [below= of W_x0] {$\readE(x, 0)$};

			\draw[solidarrow] (W_x0) -- (R_x0);
			\draw[rfarrow, bend left=30] (W_x0) to node [right] {\rf} (R_x0);
		\end{tikzpicture}
		\caption{}
		\label{fig:graph-dsm-example-a-era-3}
	\end{subfigure}
	\caption{Execution graphs corresponding to the litmus test in~\Cref{fig:dsm-example-a}. Suppose $\eta_1$ and $\eta_2$ are the processing nodes of the two threads. The \highlight{\text{highlight}} indicates that an event has persisted, i.e. it is in $G.P$. The solid edges indicate program orders. Events enclosed by $\lightning$ belong to a failed node. All events in this example are visible.}
	\Description{Execution graphs corresponding to the litmus test in~\Cref{fig:dsm-example-a}.}
	\label{fig:graph-dsm-example-a}
\end{figure}
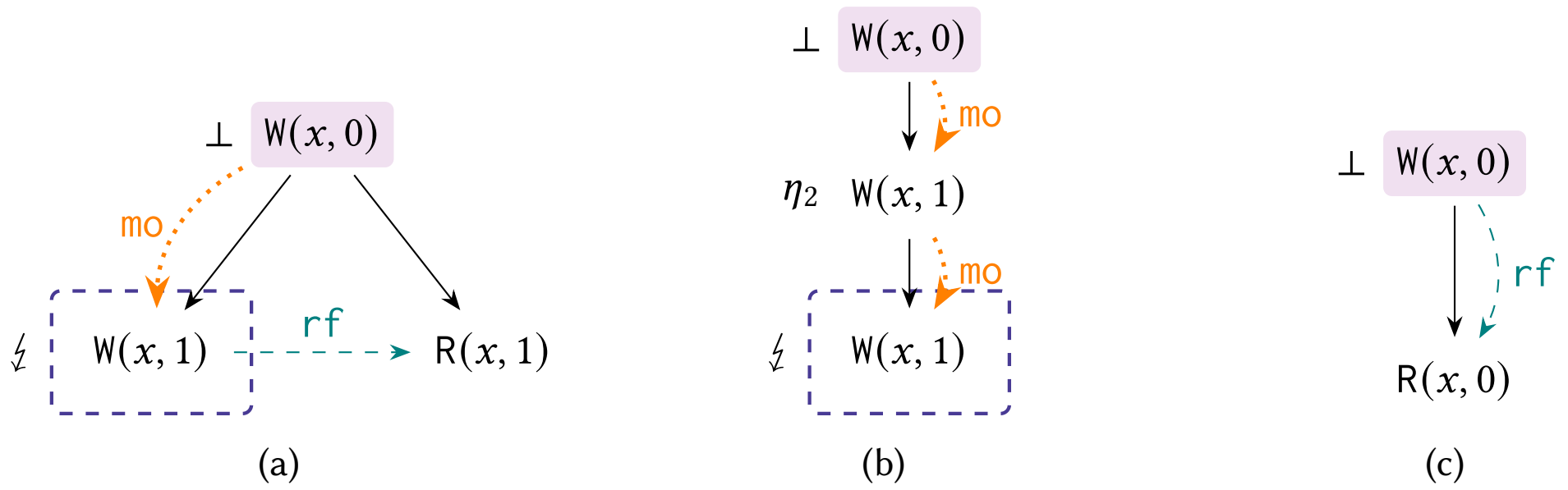

\begin{example}
  \label{example:dsm-graph-a}
  \Cref{fig:graph-dsm-example-a} depicts the execution chain corresponding to the litmus test in~\Cref{fig:dsm-example-a}, where $x$ resides on a non-volatile memory node.
  In that case, as explained in~\Cref{example:dsm}, the behavior is witnessed by two partial failures and three failure-free executions.
  Each of the executions is then represented by an execution graph.

  In the first execution graph, $\writeE(x,1)$ is the last visible write to $x$ w.r.t. $G.\mo$, and is thus $G.\zeta(x)$.
  Although $\eta_1$ fails, since the read $\readE(x, 1)$ is not in $G.P$, we have $\eta_2 \in G.\theta(x)$.
  According to~\Cref{def:preserved-events}, an initialization event with source $\eta_2$ is added to the second graph, representing the fact that the value $1$ is cached by $\eta_2$.

  The write $\writeE(x, 1)$ is issued again in the second execution, which becomes the last visible write $G.\zeta(x)$.
  However, since it does not persist, we have $\eta_1 \not\in G.\theta(x)$ and the write is lost upon failure.
  As a result, only $\writeE(x, 0)$ is preserved to the third graph, where it is read by the second read.
\end{example}

\begin{figure}[t]
	\begin{subfigure}[t]{0.55\textwidth}
		\centering
		\begin{tikzpicture}[executiongraph]
			\node[persisted, label={left:$\bot$}] (W_x0) {$\writeE(x, 0)$};
			\node[persisted, label={left:$\bot$}] (W_y0) [right=of W_x0] {$\writeE(y, 0)$};
			\node[persisted, visible] (W_y1) [below left=1cm and 0.15cm of W_x0] {$\writeE(y, 1)$};
			\node[visible] (Flush) [below=1cm of W_y1] {$\flushE(y)$};
			\node[visible] (CAS) [below=1cm of Flush] {$\RMW(x, 2, 1)$};
			\node[visible] (W_x2) [below right=1cm and 0.15cm of W_y0] {$\writeE(x, 2)$};
			\node[visible] (R_x1) [below=1cm of W_x2] {$\readE(x, 1)$};

			\node[failed, fit=(W_x0) (W_y0) (W_y1), label={above:$\lightning$}] (failed_n1) {};

			\draw[solidarrow] (W_x0) -- (W_x2);
			\draw[solidarrow] (W_x0) -- (W_y1);
			\draw[solidarrow] (W_y0) -- (W_x2);
			\draw[solidarrow] (W_y0) -- (W_y1);
			\draw[solidarrow] (W_y1) -- (Flush);
			\draw[solidarrow] (W_x2) -- (R_x1);
			\draw[solidarrow] (Flush) -- (CAS);

			\draw[rfarrow, bend right=15] (CAS) to node[above] {\rf} (R_x1);
			\draw[rfarrow, bend right=10] (W_x2) to node[above] {\rf} (CAS);

			\draw[moarrow, bend left=15] (W_y0) to node [below] {\mo} (W_y1);
			\draw[moarrow, bend left=15] (W_x0) to node [below] {\mo} (W_x2);
			\draw[moarrow, bend left=15] (W_x2) to node [below] {\mo} (CAS);
		\end{tikzpicture}
		\caption{}
		\label{fig:graph-dsm-example-b-era-1}
	\end{subfigure}
  \hfill
	\begin{subfigure}[t]{0.4\textwidth}
		\centering
		\begin{tikzpicture}[executiongraph]
			\node[persisted, label={left:$\bot$}] (W_x0) {$\writeE(x, 0)$};
			\node[persisted, label={left:$\bot$}] (W_y0) [right=of W_x0] {$\writeE(y, 0)$};

			\node[visible, label={left:$\eta_1, \eta_2$}] (W_x1) at ($ (W_x0)!0.5!(W_y0) + (0,-1.2cm) $) {$\writeE(x, 1)$};
			\node[visible] (R_y0) [below=1cm of W_x1] {$\readE(y, 0)$};
			\node[visible] (R_x1) [below=1cm of R_y0] {$\readE(x, 1)$};

			\draw[solidarrow] (W_x0) -- (W_x1);
			\draw[solidarrow] (W_y0) -- (W_x1);
			\draw[solidarrow] (W_x1) -- (R_y0);
			\draw[solidarrow] (R_y0) -- (R_x1);

			\draw[rfarrow, bend left=10] (W_y0) to node[right] {\rf} (R_y0);
			\draw[rfarrow, bend right=30] (W_x1) to node[left] {\rf} (R_x1);

			\draw[moarrow, bend left=15] (W_x0) to node [above] {\mo} (W_x1);
		\end{tikzpicture}
		\caption{}
		\label{fig:graph-dsm-example-b-era-2}
	\end{subfigure}
	\caption{Execution graphs corresponding to the litmus test in~\Cref{fig:dsm-example-b}.}
	\Description{Execution graphs corresponding to the litmus test in~\Cref{fig:dsm-example-a}.}
	\label{fig:graph-dsm-example-b}
\end{figure}
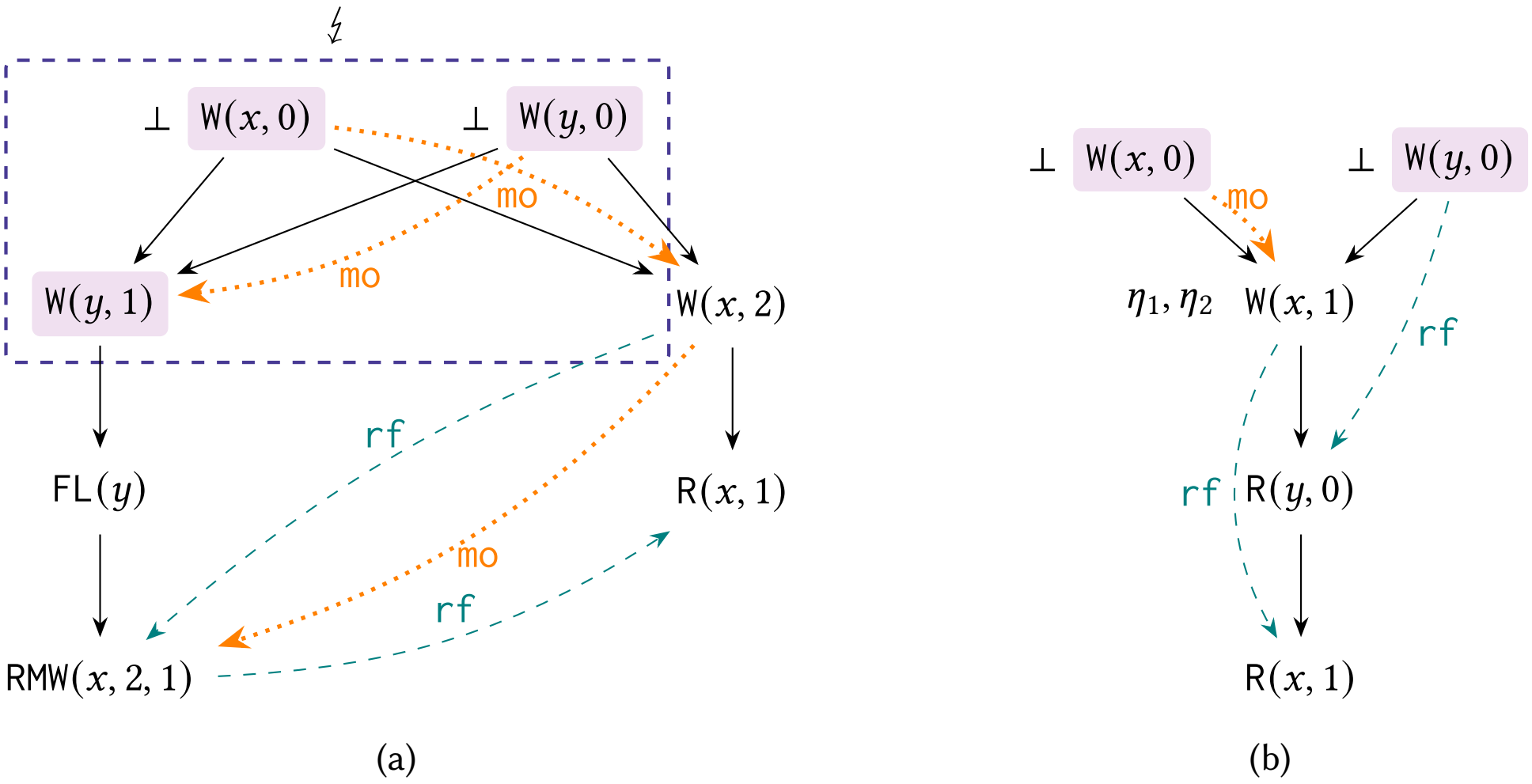

\begin{example}
  \label{example:dsm-graph-b}
  \Cref{fig:graph-dsm-example-b} depicts one of the execution chains corresponding to the litmus test in~\Cref{fig:dsm-example-b}, which involves only a single failure of a memory node. It is assumed that $x$ and $y$ both reside on a volatile memory node.

  Since $\flushE(y)$ has taken effect, \link{ddsm-persist-flush} ensures that $\writeE(y, 1)$ must have persisted, i.e. it is $G.\mu(y)$.
  However, since the volatile memory node has failed, it is not preserved per~\Cref{def:preserved-events}.
  On the other hand, $G.\zeta(x)$ is the event $\RMW(x, 2, 1)$ which is also read by $\readE(x, 1)$.
  As a result, we have $G.\theta(x) = \{\eta_1, \eta_2\}$ and an initialization event with source $\{\eta_1, \eta_2\}$ is added to the second graph, where it can be read by a later load.
  Note that the same behavior is valid if $\RMW(x, 2, 1)$ has persisted, provided that the read $\readE(x, 1)$ in the first execution graph has not persisted.
  In that case, $G.\theta(x) = \{\eta_2\}$ and the second execution can still observe $\writeE(x, 1)$.
\end{example}

\paragraph{Equivalence of the Operational and Declarative Semantics}

The declarative model \DDSM is \emph{equivalent} to the operational model \DSM, i.e. they admit the same set of reachable states.
To prove their equivalence, we leverage an intermediate model \ODSM, where its memory states consist of a pair comprising a \DDSM-consistent execution graph and the corresponding total store order.
Due to space limits, we refer interested readers to Appendix~\ref{appendix:proof-declarative} for the proof details.

\begin{theorem}
  \label{thm:ddsm-equiv-dsm}
  The declarative model $\DDSM$ and the operational model $\DSM$ are equivalent.
\end{theorem}

\section{Alternative Models}

\label{sec:variants}

The models in~\Cref{sec:dsm-memory-subsystems,sec:ddsm-semantics} are formulated to demonstrate the semantics of partial failures under x86-TSO~\cite{guoCXLMCModelChecking2026,leeVerifyingCrashConsistency2025}.
However, as discussed in~\Cref{sec:intro}, existing researches in the literature make diverse, and sometimes contradictory, assumptions on the implementation of DSM.
In this section, we apply our framework to formalize a few DSM models induced by such assumptions on specific features (e.g. prefetching and non-coherent cache).
We present these models by substituting transition rules in~\Cref{fig:dsm-rules} with alternative ones, as operational models are more straightforward to formulate and facilitate reasoning about reachability.
We study the strength of these alternative models compared to \DSM model, which is crucial for reasoning about the correctness of existing DSM systems developed under different assumptions.

\subsection{Write-back Policy}

\label{sec:dsm-lwb}

\DSM caches are coherent per~\Cref{lem:dsm-cache-coherence}.
Cache coherence guarantees that the \link{DSM-CRead} rule can read from any non-empty cache.
Note that in~\Cref{sec:dsm-memory-subsystems} it is assumed that a dirty cache line can be shared among different nodes.
In reality, the hardware might enforce a more constrained write-back policy.
For example, a DSM system managed by CXL employes a MESI-style cache coherence protocol where a remote load triggers a cache line write-back~\cite{CXL40Specification2025}.

To model this behavior, consider the following alternative rule for \link{DSM-CRead}, which is derived from the LWB rule in~\cite{assaProgrammingModelDisaggregated2026}.
It specifies that reading from a remote cache must persist the value to the main memory first\footnote{Hereafter the distinction between the transition rules in the alternative model and \DSM is \highlight{\text{highlighted}}.}.
\begin{equation*}
    \inferrule{
        B(\tau) = b \quad \writeE(x, \_) \not\in b \\\\
        \highlight{C(\eta)(x)=v} \quad \eta = \node(\tau)  \\\\
        C' = C[\eta \mapsto (C(\eta)[x \mapsto v])]
      }{
        (B, C, m) \xrightarrow{\tau,\,\readE(x, v)} (B, C', m)
      }
  \tag{\target{DSM-LWB}{\textsc{LWB}}}
\end{equation*}

Since the premise of \link{DSM-LWB} requires that the value must be present in the local cache, reading from remote caches is only possible via~\link{DSM-MRead} after the value persists to the main memory by \link{DSM-Persist}.
We denote the memory subsystem obtained from \DSM by replacing \link{DSM-CRead} with \link{DSM-LWB} as \DSMLWB.
The following theorem asserts that \DSMLWB is a strictly stronger model compared to \DSM.

\begin{theorem}
  \label{thm:dsm-strict-refines-lwb}
  \DSMLWB $\prec$ \DSM
\end{theorem}

\begin{proof}
	It can be easily proved by induction that any valid trace under \DSMLWB is valid and reaches the same state under \DSM.
	Indeed, if the premise of \link{DSM-LWB} is satisfied, so is the premise of \link{DSM-CRead}.
	We show that \DSMLWB strictly refines \DSM with the program in~\Cref{fig:dsm-lwb-example}.
	Suppose that all memory nodes are non-volatile.
	It is possible to observe the indicated behavior under \DSM. However, the same outcome is disallowed under \DSMLWB.
	This is because for $b$ to read the value $1$, the store $n \assigns 1$ in the first processing node must have been executed, which is only possible if $c$ reads the value $1$.
	Since this is a remote load, the \link{DSM-LWB} rule then ensures that $m = 1$ has persisted to the main memory.
	Therefore, we have $n = 1 \Rightarrow m = 1$ as an invariant under \DSMLWB.
\end{proof}

\begin{figure}[t]

  \begin{subfigure}[t]{0.48\linewidth}
    \centering
    \begin{concurrentcode}
      c \assigns m; & a \assigns m; \expected{// 0}           \\
      \IF c = 1\THEN & b \assigns n; \expected{// 1}            \\
      \qquad n \assigns 1; & m \assigns 1; \\
    \end{concurrentcode}
    \caption{}
    \label{fig:dsm-lwb-example}
  \end{subfigure}
  \hfill
  \begin{subfigure}[t]{0.48\linewidth}
    \centering
	  \begin{concurrentcode}
		  y \assigns 1; & a \assigns y; \expected{// 0}           \\
		  \FLUSH y;     & b \assigns x; \expected{// 1}            \\
		  x \assigns 1; & c \assigns y; \expected{// 0}
	  \end{concurrentcode}
    \caption{}
    \label{fig:dsm-nc-example}
  \end{subfigure}

  \caption{Litmus tests for \DSMLWB and \DSMNC.}
  \Description{Litmus tests for \DSMLWB and \DSMNC.}
  \label{fig:dsm-lwb-nc-example}
\end{figure}

\subsection{Non-coherent Cache}

\label{sec:dsm-nc}

A system equipped with disaggregated shared memory is supposed to be in a single coherence domain.
Besides, cache coherence is also required by the CXL specification~\cite{CXL40Specification2025}.
In reality though, providing cache coherence across machines relies on a highly complicated and expensive cache-line back-invalidation mechanism, so there is no hardware implementation of coherent DSM available at the time of writing~\cite{zhongMyCXLPool2025}.
As a result, some of the existing DSM systems assume that the caches are non-coherent and resort to software-based solutions~\cite{yangUnlockingPotentialCXL2025,jainMemorySharingCXL2024,huangTigonDistributedDatabase2025}.
In that case, we can obtain from \DSMLWB an alternative, non-coherent programming model, denoted as \DSMNC, by modifying the function \emph{update} as $\operatorname{update} (C, \eta, x, v) = C[\eta \mapsto C(\eta) [x \mapsto v]]$, i.e. the remote cache lines are not invalidated by stores any more.
Besides, the \link{DSM-MRead} rule is accordingly replaced by the following rule.

\begin{equation*}
	\inferrule{
		B(\tau) = b \quad \writeE(x, \_) \not\in b \\\\
		\highlight{C(\eta)(x)=\bot} \quad m(x) = v \quad \eta = \node(\tau) \\\\
		C' = C[\eta \mapsto (C(\eta)[x \mapsto v])]
	}{
		(B, C, m) \xrightarrow{\tau,\,\readE(x, v)} (B, C', m)
	}
	\tag{\target{DSM-MReadNC}{\textsc{MReadNC}}}
\end{equation*}

It is interesting to consider how the lack of cache coherence influences the memory models.
At first glance, the non-coherent model should be strictly weaker than the coherent one.
After all, there are some existing consistency models proposed for non-coherent memory, such as Location Consistency (LC), which has been proven to be strictly weaker than the coherent counterpart~\cite{gaoLocationConsistencyaNew2000}.
In a failure-free execution, \DSMNC does simulate \DSM by regarding the non-coherent caches as another layer of store buffers.
However, we note that these models are incomparable if system failures are taken into consideration.

\begin{theorem}
  $\DSM$ and $\DSMNC$ are incomparable.
  \label{thm:dsm-incomparable-dsmnc}
\end{theorem}

\begin{proof}
	We demonstrate their incomparability with two examples.
	Consider the program in~\Cref{fig:dsm-nc-example} and assume all memory nodes are non-volatile. If $a$ reads from $y$ before the write $y \assigns 1$ in the first node, it is possible for $c$ to read the stale value of $y = 0$ under \DSMNC from the local cache of the second node.
	However, this behavior is invalid under \DSM, since $b$ reading the value $1$ entails that the write to $y$ has persisted, and thus $b = 1 \Rightarrow c = 1$ is an invariant.

	On the other hand, consider the program in~\Cref{fig:dsm-example-a} and assume all memory nodes are non-volatile.
	We have shown that the indicated behavior is observable under \DSM in~\Cref{example:dsm}.
	For \DSMNC, though, since $a$ could only read from the main memory, reading the value $1$ entails that $x$ has persisted.
	It is therefore impossible for $b$ to read $0$.
	The indicated behavior is thus invalid under \DSMNC.
\end{proof}

\subsection{Cache-line Poisoning}

\label{sec:dsm-psn}

In \DSM, failures of memory nodes are independent from failures of processing nodes.
It is thus possible that a store can only survive the failure if it does not persist and remain in the cache, as indicated by~\Cref{example:dsm}.
Cache line poisoning is a mechanism where cache lines are marked as poisoned if the corresponding node fails.
It is supported by the CXL specification~\cite{assaProgrammingModelDisaggregated2026,CXL40Specification2025}.
We can obtain a variant of \DSM that is equipped with poisoning mechanism, denoted as \DSMPSN, by modifying the $\operatorname{reset}_C$ function in~\Cref{fig:dsm-rules} as follows:

\begin{equation*}
	\operatorname{reset}_C (C, \Xi) = \lambda \xi . \lambda x. \left\{ \begin{array}{cc}
		\bot       & \xi \in \Xi \lor \highlight{\region(x) \in \Xi} \\
		C (\xi)(x) & \otherwise
	\end{array} \right.
	\tag{\target{DSM-PSN}{\mathsc{PSN}}}
\end{equation*}

That is, if a memory node $\eta \in \mnodeset$ fails, all cached values of the variables residing on $\eta$ are invalidated\footnote{Since it is assumed that memory nodes and processing nodes are disjoint (see~\Cref{sec:preliminaries}), we only consider poisoning caused by memory node failures here. In reality, the failures of processing nodes might similarly cause cache line poisoning.}.
It has been shown that \link{DSM-PSN} invalidates some \DSM behaviors~\cite{assaProgrammingModelDisaggregated2026}.
However, it is still unclear if the converse is true.
Here we confirm that the \DSMPSN and \DSM models are in fact incomparable.

\begin{theorem}
  $\DSM$ and $\DSMPSN$ are incomparable.
  \label{thm:dsm-incomparable-dsmpsn}
\end{theorem}

\begin{proof}
We show their incomparability with two examples.
Consider the program in~\Cref{fig:dsm-psn-example} and
assume that $x$ resides on a non-volatile memory node.
The indicated behavior is observable under \DSMPSN if the memory node fails after $a$ reads $1$, but before $x$ persists.
In that case, the cached value of $x$ is lost and $b$ could read the value $0$.
However, $b$ can only read the value $1$ under \DSM, whether from the cache or the main memory, since the \CAS operation can only succeed once.

Conversely, the behavior in~\Cref{fig:dsm-example-b} has been shown to be valid under \DSM in~\Cref{example:dsm},
assuming both $x$ and $y$ reside on the same volatile memory node.
Since the \CAS instruction ensures that $x$ is only written once,
this behavior is invalid under \DSMPSN, because the failure invalidates all cached values of both $x$ and $y$.
\end{proof}

\begin{figure}[t]
  \centering
  \begin{subfigure}[t]{0.48\linewidth}
    \centering
	  \begin{concurrentcode}
		   $\CAS(\text{x}, 2, 1)$; & x \assigns 2;              \\
                                    & a \assigns x; \expected{// 1}               \\
		                            & b \assigns x; \expected{// 0}
	  \end{concurrentcode}
    \caption{}
    \label{fig:dsm-psn-example}
  \end{subfigure}
  \hfill
  \begin{subfigure}[t]{0.48\linewidth}
    \centering
	  \begin{concurrentcode}
    y \assigns 1; & x \assigns 2;               \\
    \FLUSH y;     & z \assigns 2;               \\
    $\CAS(\text{x}, 2, 1)$;             & a \assigns x; \expected{// 1}               \\
    \FLUSH x;     & b \assigns z; \expected{// 1}               \\
    $\CAS(\text{z}, 2, 1)$;             & c \assigns y; \expected{// 0}               \\
                  & d \assigns x; \expected{// 1}
	  \end{concurrentcode}
    \caption{}
    \label{fig:dsm-nt-example}
  \end{subfigure}
  \caption{Litmus tests for \DSMPSN, \CXL and \DSMNT.}
  \Description{Litmus tests for \DSMPSN, \CXL and \DSMNT.}
  \label{fig:dsm-dsmpsn-incomparability}
\end{figure}

\subsection{Cache Fill Policy}

\label{sec:dsm-cache-fill}

A notable feature of \DSM is that it allows both cache-to-cache (C2C) and memory-to-cache (M2C) transfers to fill a cache line, as shown by the \link{DSM-CRead}, \link{DSM-MRead} and \link{DSM-RMWFail} rules, where the read value is propagated back to the local cache from a remote cache or the main memory.
The \DSMLWB and \DSMNC models that we discussed above are examples where C2C transfers are disallowed.

Cache fill policies like these are irrelevant under a full-system failure model, since they do not affect whether a store persists or not before a failure.
For instance, the persistent buffer in the Px86 model only receives pending writes from the store buffers and propagates to the main memory.
If we additionally require the current value to be propagated back to the beginning of the persistent buffer when reading from the main memory, the model thus obtained is clearly equivalent.
However, such policies do have an impact under \DSM, as shown by the aforementioned alternative models.

Here we consider another variant of \DSM that allows C2C transfer but forbids M2C transfer to fill the cache line.
This model is acquired by adapting the \CXL programming model proposed recently to a shared memory setting by following the authors' instructions given in~\cite{assaProgrammingModelDisaggregated2026}.
\CXL differs from \DSM in that \link{DSM-MRead} is replaced by the following rule\footnote{It corresponds to the \texttt{LOAD-from-M} transition rule in the original CXL0 model.}.
\begin{equation*}
    \inferrule{
        B(\tau) = b \quad \writeE(x, \_) \not\in b \\\\
        \forall \xi. C(\xi)(x)=\bot \quad m(x) = v \quad \highlight{C' = C}
      }{
        (B, C, m) \xrightarrow{\tau,\,\readE(x, v)} (B, C', m)
      }
  \tag{\target{DSM-MReadNT}{\textsc{MReadNT}}}
\end{equation*}

Note that reading from the main memory no longer fills the local cache.
This is similar to a \emph{non-temporal load} instruction available on some platforms for optimization purposes.
Though both intend to model the disaggregated shared memory, we show that \DSM is strictly weaker than \CXL.

\begin{theorem}\label{thm:cxl0-refines-dsm}
  $\CXL \prec \DSM$.
\end{theorem}
\begin{proof}[Proof Sketch]
  \DSM forwardly simulates \CXL by adding a silent \link{DSM-Persist} after each \link{DSM-MRead} to invalidate the cache lines.

  We show that \CXL strictly refines \DSM with the example in~\Cref{fig:dsm-nt-example}.
  Suppose $x, y$ and $z$ reside on the same volatile memory node.
  The indicated behavior is observable under \DSM: if $a$ reads $x = 1$ from the memory after the flush to $x$, it stores the value in the cache of the second processing node.
  Therefore, $d$ is able to read the cached value $1$ even if the memory node fails.

  However, since \link{DSM-MReadNT} does not propagate the read value to the local cache, after the memory failure that resets all shared variables to $0$, $d$ can only read the reset value $0$.
  Note that even if $a$ reads $x = 1$ before it persists, the flush would write it back to the memory.
  Therefore, the behavior is invalid under \CXL.
\end{proof}

We have confirmed with the authors that \CXL is only intended to be a theoretical model.
While we believe a model that allows M2C transfer to fill the cache line is more intuitive and closer to the real-world system setup, note that it is safe to assume \DSM semantics while developing a system targeting \CXL.
The refinement result in~\Cref{thm:cxl0-refines-dsm} guarantees that safety under \DSM entails safety under \CXL.

We next examine an alternative model called \DSMNT where both C2C and M2C fills are disallowed.
It can be obtained from \CXL by additionally replacing \link{DSM-CRead} with the \link{DSM-CReadNT} rule shown below.
At first glance, \DSMNT seems to be even stronger than \CXL, given that we have shown relaxing either C2C or M2C transfer could strengthen the model.
However, \Cref{thm:dsm-incomparable-dsmnt} shows that \DSMNT and \DSM are in fact incomparable.

\begin{equation*}
    \inferrule{
        B(\tau) = b \quad \writeE(x, \_) \not\in b \\\\
        \exists \xi. C(\xi)(x)=v \quad \highlight{C' = C}
      }{
        (B, C, m) \xrightarrow{\tau,\,\readE(x, v)} (B, C', m)
      }
  \tag{\target{DSM-CReadNT}{\textsc{CReadNT}}}
\end{equation*}

\begin{theorem}
  $\DSM$ and $\DSMNT$ are incomparable.
  \label{thm:dsm-incomparable-dsmnt}
\end{theorem}

Indeed, the behavior in~\Cref{fig:dsm-nt-example} is still unobservable under \DSMNT, since like \CXL, it does not cache values read from the memory.
To show that $\DSMNT \not\preccurlyeq \DSM$, consider the program in~\Cref{fig:dsm-psn-example}.
Suppose $x$ resides on a volatile memory node.
Since \DSMNT does not cache the read value, it is possible for $b$ to read $0$ after the memory node fails.
However, as shown in the proof of ~\Cref{thm:dsm-incomparable-dsmpsn}, this behavior is invalid under \DSM.

\subsection{Prefetching}

\label{sec:dsm-prefetch}

Modern processors are able to acquire copies of cache lines ahead-of-time.
For instance, prefetching is a common technique used by CPUs to boost performance, where a cache line is fetched from the memory before it is actually used.
Cache line can also be populated as the side effect of speculative execution.
These aspects are often ignored by existing memory consistency models as they do not influence program semantics.
Prefetching is also irrelevant when only full-system failure is considered.

However, in a DSM system, prefetching does interact with partial failures to alter program behaviors.
Here we consider a variant of \DSM called \DSMPRE that takes prefetching into consideration.
It is obtained by adding the following silent transition to the memory subsystem.
Note that the exact prefetching strategy is highly dependent on the microarchitecture.
As the internal implementation of processors is beyond the scope of this paper, for demonstration purposes, we assume a general mechanism where any non-populated cache line can be prefetched from the main memory or other caches.
Other prefetching strategies can be modeled in a similar manner.

\begin{equation*}
    \inferrule{
        x \in \mathcal{L} \quad \eta \in \mathcal{N}_P \quad C(\eta)(x) = \bot \\\\
        C'=C[\eta \mapsto C(\eta)[x \mapsto \operatorname{get}(C, m)(x)]]
      }{
        (B, C, m) \xrightarrow{\varepsilon} (B, C', m)
      }
  \tag{\target{DSM-Prefetch}{\textsc{Prefetch}}}
\end{equation*}

\begin{figure}[t]
  \centering
  \begin{concurrentcode}
    \IF y = 0\THEN &                                    \\
    \qquad x \assigns 1; & a \assigns y; \expected{// 1} \\
    \qquad z \assigns 1; & b \assigns x; \expected{// 0} \\
    \qquad \FLUSH x; & c \assigns z; \expected{// 1}   \\
    \qquad \FLUSH z; &                                  \\
    \qquad \MFENCE &                                     \\
    \qquad y \assigns 1; &                               \\
  \end{concurrentcode}
  \caption{Litmus tests for \DSMPRE.}
  \Description{Litmus tests for \DSMPRE.}
  \label{fig:dsm-dsmpre-example}
\end{figure}

\begin{theorem}
  \label{thm:dsm-refines-dsmpre}
  $\DSM \prec \DSMPRE$.
\end{theorem}
\begin{proof}
	It can be easily proved by induction that any valid trace under \DSM is valid and reaches the same state under \DSMPRE.
	Indeed, \link{DSM-Prefetch} can simply be ignored.
  To prove that \DSM strictly refines \DSMPRE, consider the program in~\Cref{fig:dsm-dsmpre-example}, and assume that $x$ and $z$ reside on the same volatile memory node, whereas $y$ resides on another non-volatile memory node.
  The behavior in~\Cref{fig:dsm-dsmpre-example} is clearly invalid under \DSM.
  Note that the guard \IF y = 0\THEN prevents the first thread from being re-executed after a failure, so the behavior cannot arise from running the first thread multiple times.

  The behavior is observable under \DSMPRE as follows.
  After the first thread executes fully, the second processing node prefetches $z$ from the main memory, caching the value $1$.
  The memory node of $x$ and $z$ then fails, resetting both variables to $0$.
  Now the second thread can read $a = 1$, $b = 0$ and $c = 1$.
\end{proof}

\section{Related Work}

\label{sec:related}

\paragraph{\textbf{Distributed Shared Memory}}

Distributed systems play a vital role in scaling an algorithm beyond the limited resources of an individual machine.
The most prominent models for distributed programming, namely message passing (MP) and distributed shared memory (DSM), were conceptualized in the early days of computer science.
A large number of software or hardware-based DSM systems have since been developed~\cite{liMemoryCoherenceShared1989, fleischMirageCoherentDistributed1989, liIVYSharedVirtual1988, leeMINDInNetworkMemory2021, lenoskiStanfordDashMultiprocessor1992, bennettMuninDistributedShared1990, wangConcordiaDistributedShared2021}.
However, distributed systems in practice favor the message passing paradigm over shared memory, due to the high cost of remote memory access~\cite{luMessagePassingDistributed1995}.
Remote Direct Memory Access (RDMA) has since reduced the latency to a few microseconds, and the emerging Compute Express Link (CXL) is expected to further reduce the latency to hundreds of nanoseconds, while providing features like memory disaggregation and hardware-managed cache coherence~\cite{dassharmaIntroductionComputeExpress2024}.
In particular, shared memory support is added in the 3.0 version of the CXL specification~\cite{CXL40Specification2025}.
As a result, there has recently been a resurgence of interest in distributed shared memory from both industry and academia.
For instance, researchers have designed memory management systems~\cite{zhangPartialFailureResilient2023,niCxlallocSafeEfficient2026}, lock management systems~\cite{huangCXLockEfficientScalable2026}, RPCs~\cite{maHydraRPCRPCCXL2024,zhangPartialFailureResilient2023,maharTelepathicDatacentersFast2024}, page management systems~\cite{huangPIPMPartialIncremental2026,bergmanDPCDistributedPage2026},  and KV caches~\cite{maSACDisaggregatedKV2026, yoonTraCTDisaggregatedLLM2025} for DSM.

Despite a growing trend in the development of DSM systems,
there are only a few works that aim to assist in programming DSM correctly.
\citeauthor{guoCXLMCModelChecking2026} recently developed CXLMC, a model checker for CXL shared memory programs under x86-TSO~\citeyearpar{guoCXLMCModelChecking2026}.
Besides, \citeauthor{leeVerifyingCrashConsistency2025} proposed the \textsc{CrashLang} language, which can be used to implement DSM data structures under x86-TSO~\citeyearpar{leeVerifyingCrashConsistency2025}.
Both works are based on informal models of DSM under x86-TSO, but they assume different semantics.
For instance, \textsc{CrashLang} adopts a strict persistency model while CXLMC is based on a relaxed persistency model.
\citeauthor{assaProgrammingModelDisaggregated2026} propose a general transformation method to migrate linearizable concurrent objects to CXL~\citeyearpar{assaProgrammingModelDisaggregated2026}.
\citeauthor{tanFormalisingCXLCache2025} recently formalized the CXL.cache protocol~\citeyearpar{tanFormalisingCXLCache2025}.

\paragraph{\textbf{Weak Memory Consistency}}

There has been abundant research on formalizing memory consistency models, both at the hardware and language levels.
This include memory models for the x86~\cite{sewellX86TSORigorousUsable2010, alglaveHerdingCatsModelling2014, abdullaBestBothWorlds2015} and other multi-core architectures~\cite{alglaveHerdingCatsModelling2014, flurModellingARMv8Architecture2016, lustigFormalAnalysisNVIDIA2019}, though they do not take system failures into account.
A line of work later extended the framework to model the persistency semantics of programs in the context of non-volatile main memory (NVMM), formalizing their behaviors in the case of full-system failures~\cite{raadPersistenceSemanticsWeak2018,raadPersistencySemanticsIntelx862020,choRevampingHardwarePersistency2021,khyzhaTamingX86TSOPersistency2021,raadWeakPersistencySemantics2019,pelleyMemoryPersistency2014,raadExtendingIntelx86Consistency2022}.
Based on these formal models for NVMM, researchers have studied program logics~\cite{raadPersistentOwickiGriesReasoning2020,bilaViewBasedOwickiGries2022,vindumSpireaMechanizedConcurrent2023, chajedVerifyingConcurrentCrashsafe2019}, automated checkers~\cite{hanRobustnessVerificationChecking2025,gorjiaraCheckingRobustnessWeak2022,gorjiaraJaaruEfficientlyModel2021,marmanisSMTBasedVerificationPersistency2023, gorjiaraYashmeDetectingPersistency2022, kokologiannakisPerSeVerEPersistencySemantics2021},
decidability~\cite{abdullaDecidingReachabilityPersistent2021, abdullaVerificationIntelx86Persistency2024, abdullaParametrisedVerificationIntelx862026}
and correctness criteria for concurrent objects~\cite{dosualdoPathDurableLinearizability2023, khyzhaAbstractionCrashResilientObjects2022}.

\paragraph{\textbf{DSM Semantics}}

Although some early works on formal models of failures in a distributed system exist, they target protocols based on message passing or asynchronous programming~\cite{skeenFormalModelCrash1983, gartnerFundamentalsFaulttolerantDistributed1999}.
CXL is the most promising solution to support hardware-based DSM, but our correspondence with experts in this field shows that the current standard is still under-specified, which poses a great challenge for developing a precise model.
To our knowledge, at the time of writing, the only existing formal model related to DSM is CXL0~\cite{assaProgrammingModelDisaggregated2026},
which has several limitations, as follows.
(1) CXL0 abstracts away the intra-node semantics and specifies the inter-node transitions only.
(2) CXL0 only presents an operational characterization.
(3) The model does not default to a DSM setting, and the extension to support DSM is only informally discussed.
Besides, there is a semantic gap between CXL0 and our model as we have shown in~\Cref{sec:dsm-cache-fill}.
Apart from CXL0, the most relevant work is a recently proposed formal model for RDMA on TSO architectures~\cite{ambalSemanticsRemoteDirect2024}.
It is similar to our work in that it also studies the semantics of multi-node distributed systems with shared memory.
However, its memory hierarchy does not include a disaggregated memory pool, and it does not concern failures in the system.

\section{Conclusion and Future Work}

\label{sec:conclusion}

The emerging disaggregated shared memory is subject to partial failures and exhibits unconventional behaviors compared to single-machine programs.
In this paper, we study the failure semantics of disaggregated shared memory on TSO architectures and present its operational model, \DSM, and declarative counterpart, \DDSM.
We demonstrate our semantics by comparing it with existing models for NVMM and alternative models derived from diverse assumptions in the literature.
These results clarify how partial failures fundamentally distinguish \DSM from existing memory consistency and persistency models.
To our knowledge, this work is the first attempt to study the failure semantics of disaggregated shared memory formally in the context of a concrete architecture.
We believe our models provide a basis for understanding the disaggregated shared memory as DSM systems continue to evolve.

Although a real-world implementation of DSM is currently unavailable, we believe this paper could facilitate future research once the technology becomes mature.
As directions of future work, we plan to extend our model and framework to support other CPU architectures (e.g. ARMv8) and language-level models for DSM.
It is also crucial to explore the memory model of disaggregated shared memory with heterogeneous nodes.
For instance, we plan to integrate our framework with the compound memory model of all processing nodes~\cite{goensCompoundMemoryModels2023,nagarajanPrimerMemoryConsistency2020, lefortVCXLGenAutomatedSynthesis2026}.
Another promising direction is to build on this work and develop formal methods for programming DSM systems correctly.
We anticipate developing program logics and automated checkers to verify safety properties of a DSM system.
Correctness criteria such as crash consistency, linearizability, and robustness can also be adapted to a DSM setting.

\subsubsection*{Acknowledgement}

We thank Chengsong Tan, Brian Demsky, Lumme Moritz and Ahmed Bouajjani for valuable discussions during development of this work.  

% \subsubsection*{Data-Availability Statement}

% We will submit artifact for evaluation.
% The artifact contains a package of mechanized proofs in Rocq, formalizing various models and refinement results in this paper.
% The reviewers can find this artifact along with the technical appendix in the supplementary materials.

\bibliographystyle{ACM-Reference-Format}
\bibliography{refs}

\newpage

\appendix

\label{appendix}

\section{Simulation}

\label{appendix:proof-preliminary}

In this section, we discuss a few proof techniques for establishing refinement per~\Cref{def:refinement}.
The following useful property follows directly from the definition of the synchronized system $P \times M$.

\begin{proposition}\label{prop:product-lts}
  For any observable trace $t$, we have
  \[ (q, q_m) \observe[P \times M]{t} (q', q_m')  \text{ iff } q
     \observe[P]{t} q' \wedge q_m \observe[M]{t} q_m' \]
\end{proposition}

The following lemma proposes a sufficient condition to prove refinement, where we only need to consider observable traces of the memory subsystem instead of all traces of the synchronized system.
It is a weakened form of the standard forward simulation method for proving refinement~\cite{lampson1994implementing}, extended to take partial failures into account.
The idea is that to simulate a given trace under the memory subsystem $M_1$,
the memory subsystem $M_2$ is only required to admit an equivalent observable trace, so that silent transitions in the trace can be added, removed or reordered.

\begin{lemma}\label{lem:refinement-criterion}
    $M_1 \preccurlyeq M_2$ if there is a simulation relation $\sim ~\subseteq Q_{M_1} \times Q_{M_2}$ such that
  \begin{enumerate}
    \item For every $q \in Q_{0, M_1}$, there is $q' \in Q_{0, M_2}$ such that $q\sim q'$.

    \item For every observable trace $t$ of $M_1$, $q_{M_1}, q_{M_1}' \in Q_{M_1}$ and $q_{M_2} \in Q_{M_2}$,
    if $q_{M_1} \observe[M_1]{t} q_{M_1}'$ and $q_{M_1}\sim q_{M_2}$,
    then there is some $q_{M_2}' \in Q_{M_2}$ such that $q_{M_2}
    \observe[M_2]{t} q_{M_2}'$ and $q_{M_1}'\sim q_{M_2}'$.

    \item For every $q_{M_1}, q_{M_1}' \in Q_{M_1}$, $\Xi \subseteq \nodeset$, and $q_{M_2} \in Q_{M_2}$,
    if $q_{M_1} \xrightarrow{\Xi}_{M_1} q_{M_1}'$ and $q_{M_1} \sim q_{M_2}$,
    then there is some $q_{M_2}' \in Q_{M_2}$ such that $q_{M_2} \xrightarrow{\Xi} q_{M_2}'$ and $q_{M_1}' \sim q_{M_2}'$.
  \end{enumerate}
\end{lemma}

\begin{proof}
  Suppose the program state $q$ is reachable under the memory subsystem $M_1$,
  then there exists observable trace $t_1, t_2, \ldots, t_n$, failures $\Xi_1, \Xi_2, \ldots, \Xi_{n - 1} \subseteq \nodeset$, program states $q_1, q_1', \ldots, q_n, q_n' \in Q_P$,
  and memory states $q_{M_1, 0}, q_{M_1, 0}', \ldots, q_{M_1, n}, q_{M_1, n}' \in Q_{M_1}$ such that:
  \begin{subequations}\label{eq:refinement-criterion-proof-witness}
    \begin{align}
      q_1 {\in Q_{0, P}}, q_{M_1, 1} \in Q_{0, M_1}
      \text{ and } q_n' = q
      \label{eq:refinement-criterion-proof-witness-a}\\
      (q_{i}, q_{M_1, i}) \observe[P \times M_1]{t_i}
      (q_i', q_{M_1, i}')
      \text{ for each } 1 \leqslant i \leqslant n
      \label{eq:refinement-criterion-proof-witness-b}\\
      (q_{i}', q_{M_1, i}') \xrightarrow{\Xi_i}_{P \times M_1} (q_{i + 1}, q_{M_1, i+1})
      \text{ for each } 1 \leqslant i < n
      \label{eq:refinement-criterion-proof-witness-c}
    \end{align}
  \end{subequations}
  Using \Cref{prop:product-lts} and the definition of the failure transitions of $P \times M_1$,
  \eqref{eq:refinement-criterion-proof-witness-b} and \eqref{eq:refinement-criterion-proof-witness-c} are equivalent to:
  \begin{subequations}\label{eq:refinement-criterion-proof-decomp}
    \begin{align}
      q_{i} \observe[P]{t_i} q_i'
      \text{ for each } 1 \leqslant i \leqslant n
      \label{eq:refinement-criterion-proof-decomp-a}\\
      q_{i}' \xrightarrow{\Xi_i} q_{i+1}
      \text{ for each } 1 \leqslant i < n
      \label{eq:refinement-criterion-proof-decomp-b}\\
      q_{M_1, i} \observe[P]{t_i} q_{M_1, i}'
      \text{ for each } 1 \leqslant i \leqslant n
      \label{eq:refinement-criterion-proof-decomp-c}\\
      q_{M_1, i}' \xrightarrow{\Xi_i} q_{M_1, i+1}
      \text{ for each } 1 \leqslant i < n
      \label{eq:refinement-criterion-proof-decomp-d}
    \end{align}
  \end{subequations}

  From assumption (1) and \eqref{eq:refinement-criterion-proof-witness-a}, we know there is a memory state $q_{M_2, 1} \in Q_{0, M_2}$ such that $q_{M_1, 1}\sim q_{M_2, 1}'$.
  Then from assumption (2), \eqref{eq:refinement-criterion-proof-decomp-c} and \eqref{eq:refinement-criterion-proof-decomp-d} we can prove by induction on $i$ that
  there are memory states $q_{M_2, 1}', q_{M_2, 2} \ldots, q_{M_2, n}, q_{M_2, n}' \in Q_{M_2}$, such that
  \begin{subequations}\label{eq:refinement-criterion-proof-sim}
    \begin{align}
      q_{M_2, i} \observe[P]{t_i} q_{M_2, i}'
      \text{ for each } 1 \leqslant i \leqslant n
      \label{eq:refinement-criterion-proof-sim-a}\\
      q_{M_2, i}' \xrightarrow{\Xi_i} q_{M_2, i+1}
      \text{ for each } 1 \leqslant i < n
      \label{eq:refinement-criterion-proof-sim-b}\\
      q_{M_1, i} \sim q_{M_2, i}
      \text{ and }
      q_{M_1, i}' \sim q_{M_2, i}'
      \text{ for each } 1 \leqslant i < n
      \label{eq:refinement-criterion-proof-sim-c}
    \end{align}
  \end{subequations}
  By using \Cref{prop:product-lts} again, from \eqref{eq:refinement-criterion-proof-decomp-a}, \eqref{eq:refinement-criterion-proof-decomp-b},
  \eqref{eq:refinement-criterion-proof-sim-a} and \eqref{eq:refinement-criterion-proof-sim-b} we have:
  \begin{subequations}\label{eq:refinement-criterion-proof-final}
    \begin{align}
      (q_{i}, q_{M_2, i}) \observe[P \times M_2]{t_i}
      (q_i', q_{M_2, i}')
      \text{ for each } 1 \leqslant i \leqslant n
      \label{eq:refinement-criterion-proof-final-a}\\
      (q_{i}', q_{M_2, i}') \xrightarrow{\Xi_i}_{P \times M_2} (q_{i + 1}, q_{M_2, i+1})
      \text{ for each } 1 \leqslant i < n
      \label{eq:refinement-criterion-proof-final-b}
    \end{align}
  \end{subequations}
  Since $q_n' = q$, thus we prove that $q$ is also reachable under the memory subsystem $M_2$,
  i.e. $M_1 \preccurlyeq M_2$.
\end{proof}

Sometimes it is easier to establish refinement with a standard method based on forward simulation.
In that case, we need to preserve the simulation relation in a lock-step style.
The following corollary provides a stronger condition which follows directly from~\Cref{lem:refinement-criterion}.
It is used in simpler refinement proofs.

\begin{corollary}
  \label{corollary:forward-simulation}
  $M_1 \preccurlyeq M_2$ if there is a simulation relation $\sim ~\subseteq Q_{M_1} \times Q_{M_2}$ such that
  \begin{enumerate}
    \item For every $q \in Q_{0, M_1}$, there is $q' \in Q_{0, M_2}$ such that $q\sim q'$.

    \item For every event label $l \in \labelset$, $q_{M_1}, q_{M_1}' \in Q_{M_1}$ and $q_{M_2} \in Q_{M_2}$,
    if $q_{M_1} \xrightarrow{l}_{M_1} q_{M_1}'$ and $q_{M_1}\sim q_{M_2}$,
    then there is some $q_{M_2}' \in Q_{M_2}$ such that $q_{M_2}
    \xrightarrow{\varepsilon^\ast}_{M_2} \xrightarrow{\obs(l)}_{M_2} \xrightarrow{\varepsilon^\ast}_{M_2} q_{M_2}'$ and $q_{M_1}'\sim q_{M_2}'$.

    \item For every $q_{M_1}, q_{M_1}' \in Q_{M_1}$, $\Xi \subseteq \nodeset$, and $q_{M_2} \in Q_{M_2}$,
    if $q_{M_1} \xrightarrow{\Xi}_{M_1} q_{M_1}'$ and $q_{M_1} \sim q_{M_2}$,
    then there is some $q_{M_2}' \in Q_{M_2}$ such that $q_{M_2} \xrightarrow{\Xi} q_{M_2}'$ and $q_{M_1}' \sim q_{M_2}'$.
  \end{enumerate}
\end{corollary}

\section{Instrumented Memory Subsystems}

\label{appendix:instrumented-memory}

Here we introduce the concept of an \emph{instrumented memory subsystem}, an intermediate formalism that facilitates proofs of refinement in later sections.
It is similar to a memory subsystem as defined in~\Cref{sec:memory-subsystem}, but the labels are more specific.
In particular, for more fine-grained reasoning about the memory subsystem, the different types of silent transitions are now distinguished from each other by introducing designated labels for them.
Another difference is that all the event labels now include a serial number $s$ which we use to identify the related transitions.

\begin{definition}
    \label{def:instrumented-memory-subsystem}
    An instrumented memory subsystem \iM is a tuple $(Q, \Sigma, Q_0, T, \Omega, A)$ where $(Q, \Sigma, Q_0, T, \Omega)$ is an LTS, $A$ is a set of \emph{instrumented silent labels} and $\Sigma$ consists of all labels in the form of either $\langle \tau, l, s\rangle$ or $\langle\alpha, s\rangle$, such that $\langle \tau, l \rangle$ is a program event label in $\plabel$, $s \in \mathbb{N}$ is a serial number and $\alpha \in A$.
    Given a label $\sigma \in \Sigma$, we write $\inum(\sigma)$ for the serial number $s$.
\end{definition}

We can similarly define traces of instrumented memory subsystems, by lifting the definitions in~\Cref{sec:lts} to \iM in a straightforward way.
A trace \iT of an instrumented memory subsystem can be mapped back to a trace of a memory subsystem as follows.
Suppose $\sigma \in \iM.\Sigma$ is a label for the instrumented memory subsystem, we define $\gamma(\sigma)$ as:
\[
\gamma(\sigma) \triangleq \begin{cases}
    \langle \tau, l \rangle & \sigma = \langle \tau, l, s\rangle \\
    \varepsilon & \sigma = \langle \alpha, s\rangle
\end{cases}
\]
For failure transitions we overload $\gamma$ to have $\gamma(\Xi) = \Xi$.
The mapped trace $\gamma(\iT)$ is then simply $\gamma(\iT(1)),\gamma(\iT(2)),\ldots,\gamma(\iT(|\iT|))$.

\begin{definition}
    \label{def:instrumentation}
    Given a memory subsystem $M$ and an instrumented memory subsystem \iM, \iM is a $\gamma$-instrumentation of $M$ for the reduction function $\gamma: \iM.Q \rightarrow M.Q$ if the following conditions hold:
    \begin{enumerate}
        \item $M.Q_0 = \{\gamma(q) \mid q \in \iM.Q_0\}$
        \item If $q \xrightarrow{\tau, l, s}_{\iM} q'$, then $\gamma(q) \xrightarrow{\tau, l}_M \gamma(q')$
        \item If $q \xrightarrow{\alpha, s}_{\iM} q'$ for some $\alpha \in \iM.A$, then $\gamma(q) \xrightarrow{\varepsilon}_M \gamma(q')$
        \item If $q \xrightarrow{\Xi}_{\iM} q'$, then $\gamma(q) \xrightarrow{\Xi}_M \gamma(q')$
        \item If $q \xrightarrow{\tau, l}_{M} q'$ and $q = \gamma(q'')$, then $q'' \xrightarrow{\tau, l, s}_{\iM} q'''$ where $s \in \mathbb{N}$ and $q' = \gamma(q''')$.
        \item If $q \xrightarrow{\varepsilon}_{M} q'$ and $q = \gamma(q'')$, then $q'' \xrightarrow{\alpha, s}_{\iM} q'''$ where $s \in \mathbb{N}, \alpha \in \iM.A$ and $q' = \gamma(q''')$.
        \item If $q \xrightarrow{\Xi}_{M} q'$ and $q = \gamma(q'')$, then $q'' \xrightarrow{\Xi}_{\iM} q'''$ where $q' = \gamma(q''')$.
    \end{enumerate}

    \iM is called an \emph{instrumentation} of $M$ if it is a $\gamma$-instrumentation of $M$ for some $\gamma$.
\end{definition}

The following theorem establishes the correspondence between the traces of a memory subsystem and its instrumentation, which is utilized aplenty for proofs in later sections.
It follows directly from~\Cref{def:instrumentation} by a simple induction.

\begin{theorem}
    \label{thm:instrumentation-trace-correspondence}
    Suppose \iM is a $\gamma$-instrumentation of $M$, then the following properties hold:
    \begin{itemize}
        \item For every $q, q' \in \iM.Q$ and $\iT$, if $q \xrightarrow{\iT}_{\iM} q'$, then $\gamma(q) \xrightarrow{\gamma(\iT)}_M \gamma(q')$.
        \item For every $q, q' \in M.Q$, $q'' \in \iM.Q$ and $t$, if $q \xrightarrow{t}_{M} q'$ and $q = \gamma(q'')$, then $q'' \xrightarrow{\iT}_{\iM} q'''$  for some $q'''$ and $\iT$ such that $\gamma(q''') = q'$ and $\gamma(\iT) = t$.
    \end{itemize}
\end{theorem}

\subsection{\texorpdfstring{\iDSM: Instrumented \DSM}{iDSM: Instrumented DTSO}}

Here we introduce \iDSM, the instrumented version of the memory subsystem \DSM.
Compared with \DSM, entries in the store buffers, caches, and the main memory in the instrumented memory subsystem are all augmented with a serial number $s$.
This number is preserved when a value is propagated from one component to another, so that we can relate a store event with the transitions where it propagates from a store buffer, persists, or propagates back to a cache.

Formally, $\iDSM.A$, the set of instrumented silent labels, is defined as
\begin{align*}
    \iDSM.A
    &\triangleq \{(\tau, \propW(x, v)) \mid \tau \in \threadset, x \in \variables, v \in \values\} \\
    &\cup \{(\tau, \propFL(x)) \mid \tau \in \threadset, x \in \variables\} \\
    &\cup \{(\persist(x, v)) \mid x \in \variables\}
\end{align*}

\begin{figure*}[th!]
	\topline
	\raggedright\textbf{Memory Transitions:}
	\[
		\inferrule{
			S' = S \uplus \{s\} \\\\
			\instrumented{B}(\tau) = \instrumented{b} \\\\ \instrumented{b} = \instrumented{b}_1 \cdot (\writeE(x, v), \_) \cdot \instrumented{b}_2 \\\\
			\writeE(x, \_), \_ \not\in \instrumented{b}_2
		}{
			(\instrumented{B}, \instrumented{C}, \instrumented{m}, S) \xrightarrow{\tau,\, \readE(x, v), s} (\instrumented{B}, \instrumented{C}, \instrumented{m}, S')
		} \ (\target{iDSM-LRead}{\textsc{LRead}})
		\quad
		\inferrule{
			S' = S \uplus \{s\} \\\\
			\instrumented{B}(\tau) = \instrumented{b} \quad \writeE(x, \_), \_ \not\in \instrumented{b} \\\\
			\exists \xi. \instrumented{C}(\xi)(x)=(v, s') \quad \eta = \node(\tau) \\\\
			\instrumented{C}' = \instrumented{C}[\eta \mapsto (\instrumented{C}(\eta)[x \mapsto (v, s')])]
		}{
			(\instrumented{B}, \instrumented{C}, \instrumented{m}, S) \xrightarrow{\tau,\,\readE(x, v), s} (\instrumented{B}, \instrumented{C}', \instrumented{m}, S')
		} \ (\target{iDSM-CRead}{\textsc{CRead}})
	\]
	\[
		\inferrule{
			S' = S \uplus \{s\} \quad \eta = \node(\tau)\\\\
			\instrumented{B}(\tau) = \instrumented{b} \quad \writeE(x, \_), \_ \not\in \instrumented{b} \\\\
			\forall \xi. \instrumented{C}(\xi)(x)=\bot \quad \instrumented{m}(x) = (v, s') \\\\
			\instrumented{C}' = \instrumented{C}[\eta \mapsto (\instrumented{C}(\eta)[x \mapsto (v, s')])]
		}{
			(\instrumented{B}, \instrumented{C}, \instrumented{m}, S) \xrightarrow{\tau,\,\readE(x, v), s} (\instrumented{B}, \instrumented{C}', \instrumented{m}, S')
		} \ (\target{iDSM-MRead}{\textsc{MRead}})
		\quad
		\inferrule{
			S' = S \uplus \{s\} \\\\
			\instrumented{B}' = \instrumented{B}[\tau \mapsto \instrumented{B}(\tau) \cdot (l, s)] \\\\
			\type(l) \in \{ \writeE, \flushE \}
		}{
			(\instrumented{B}, \instrumented{C}, \instrumented{m}, S) \xrightarrow{\tau,\, l, s} (\instrumented{B}', \instrumented{C}, \instrumented{m}, S')
		} \ (\target{iDSM-WFlush}{\textsc{Write/Flush}})
	\]\[
		\inferrule{
			S' = S \uplus \{s\} \\\\
			\operatorname{get}(\instrumented{C}, \instrumented{m})(x) = v_1, \_ \quad \instrumented{B}(\tau) = \varepsilon \\\\
			\instrumented{C}' = \operatorname{update}(\instrumented{C}, \node(\tau), x, v_2, s)
		}{
			(\instrumented{B}, \instrumented{C}, \instrumented{m}, S) \xrightarrow{\tau,\, \RMW(x, v_1, v_2), s} (\instrumented{B}, \instrumented{C}', \instrumented{m}, S')
		} \ (\target{iDSM-RMW}{\textsc{RMW}})
		\quad
		\inferrule{
			S' = S \uplus \{s\} \quad
			\operatorname{get}(\instrumented{C}, \instrumented{m})(x) = v, s' \\\\
			\instrumented{B}(\tau) = \varepsilon \quad \eta = \node(\tau) \\\\
			\instrumented{C}' = \instrumented{C}[\eta \mapsto (\instrumented{C}(\eta)[x \mapsto (v, s')])]
		}{
			(\instrumented{B}, \instrumented{C}, \instrumented{m}, S) \xrightarrow{\tau,\, \RexE(x, v), s} (\instrumented{B}, \instrumented{C}', \instrumented{m}, S')
		} \ (\target{iDSM-RMWFail}{\textsc{RMW-Fail}})
	\]
	\[
		\inferrule{
			S' = S \uplus \{s\} \quad
			\instrumented{B}(\tau) = \varepsilon
		}{
			(\instrumented{B}, \instrumented{C}, \instrumented{m}, S) \xrightarrow{\tau,\, \fenceE, s} (\instrumented{B}, \instrumented{C}, \instrumented{m}, S')
		} \ (\target{iDSM-Fence}{\textsc{Fence}})
	\]
	\splitline
	\[
		\inferrule{
			\instrumented{B}(\tau) = (\writeE(x, v), s) \cdot \instrumented{b} \\\\
			\instrumented{B}' = \instrumented{B}[\tau \mapsto \instrumented{b}] \quad \alpha = \tau, \propW(x, v) \\\\
			\instrumented{C}' = \operatorname{update}(\instrumented{C}, \node(\tau), x, v, s)
		}{
			(\instrumented{B}, \instrumented{C}, \instrumented{m}, S) \xrightarrow{\alpha, s} (\instrumented{B}', \instrumented{C}', \instrumented{m}, S)
		} \ (\target{iDSM-PropW}{\textsc{PropW}})
		\quad
		\inferrule{
			\instrumented{B}(\tau) = (\flushE(x), s) \cdot \instrumented{b} \\\\
			\instrumented{B}' = \instrumented{B}[\tau \mapsto \instrumented{b}] \quad \alpha = \tau, \propFL(x) \\\\
			\forall \xi \in \pnodeset.\; \instrumented{C}(\xi)(x) = \bot
		}{
			(\instrumented{B}, \instrumented{C}, \instrumented{m}, S) \xrightarrow{\alpha, s} (\instrumented{B}', \instrumented{C}, \instrumented{m}, S)
		} \ (\target{iDSM-PropFL}{\textsc{PropFL}})
	\]
	\splitline
	\[
		\inferrule{
			\exists \eta.\; \instrumented{C}(\eta)(x) = v, s \\
			\instrumented{m}' = \instrumented{m}[x \mapsto (v, s)] \\
			\alpha = \persist(x, v) \\
			\forall \xi.\; \instrumented{C}'(\xi)(x) = \bot
		}{
			(\instrumented{B}, \instrumented{C}, \instrumented{m}, S) \xrightarrow{\alpha, s} (\instrumented{B}, \instrumented{C}', \instrumented{m}', S)
		} \ (\target{iDSM-Persist}{\textsc{Persist}})
	\]
	\splitline
	\[
		\operatorname{get} (\instrumented{C},\instrumented{m}) = \lambda x. \left\{ \begin{array}{ll}
			v, s                 & \exists \eta. \instrumented{C} (\eta) (x) = v, s \\
			\instrumented{m} (x) & \otherwise
		\end{array} \right.
		\quad
		\operatorname{update} (\instrumented{C}, \eta, x, v, s) = \lambda \xi . \left\{ \begin{array}{ll}
			\instrumented{C} (\xi) [x \mapsto \bot]  & \xi \neq \eta \\
			\instrumented{C} (\eta) [x \mapsto v, s] & \xi = \eta
		\end{array} \right.
	\]
	\splitline
	\textbf{Failure Transitions:}
	\[
		\inferrule{
		}{
		(\instrumented{B}, \instrumented{C}, \instrumented{m}) \xrightarrow{\Xi} (\operatorname{reset}_B (\instrumented{B}, \Xi), \operatorname{reset}_C (\instrumented{C}, \Xi), \operatorname{reset}_m(\instrumented{m}, \Xi))
		}\quad\text{where}
	\]
	\[
		\operatorname{reset}_B (\instrumented{B}, \Xi) = \lambda \tau . \left\{ \begin{array}{cc}
			\varepsilon             & \node (\tau) \in \Xi \\
			\instrumented{B} (\tau) & \otherwise
		\end{array} \right.
		\quad
		\operatorname{reset}_C (\instrumented{C}, \Xi) = \lambda \xi . \left\{ \begin{array}{cc}
			\lambda x. \bot        & \xi \in \Xi \\
			\instrumented{C} (\xi) & \otherwise
		\end{array} \right.
	\]
	\[
		\operatorname{reset}_m (\instrumented{m}, \Xi) = \lambda x . \left\{ \begin{array}{cc}
			0                   & \region(x) \in \Xi \land \volatile(\region(x)) \\
			\instrumented{m}(x) & \otherwise
		\end{array} \right.
	\]
	\bottomline
	\caption{Transition rules for the instrumented memory subsystem \iDSM.}
	\Description{Transition rules for the instrumented memory subsystem \iDSM. }
	\label{fig:idsm-rules}
\end{figure*}

An \emph{instrumented store buffer} $\instrumented{b}$ is a sequence of pairs $(l, s)$ where $l$ is an event label and $s \in \mathbb{N}$ with $\type (l) \in \{ \writeE, \flushE \}$.
The instrumented global store buffer mapping $\instrumented{B}$ is defined as a mapping from each thread identifier $\tau \in \threadset$ to an instrumented store buffer $\instrumented{b}$.
We define $\gamma((l, s)) = l$ and lift it to an instrumented store buffer $\instrumented{b}$ by applying $\gamma$ to each element of $\instrumented{b}$.
Besides, $\gamma(\instrumented{B}) = \lambda \tau. \gamma(\instrumented{B}(\tau))$.

An \emph{instrumented cache} $\instrumented{c}$ is a mapping from $\variables$ to $(\values \times \mathbb{N}) \uplus \{ \bot
\}$.
An instrumented global cache mapping $\instrumented{C}$ is defined as a mapping from each processing node $\eta \in \pnodeset$ to an instrumented cache $\instrumented{c}$.
We define $\gamma(\instrumented{C}) \triangleq \lambda \eta. \lambda x. \begin{cases}
    v & \instrumented{C}(\eta)(x) = (v, s) \\
    \bot & \instrumented{C}(\eta)(x) = \bot
\end{cases}$.

The \emph{instrumented main memory} $\instrumented{m}$ is a mapping from $\variables$ to $\values \times \mathbb{N}$.
Similarly, we define $\gamma(\instrumented{m}) \triangleq \lambda x. v$ where $\instrumented{m}(x) = (v, s)$.

$\iDSM.Q$ consists of tuples of the form $(\instrumented{B}, \instrumented{C}, \instrumented{m}, S)$ where $S \subseteq \mathbb{N}$ is a set of natural numbers.
The set $S$ is used to track which serial numbers have been used already and should only contain serial numbers present in $\instrumented{B}, \instrumented{C}$ or $\instrumented{m}$.
The transitions of \iDSM are given in~\Cref{fig:idsm-rules}.
The initial states $\iDSM.Q_0$ are $\{(\lambda \tau. \varepsilon, \lambda \eta. \lambda x. \bot, \lambda x. (0, 0), \{0\})\}$.
We lift the function $\type$ to labels in $\iDSM.\Sigma$.

\begin{theorem}
    \label{thm:idsm-instruments-dsm}
    Let $\gamma \triangleq \lambda (\instrumented{B}, \instrumented{C}, \instrumented{m}, S). (\gamma(\instrumented{B}), \gamma(\instrumented{C}), \gamma(\instrumented{m}))$.
    \iDSM is a $\gamma$-instrumentation of \DSM.
\end{theorem}

\subsection{Instrumented Alternative Models}

\label{sec:instrumented-variants}

The alternative models in~\Cref{sec:variants} also have corresponding instrumented memory subsystems.
Most of them are straightforward, and we define them similarly by substituting transition rules of \iDSM (other components are the same as \iDSM).
It is clear that the instrumented subsystems are $\gamma$-instrumentations of the corresponding alternative models, where $\gamma$ is the same as in~\Cref{thm:idsm-instruments-dsm}.

\paragraph{Instrumented \DSMLWB}

\link{iDSM-CRead} is replaced by:

\begin{equation*}
	\inferrule{
		S' = S \uplus \{s\} \\\\
		\instrumented{B}(\tau) = \instrumented{b} \quad \writeE(x, \_), \_ \not\in \instrumented{b} \\\\
		\instrumented{C}(\eta)(x)=(v, s') \quad \eta = \node(\tau) \\\\
		\instrumented{C}' = \instrumented{C}[\eta \mapsto (\instrumented{C}(\eta)[x \mapsto (v, s')])]
	}{
		(\instrumented{B}, \instrumented{C}, \instrumented{m}, S) \xrightarrow{\tau,\,\readE(x, v), s} (\instrumented{B}, \instrumented{C}', \instrumented{m}, S')
	}
	\tag{\target{iDSM-LWB}{\textsc{LWB}}}
\end{equation*}

\paragraph{Instrumented \DSMNC}

In addition to substituting \link{iDSM-CRead} with \link{iDSM-LWB}, modify the function \emph{update} to be
\[
\operatorname{update} (\instrumented{C}, \eta, x, v, s) = \instrumented{C}[\eta \mapsto \instrumented{C}(\eta) [x \mapsto (v, s)]]
\]

Besides, \link{iDSM-MRead} is replaced by:

\begin{equation*}
	\inferrule{
		S' = S \uplus \{s\} \quad \eta = \node(\tau)\\\\
		\instrumented{B}(\tau) = \instrumented{b} \quad \writeE(x, \_), \_ \not\in \instrumented{b} \\\\
		\instrumented{C}(\eta)(x)=\bot \quad \instrumented{m}(x) = (v, s') \\\\
		\instrumented{C}' = \instrumented{C}[\eta \mapsto (\instrumented{C}(\eta)[x \mapsto (v, s')])]
	}{
		(\instrumented{B}, \instrumented{C}, \instrumented{m}, S) \xrightarrow{\tau,\,\readE(x, v), s} (\instrumented{B}, \instrumented{C}', \instrumented{m}, S')
	}
	\tag{\target{iDSM-MReadNC}{\textsc{MReadNC}}}
\end{equation*}

\paragraph{Instrumented \DSMPSN}

The function $\operatorname{reset}_C$ is modified to

\begin{equation*}
	\operatorname{reset}_C (\instrumented{C}, \Xi) = \lambda \xi . \lambda x. \left\{ \begin{array}{cc}
		\bot       & \xi \in \Xi \lor \region(x) \in \Xi \\
		\instrumented{C} (\xi)(x) & \otherwise
	\end{array} \right.
	\tag{\target{iDSM-PSN}{\mathsc{PSN}}}
\end{equation*}

\paragraph{Instrumented \CXL}

\link{iDSM-MRead} is replaced by the following rule:

\begin{equation*}
    \inferrule{
		S' = S \uplus \{s\} \\\\
        \instrumented{B}(\tau) = \instrumented{b} \quad \writeE(x, \_) \not\in \instrumented{b} \\\\
        \forall \xi. \instrumented{C}(\xi)(x)=\bot \quad m(x) = (v, s')
      }{
        (\instrumented{B}, \instrumented{C}, \instrumented{m}, S) \xrightarrow{\tau,\,\readE(x, v), s} (\instrumented{B}, \instrumented{C}, \instrumented{m}, S')
      }
  \tag{\target{iDSM-MReadNT}{\textsc{MReadNT}}}
\end{equation*}

\paragraph{Instrumented \DSMNT}

In addition to replacing \link{iDSM-MRead} with \link{iDSM-MReadNT}, substitute \link{iDSM-CRead} with:

\begin{equation*}
    \inferrule{
		S' = S \uplus \{s\} \\\\
        \instrumented{B}(\tau) = b \quad \writeE(x, \_) \not\in b \\\\
        \exists \xi. C(\xi)(x)=(v, s')
      }{
        (\instrumented{B}, \instrumented{C}, \instrumented{m}, S) \xrightarrow{\tau,\,\readE(x, v), s} (\instrumented{B}, \instrumented{C}, \instrumented{m}, S')
      }
  \tag{\target{iDSM-CReadNT}{\textsc{CReadNT}}}
\end{equation*}

\section{Additional Examples}

\label{appendix:additional-examples}

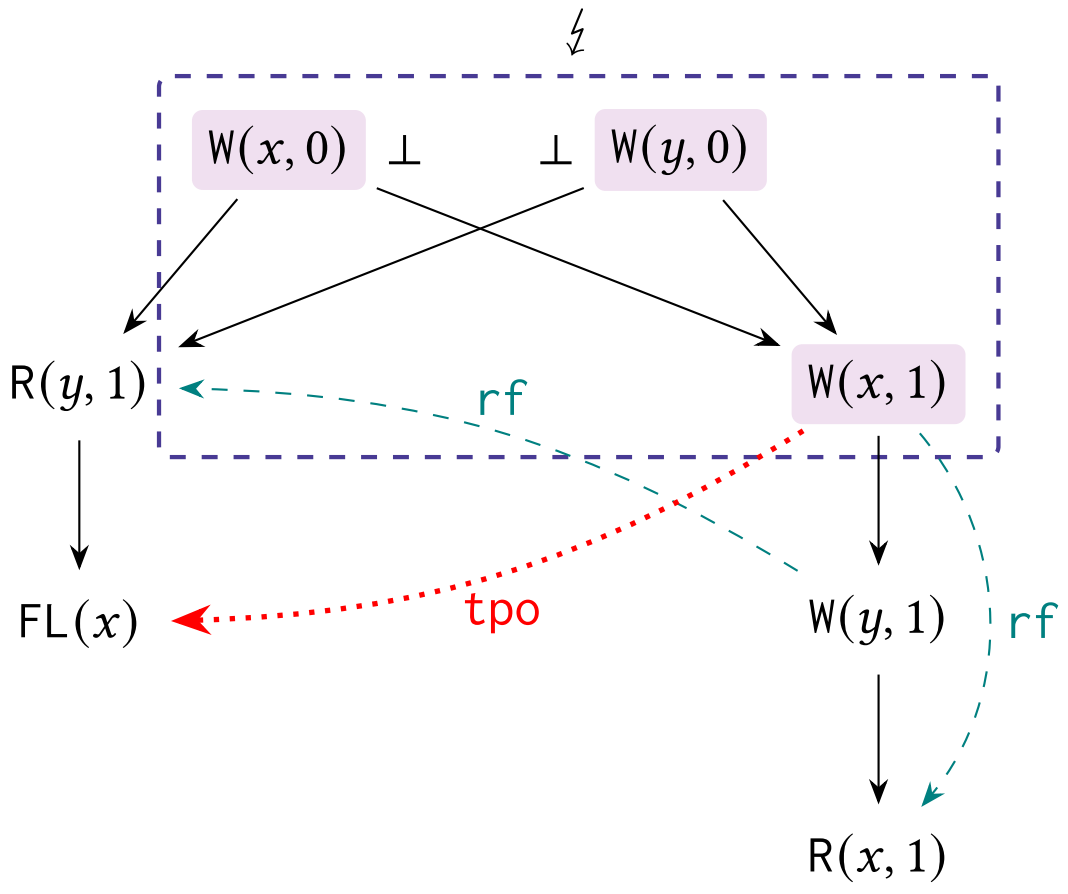
\begin{figure}[t]
	\begin{subfigure}[c]{0.4\linewidth}
		\centering
		\begin{concurrentcode}
			b \assigns y; & x \assigns 1;  \\
			\IF b = 1\THEN & y \assigns 1;    \\
			\quad \FLUSH x;& a \assigns x; \expected{// 1}   \\
		\end{concurrentcode}
	\end{subfigure}
	\hfill
	\begin{subfigure}[c]{0.55\textwidth}
		\centering
		\begin{tikzpicture}[executiongraph]
			\node[persisted, label={right:$\bot$}] (W_x0) {$\writeE(x, 0)$};
			\node[persisted, label={left:$\bot$}] (W_y0) [right=of W_x0] {$\writeE(y, 0)$};
			\node[visible] (R_y1) [below left=1cm and 0.15cm of W_x0] {$\readE(y, 1)$};
			\node[visible] (Flush) [below=1cm of R_y1] {$\flushE(x)$};
			\node[persisted, visible] (W_x1) [below right=1cm and 0.15cm of W_y0] {$\writeE(x, 1)$};
			\node[visible] (W_y1) [below=1cm of W_x1] {$\writeE(y, 1)$};
			\node[visible] (R_x1) [below=1cm of W_y1] {$\readE(x, 1)$};

			\node[failed, fit=(W_x0) (W_y0) (W_x1), label={above:$\lightning$}] (failed_n1) {};

			\draw[solidarrow] (W_x0) -- (W_x1);
			\draw[solidarrow] (W_x0) -- (R_y1);
			\draw[solidarrow] (W_y0) -- (W_x1);
			\draw[solidarrow] (W_y0) -- (R_y1);
			\draw[solidarrow] (R_y1) -- (Flush);
			\draw[solidarrow] (W_x1) -- (W_y1);
			\draw[solidarrow] (W_y1) -- (R_x1);

			\draw[rfarrow, bend right=15] (W_y1) to node[above] {\rf} (R_y1);
			\draw[rfarrow, bend left=40] (W_x1) to node[right] {\rf} (R_x1);

			\draw[tpoarrow, bend left=15] (W_x1) to node [below] {\tpo} (Flush);
		\end{tikzpicture}
	\end{subfigure}
	\caption{An example showing the importance of using $\rf$ instead of $\rfe$ for $G.\theta$.}
	\label{fig:ddsm-rf-example}
\end{figure}

As shown by the examples in~\Cref{sec:ddsm-semantics}, the most crucial part of \DDSM failure semantics is to prescribe $G.P$, thereby the set $G.\theta(x)$, which largely determines the post-failure initialization events $\nabla(G, \Xi)$.
Note that although local read (i.e. \link{DSM-LRead} transition in the operational model) does not cache a value, we do not differentiate local and remote $\rf$ edges for computing $G.\theta(x)$ due to the nature of execution graphs being an abstraction.
In fact, replacing $G.\rf$ by $G.\rf \setminus G.\po$ in the definition of $G.\theta(x)$ will result in a stronger model.
For instance, consider the simple program and one of its corresponding execution graphs in~\Cref{fig:ddsm-rf-example}, where $x$ and $y$ both reside on a volatile memory node.
The message passing via $y$ ensures that $\writeE(x, 1) \in G.P$ and $G.\theta(x) = \emptyset$ under the alternative semantics, while in reality $a$ could read from the main memory after the flush takes effect, and thereby cache the value $1$.
On the contrary, \DDSM does not constrain whether the read $\readE(x, 1)$ should persist, and is thus able to model this behavior.

\section{\texorpdfstring
  {Proofs for~\Cref{sec:dsm-memory-subsystems}}
  {Proofs for Section 3}
 }

\label{appendix:proof-dsm}

\subsection{Px86}

\label{sec:appendix-proofs-px86}

Since Px86 models multi-threaded programs running on a single machine, here we first generalize it to a disaggregated setting.
The generalized model is referred to as \PTSO and
is based on the alternative model presented in~\cite{khyzhaTamingX86TSOPersistency2021}.
Our modification is minimal and simply introduces a layer of nodes, which is transparent since Px86 employs a full-system failure model.

Unlike \DSM, Px86 does not distinguish the caches in the system, and models them as a global, per-location FIFO \emph{persistent buffer}.
This is sound since the caches are coherent.

\begin{definition}
	\label{def:persistent-buffer}
	A persistent buffer $P \in \pbuffer \triangleq \variables \rightarrow \values^{\ast}$ maps a shared variable to its pending writes.
\end{definition}

The \PTSO memory subsystem is defined as an LTS with $Q = \sbuffer \times \pbuffer \times \memory, Q_0 = \{ (\lambda \tau . \varepsilon, \lambda x.  \varepsilon, \lambda x. 0) \}$ and $\Sigma = \plabel$.
Its labeled transitions over triples $(B, P, m)$ and the failure transitions are given in~\Cref{fig:px86-rules}.
Note that the failure transitions of \PTSO are only defined on $\nodeset$ to reflect its full-system failure model.

\begin{figure*}[t]
	\topline
	\raggedright\textbf{Memory Transitions:} $(\sbuffer \times \pbuffer \times \memory) \xrightarrow{\plabel}(\sbuffer \times \pbuffer \times \memory)$
	\[
		\inferrule{
		\operatorname{get}(B(\tau), P(x), m)(x) = v
		}{
			(B, P, m) \xrightarrow{\tau,\, \readE(x, v)} (B, P, m)
		} \ (\target{Px86-Read}{\textsc{Read}})
		\quad
		\inferrule{
			B' = B[\tau \mapsto B(\tau) \cdot l] \\\\
			\type(l) \in \{ \writeE, \flushE \}
		}{
			(B, P, m) \xrightarrow{\tau,\, l} (B', P, m)
		} \ (\target{Px86-WFlush}{\textsc{Write/Flush}})
	\]\[
		\inferrule{
		\operatorname{get}(\varepsilon, P(x), m)(x) = v_1 \\\\ B(\tau) = \varepsilon \\\\
		P' = P[x \mapsto P(x) \cdot v_2]
		}{
			(B, P, m) \xrightarrow{\tau,\, \RMW(x, v_1, v_2)} (B, P', m)
		} \ (\target{Px86-RMW}{\textsc{RMW}})
		\quad
		\inferrule{
		\operatorname{get}(\varepsilon, P(x), m)(x) = v \\\\ B(\tau) = \varepsilon
		}{
			(B, P, m) \xrightarrow{\tau,\, \RexE(x, v)} (B, P, m)
		} \ (\target{Px86-RMWFail}{\textsc{RMW-Fail}})
	\]\[
		\inferrule{
			B(\tau) = \varepsilon
		}{
			(B, P, m) \xrightarrow{\tau,\, \fenceE} (B, P, m)
		} \ (\target{Px86-Fence}{\textsc{Fence}})
	\]
	\splitline
	\[
		\inferrule{
			B(\tau) = \writeE(x, v) \cdot b \\\\ B' = B[\tau \mapsto b] \\\\
			P' = P[x \mapsto P(x) \cdot v]
		}{
			(B, P, m) \xrightarrow{\varepsilon} (B', P', m)
		} \ (\target{Px86-PropW}{\textsc{Prop-W}})
		\quad
		\inferrule{
			B(\tau) = \flushE(x) \cdot b \\\\ B' = B[\tau \mapsto b] \\\\ P(x) = \varepsilon
		}{
			(B, P, m) \xrightarrow{\varepsilon} (B', P, m)
		} \ (\target{Px86-PropFL}{\textsc{Prop-FL}})
	\]
	\splitline
	\[
		\inferrule{
			P(x) = v \cdot p \quad m' = m[x \mapsto v] \quad P' = P[x \mapsto p]
		}{
			(B, P, m) \xrightarrow{\varepsilon} (B, P', m')
		} \ (\target{Px86-Persist}{\textsc{Persist}})
	\]
	\splitline
	\[ \operatorname{get} (b, p, m) = \lambda x. \left\{ \begin{array}{cc}
			v     & b = b_1 \cdot \writeE (x, v) \cdot b_2 \wedge \writeE (x, \_) \in b_2 \\
			v     & \writeE (x, \_) \not\in b \wedge p = p_1 \cdot v                      \\
			m (x) & \otherwise
		\end{array} \right. \]
	\splitline
	\textbf{Failure Transitions:}
	\[
  \inferrule{
  }{
    (B,P,m) \xrightarrow{\nodeset} (\_, \_, m) .
		(\lambda \tau . \varepsilon, \lambda x. \varepsilon, \operatorname{reset}_m(m))
  }\quad\text{where}
  \]
   \[
\operatorname{reset}_m (m) = \lambda x . \left\{ \begin{array}{cc}
     0 & \volatile(\region(x))\\
     m(x) & \otherwise
   \end{array} \right. \]
	\bottomline
	\caption{Transition rules for the \PTSO memory subsystem.}
	\Description{Transition rules for the \PTSO memory subsystem.}
	\label{fig:px86-rules}
\end{figure*}

Similarly, to facilitate the refinement proof below, we define \iPTSO, the instrumented memory subsystem for Px86.

Formally, $\iPTSO.A$, the set of instrumented silent labels, is defined as
\begin{align*}
	\iPTSO.A
	&\triangleq \{(\tau, \propW(x, v)) \mid \tau \in \threadset, x \in \variables, v \in \values\} \\
	&\cup \{(\tau, \propFL(x)) \mid \tau \in \threadset, x \in \variables\} \\
	&\cup \{(\persist(x, v)) \mid x \in \variables, v \in \values\}.
\end{align*}

\begin{figure*}[t]
	\topline
	\raggedright\textbf{Memory Transitions:}
	\[
		\inferrule{
			S' = S \uplus \{s\} \\\\
			\operatorname{get}(\instrumented{B}(\tau), \instrumented{P}(x), \instrumented{m})(x) = v, \_
		}{
			(\instrumented{B}, \instrumented{P}, \instrumented{m}, S) \xrightarrow{\tau,\, \readE(x, v), s} (\instrumented{B}, \instrumented{P}, \instrumented{m}, S')
		} \ (\target{iPx86-Read}{\textsc{Read}})
		\quad
		\inferrule{
			S' = S \uplus \{s\} \\\\
			\instrumented{B}' = \instrumented{B}[\tau \mapsto \instrumented{B}(\tau) \cdot (l, s)] \\\\
			\type(l) \in \{\writeE, \flushE\}
		}{
			(\instrumented{B}, \instrumented{P}, \instrumented{m}, S) \xrightarrow{\tau,\, l, s} (\instrumented{B}', \instrumented{P}, \instrumented{m}, S')
		} \ (\target{iPx86-WFlush}{\textsc{Write/Flush}})
	\]
	\[
		\inferrule{
			S' = S \uplus \{s\} \\\\
			\operatorname{get}(\varepsilon, \instrumented{P}(x), \instrumented{m})(x) = v_1, \_ \\\\
			\instrumented{B}(\tau) = \varepsilon \\\\
			\instrumented{P}' = \instrumented{P}[x \mapsto \instrumented{P}(x) \cdot (v_2, s)]
		}{
			(\instrumented{B}, \instrumented{P}, \instrumented{m}, S) \xrightarrow{\tau,\, \RMW(x, v_1, v_2), s} (\instrumented{B}, \instrumented{P}', \instrumented{m}, S')
		} \ (\target{iPx86-RMW}{\textsc{RMW}})
		\quad
		\inferrule{
			S' = S \uplus \{s\} \\\\
			\operatorname{get}(\varepsilon, \instrumented{P}(x), \instrumented{m})(x) = v, \_ \\\\
			\instrumented{B}(\tau) = \varepsilon
		}{
			(\instrumented{B}, \instrumented{P}, \instrumented{m}, S) \xrightarrow{\tau,\, \RexE(x, v), s} (\instrumented{B}, \instrumented{P}, \instrumented{m}, S')
		} \ (\target{iPx86-RMWFail}{\textsc{RMW-Fail}})
	\]
	\[
		\inferrule{
			S' = S \uplus \{s\} \\\\
			\instrumented{B}(\tau) = \varepsilon
		}{
			(\instrumented{B}, \instrumented{P}, \instrumented{m}, S) \xrightarrow{\tau,\, \fenceE, s} (\instrumented{B}, \instrumented{P}, \instrumented{m}, S')
		} \ (\target{iPx86-Fence}{\textsc{Fence}})
	\]
	\splitline
	\[
		\inferrule{
			\instrumented{B}(\tau) = (\writeE(x, v), s) \cdot \instrumented{b} \\\\
			\instrumented{B}' = \instrumented{B}[\tau \mapsto \instrumented{b}] \quad \alpha = \tau, \propW(x, v) \\\\
			\instrumented{P}' = \instrumented{P}[x \mapsto \instrumented{P}(x) \cdot (v, s)]
		}{
			(\instrumented{B}, \instrumented{P}, \instrumented{m}, S) \xrightarrow{\alpha, s} (\instrumented{B}', \instrumented{P}', \instrumented{m}, S)
		} \ (\target{iPx86-PropW}{\textsc{PropW}})
		\quad
		\inferrule{
			\instrumented{B}(\tau) = (\flushE(x), s) \cdot \instrumented{b} \\\\
			\instrumented{B}' = \instrumented{B}[\tau \mapsto \instrumented{b}] \quad \alpha = \tau, \propFL(x) \\\\
			\instrumented{P}(x) = \varepsilon
		}{
			(\instrumented{B}, \instrumented{P}, \instrumented{m}, S) \xrightarrow{\alpha, s} (\instrumented{B}', \instrumented{P}, \instrumented{m}, S)
		} \ (\target{iPx86-PropFL}{\textsc{PropFL}})
	\]
	\splitline
	\[
		\inferrule{
			\instrumented{P}(x) = (v, s) \cdot \instrumented{p} \\\\
			\instrumented{m}' = \instrumented{m}[x \mapsto (v, s)] \\\\
			\instrumented{P}' = \instrumented{P}[x \mapsto \instrumented{p}] \\\\
			\alpha = \persist(x, v)
		}{
			(\instrumented{B}, \instrumented{P}, \instrumented{m}, S) \xrightarrow{\alpha, s} (\instrumented{B}, \instrumented{P}', \instrumented{m}', S)
		} \ (\target{iPx86-Persist}{\textsc{Persist}})
	\]
	\splitline
	\[
		\operatorname{get}(\instrumented{b}, \instrumented{p}, \instrumented{m}) = \lambda x. \left\{
		\begin{array}{ll}
			v, s                  & \instrumented{b} = \instrumented{b}_1 \cdot (\writeE(x, v), s) \cdot \instrumented{b}_2 \wedge (\writeE(x, \_), \_) \not\in \instrumented{b}_2 \\
			v, s                  & (\writeE(x, \_), \_) \not\in \instrumented{b} \wedge \instrumented{p} = \instrumented{p}_1 \cdot (v, s) \\
			\instrumented{m}(x) & \otherwise
		\end{array} \right.
	\]
	\splitline
	\textbf{Failure Transitions:}
	\[
		\inferrule{
		}{
			(\instrumented{B}, \instrumented{P}, \instrumented{m}, S) \xrightarrow{\nodeset} (\lambda \tau . \varepsilon, \lambda x . \varepsilon, \operatorname{reset}_m(\instrumented{m}), S)
		}\quad\text{where}
	\]
	\[
		\operatorname{reset}_m(\instrumented{m}) = \lambda x . \left\{
		\begin{array}{cc}
			(0, 0) & \volatile(\region(x)) \\
			\instrumented{m}(x) & \otherwise
		\end{array} \right.
	\]
	\bottomline
	\caption{Transition rules for the instrumented memory subsystem \iPTSO.}
	\Description{Transition rules for the instrumented memory subsystem \iPTSO.}
	\label{fig:ipx86-rules}
\end{figure*}

An \emph{instrumented persistent buffer} $\instrumented{p}$ is a sequence of pairs $(v, s)$ where $v \in \values$ and $s \in \mathbb{N}$.
The instrumented persistent buffer mapping $\instrumented{P}$ is defined as a mapping from each shared variable $x \in \variables$ to an instrumented persistent buffer $\instrumented{p}$.
We define $\gamma((v, s)) = v$ and lift it to an instrumented persistent buffer $\instrumented{p}$ by applying $\gamma$ to each element of $\instrumented{p}$.
Besides, $\gamma(\instrumented{P}) = \lambda x. \gamma(\instrumented{P}(x))$.

$\iPTSO.Q$ consists of tuples of the form $(\instrumented{B}, \instrumented{P}, \instrumented{m}, S)$ where $S \subseteq \mathbb{N}$ is a set of natural numbers.
Similar to \iDSM, the set $S$ is used to track which serial numbers have been used already and should only contain serial numbers present in $\instrumented{B}, \instrumented{P}$ or $\instrumented{m}$.
The initial state $\iPTSO.Q_0$ is $\{(\lambda \tau. \varepsilon, \lambda x. \varepsilon, \lambda x. (0, 0), \{0\})\}$.
The transitions of \iPTSO are given in~\Cref{fig:ipx86-rules}.

\begin{theorem}
	\label{thm:iptso-instruments-ptso}
	Let $\gamma \triangleq \lambda (\instrumented{B}, \instrumented{P}, \instrumented{m}, S). (\gamma(\instrumented{B}), \gamma(\instrumented{P}), \gamma(\instrumented{m}))$.
	\iPTSO is a $\gamma$-instrumentation of \PTSO.
\end{theorem}

\begin{theorem}\label{thm:px86-refines-dsm}
  $\PTSO \prec \DSM$.
\end{theorem}

\begin{proof}
  We use~\Cref{lem:refinement-criterion} to prove the refinement relation $\PTSO \preccurlyeq \DSM$.
  The simulation relation is defined as follows.
  For any $q = (B, P, m) \in
  Q_{\PTSO}$ and $(B', C', m') \in Q_{\DSM}$,
  suppose $(\instrumented{B'}, \instrumented{C'}, \instrumented{m'})$ is the corresponding \iDSM state.
  We have $q \sim q'$ if and only if $B' = B$, $m' = m$, and for each $x \in \variables$,
  \begin{itemize}
	\item if $\exists v. \exists \eta.\instrumented{C'} (\eta) (x) = (v, s) \wedge m (x) \neq (v, s)$, then $P (x) = p \cdot v$ for some $p \in \values^{\ast}$.
	\item Otherwise, $P (x) = \varepsilon$
  \end{itemize}
	It is clear that $(\lambda \tau . \varepsilon, \lambda x.  \varepsilon, \lambda x. 0) \sim (\lambda \tau . \varepsilon, \lambda \eta .  \lambda x. \bot, \lambda x. 0)$ holds, i.e. condition (1) is true.

	For condition (3), consider any $q, q' \in Q_{\PTSO}$, $\Xi \subseteq \nodeset$, and $q'' \in Q_{\DSM}$.
	Suppose that $q \xrightarrow{\Xi}_{\PTSO} q'$ and $q \sim q''$.
	The failure transition of $\PTSO$ is only defined on $\nodeset$ that resets all store buffers and the persistent buffer, therefore $\Xi = \nodeset$.
	The failure transition of $\DSM$ on $\nodeset$ does the same with store buffers and caches.
	It follows directly from the definition that
	$q'' \xrightarrow{\Xi}_{\DSM} q'''$ where $q' \sim q'''$.

	Now for condition (2), consider any $q, q' \in Q_{\PTSO}$, observable trace $t$, and $q'' \in Q_{\DSM}$.
	Suppose that $q \observe[\PTSO]{t} q'$ and $q \sim q''$.
	From~\Cref{thm:instrumentation-trace-correspondence}, there is an instrumented trace $\iT$ such that $\instrumented{q} \observe[\iPTSO]{\iT} \instrumented{q'}$, where $\gamma(\instrumented{q}) = q$, $\gamma(\instrumented{q'}) = q'$ and $\obs(\gamma(\iT)) = t$.
  We can construct another instrumented trace $\iT'$ for \iDSM by reordering the instrumented silent transitions in $\iT$ as follows.
  For every $l \in \iT$ such that $l = (\alpha, s), \alpha = (\_, \propW(x, v))$, we check if it has
  persisted in $\iT$, i.e. whether there is a $l' \in \iT$ such that $l' = (\persist(x, v), s)$.
  If so, we move the $l'$ after $l$, so that the value $v$ persists from the cache to the main memory immediately.

  It can be proved by induction that $\instrumented{q''} \xrightarrow{\iT'}_{\iDSM} \instrumented{q'''}$ where $\gamma(\instrumented{q''}) = q''$ and $\gamma(\instrumented{q'''}) = q'''$.
  Indeed, only \persist transitions are reordered, which do not alter failure-free program
  behavior.
  Let $\instrumented{q'} = (B, P, m)$, $\instrumented{q'''} = (B', C, m')$.
  Since all transitions that modify the store buffers are kept as is, it is clear that $B = B'$.
  In $\iT'$, a value persists to the main memory only if it has persisted in $\iT$.
  For each $x \in \variables$, the reordering of
  \persist transitions ensures that stores of $x$ persist in $\iT$ in the same
  order as they are propagated from the store buffers.
  Since the persistent buffer in $\PTSO$ is FIFO, this is exactly the order that stores of
  $x$ persist under $\PTSO$.
  Therefore $m = m'$.

  For every $x \in \variables$, if $P (x) = \varepsilon$, every store to $x$ must have persisted, and in $\iT'$ all values have persisted as well.
  We have $C (x) = \bot$.
  Otherwise, suppose $P (x) = p \cdot (v, s)$.
  From the operational semantics of \iPTSO, $v$ has not persisted in $\iT$, and it must have not persisted in $\iT'$ as well.
  Therefore $v$ must remain in at least one cache and $m (x) \neq (v, s)$.
  By using~\Cref{thm:instrumentation-trace-correspondence} again, we know that $q' \sim q''$, and thus $\PTSO \preccurlyeq \DSM$.

  At last, $\PTSO \prec \DSM$ as we have shown \DSM-unique behavior in~\Cref{sec:dsm-memory-subsystems}.
\end{proof}

\section{\texorpdfstring
  {Proofs for~\Cref{sec:ddsm-semantics}}
  {Proofs for Section 5}
 }

\label{appendix:proof-declarative}

To establish the equivalence between the operational and declarative model, here we first propose an intermediate model called \ODSM.
The equivalence proof is divided into two parts.
We first prove the equivalence of \DDSM and \ODSM by showing they refine each other in Appendix~\ref{appendix:proof-ddsm-odsm-equivalence}.
We then leverage~\Cref{lem:refinement-criterion} to establish a bi-simulation between \ODSM and \DSM in Appendix~\ref{appendix:proof-dsm-odsm-equivalence}.

\begin{definition}
	\label{def:operational-declarative-dsm}
	The operational-declarative model \ODSM is a memory subsystem $(Q, \Sigma, Q_0, T, \Omega)$ such that $Q = \egraph \times 2^{\eventset \times \eventset}, \Sigma = \plabel$ and $Q_0 = \{(G_0, \tpo_0) \mid G_0.E = \{(\bot, 0, \writeE(x, 0)) \mid x \in \variables\}, \text{$G_0$ is $\DDSM$-consistent w.r.t. $\tpo_0$}\}$.
	The transitions $T$ and $\Omega$ are defined by the following rules.
	\[
		\inferrule{
			G'.E \in \add(G.E, \tau, l) \\\\
			G.\rf \subseteq G'.\rf \\\\
			G.V \subseteq G'.V \quad G.P \subseteq G'.P \\\\
			\text{$G'$ is $\DDSM$-consistent w.r.t. $\tpo'$}
		}
		{(G, \tpo) \xrightarrow{\tau, l} (G', \tpo')}
		~
		\inferrule{
			G'.E = G.E \\\\
			G.\rf = G'.\rf \\\\
			G.V \subseteq G'.V \quad G.P \subseteq G'.P \\\\
			\text{$G'$ is $\DDSM$-consistent w.r.t. $\tpo'$}
		}
		{ (G, \tpo) \xrightarrow{\varepsilon} (G', \tpo') }
		~
		\inferrule{
			G'.E = \nabla(G, \Xi) \\\\
			G'.V = G'.E \cap \initset \\\\
			G'.P = G'.E \cap \initset_\bot \\\\
			\text{$G'$ is $\DDSM$-consistent w.r.t. $\tpo'$}
		}
		{ (G, \tpo) \xrightarrow{\Xi} (G', \tpo') }
	\]
\end{definition}

Before delving into the proof, here we first present some rudimentary results that facilitate the equivalence proof.

\begin{lemma}
  \label{lem:po-rf-acyclic}
  If $G$ is \DDSM-consistent, then $G.\po \cup G.\rf$ is acyclic.
\end{lemma}
\begin{proof}
  Since $G$ is \DDSM-consistent, it is \DDSM-consistent w.r.t. some strict order $\tpo$.
  If $G.\po \cup G.\rf$ is cyclic, there is $r \in G.E \cap (\readE \cup \RexE)$ and $w \in G.E \cap (\writeE \cup \RMW)$ such that $(w, r) \in G.\rf$ and $(r, w) \in G.\po$.
  From~\link{ddsm-po}, we have $(r, w) \in \tpo$.
  Since $G.\po$ is a strict order, from~\link{ddsm-rf} we have $(w, r) \in \tpo$, which contradicts with~\link{ddsm-total}.
\end{proof}

The following definition and its properties are useful for the equivalence proof.

\begin{definition}
  For an observable trace $t$=$l_1 l_2 \ldots l_n$, we write $t \in \traces (G, E_0)$, if $G.E \cap \initset \subseteq E_0$ and for each $1 \leqslant i \leqslant n$, $l_i =
  (\src (e_i), \lab (e_i))$, where $e_1, e_2, \ldots, e_n$ is an
  enumeration of $G.E \setminus E_0$, and for any $1 \leqslant i, j
  \leqslant n$, if $(e_i, e_j) \in G. \po \cup G.\rf$, then $i < j$.
  \label{def:traces-of-execution-graphs}
\end{definition}

Intuitively, $\traces (G, E_0)$ is the set of observable traces that correspond to a topological sort of $G.E \setminus E_0$ w.r.t. $G.\po \cup G.\rf$.
The following two properties follow directly from the definition of execution graphs and~\Cref{def:graph-generated-by}.

\begin{proposition}\label{prop:graph-trace-1}
  If $q \observe[P]{t} q'$ and $t \in \traces (G, E_0)$, then $G$ is generated by the program $P$ from initial state $q$ and event set $E_0$ to final state $q'$.
\end{proposition}

\begin{proposition}\label{prop:graph-trace-2}
  If $G$ is generated by program $P$ from initial state $q$ and event set $E_0$ to final state $q'$, then for every $t \in \traces (G, E_0)$, $q \observe[P]{t} q'$.
\end{proposition}

The following property is derived from~\Cref{lem:po-rf-acyclic}.

\begin{proposition}
  \label{prop:traces-nonempty}
  If $G$ is \DDSM-consistent, then $\traces(G, E_0)$ is non-empty for any event set $E_0$ such that $G.E \cap \initset \subseteq E_0$.
\end{proposition}

Failures should not be `stuck', i.e. there should always be a post-failure memory state.
The following two lemmas formalize this property for \DSM and \ODSM.

\begin{lemma}
  If $(B, C, m)$ is a memory state of \DSM, then for any $\Xi \subseteq \nodeset$, there exists $B', C', m'$ such that $(B, C, m) \xrightarrow{\Xi}_{\DSM} (B', C', m')$.
  \label{lem:dsm-failure-nonempty}
\end{lemma}
\begin{proof}
  The failure transitions of \DSM are deterministic, thus this lemma holds.
\end{proof}

\begin{lemma}
  If $G$ is \DDSM-consistent w.r.t. $\tpo$, then for any $\Xi \subseteq \nodeset$, there exists $G'$ and $\tpo'$ such that $(G, \tpo) \xrightarrow{\Xi}_{\ODSM} (G', \tpo')$.
  \label{lem:odsm-failure-nonempty}
\end{lemma}
\begin{proof}
  Let $G'.E = \nabla(G, \Xi)$, $G'.\rf = \emptyset$, $G'.V = G'.E \cap \initset$, $G'.P = G'.E \cap \initset_\bot$, and let $\tpo'$ be any total order on $G'.E$ such that $G'.\po \subseteq \tpo'$, $G'.\mo = \displaystyle\bigcup_{x \in \variables} [\writeE_x]; \tpo; [\writeE_x]$.
  It can be easily verified that $(G, \tpo) \xrightarrow{\Xi}_{\ODSM} (G', \tpo')$.
  In particular, $G'.\rf$ is a reads-from relation on $G'.E$ since there are no reads or RMWs in $\nabla(G, \Xi)$.
\end{proof}

The \emph{preserved program order} $\ppo$ for a given execution graph $G$ is given by
\[
G. \ppo = \{ (a, b) \in G.\po \mid a \in \writeE \cup \flushE \Rightarrow b \not\in \readE \}
\]

And we define the \emph{external read-from} to be $G.\rfe \triangleq G.\rf \setminus G.\po$. The following property is useful in the subsequent proof.

\begin{lemma}
  If the execution graph $G$ is \DDSM-consistent w.r.t. the strict order $\tpo$, then $G.\rfe \cup G.\ppo \cup \tpo \cup G.\fr(\tpo)$ is acyclic.
  \label{lemma:ddsm-acyclic-rfe-ppo}
\end{lemma}
\begin{proof}
  Since $G$ is \DDSM-consistent w.r.t. $\tpo$, $\tpo$ is total on $G.E \setminus \readE$ by \link{ddsm-total}.
  Therefore, without loss of generality, we can assume there are at most two non-$\readE$ events in a
  $G.\rfe \cup G.\ppo \cup \tpo \cup G.\fr(\tpo)$ cycle (otherwise, we can always construct such a cycle since $\tpo$ is transitive).
  \begin{itemize}
    \item If the cycle has no non-$\readE$ events, then it must be a $G.\ppo$ cycle which contradicts with the acyclicity of $G.\po$.
    \item If the cycle has a single non-$\readE$ event $e$, then we have $(e, e) \in G.\rfe^{?}; G.\ppo^{+}; G.\fr(\tpo)^{?}$. In that case, one of the following holds:
    \begin{itemize}
      \item $(e, e) \in G.\ppo^{+} \subseteq G.\po$, which contradicts with the acyclicity of $G.\po$.
      \item $(e, e) \in G.\ppo^{+}; G.\fr(\tpo) \subseteq G.\po; G.\fr(\tpo)$, which contradicts with \link{ddsm-coherence}.
      \item $(e, e) \in G.\rfe; G.\ppo^{+} \subseteq G.\rf; G.\po$, which contradicts with~\Cref{lem:po-rf-acyclic}.
      \item $(e, e) \in G.\rfe; G.\ppo^{+}; G.\fr(\tpo) \subseteq \tpo; G.\fr(\tpo)$, which contradicts with \link{ddsm-fr}.
    \end{itemize}
    \item If the cycle has two non-$\readE$ events, then we have $(e_1, e_2) \in \tpo$ for some $e_1, e_2 \in G.E \setminus \readE$, and either $(e_2, e_1) \in G.\ppo \cup G.\rfe \cup G.\fr(\tpo)$ or $(e_2, e_1) \in (G.\ppo \cup G.\rfe); [\readE]; G.\ppo^{\ast}; (G.\ppo \cup G.\fr(\tpo))$.
    The former case is invalid since $\tpo; G.\ppo$, $\tpo; G.\rfe$ and $\tpo; G.fr(\tpo)$ are irreflexive by \link{ddsm-po}, \link{ddsm-rf} and \link{ddsm-fr}. In the latter case, one of the following is true:
    \begin{itemize}
      \item $(e_2, e_2) \in G.\ppo^{+}; \tpo \subseteq G.\ppo; \tpo$, which contradicts with \link{ddsm-po}
      \item $(e_2, e_2) \in G.\ppo^{+}; G.\fr(\tpo); \tpo$, which entails that there is $e$ such that $(e, e) \in G.\fr(\tpo); \tpo$ and contradicts with \link{ddsm-fr}
      \item $(e_2, e_2) \in G.\rfe; G.\ppo^{+}; \tpo \subseteq G.\rfe; \tpo$, which contradicts with \link{ddsm-rf}
      \item $(e_2, e_2) \in G.\rfe; G.\ppo^{\ast}; G.\fr(\tpo); \tpo \subseteq \tpo; G.\fr(\tpo); \tpo$, which contradicts with \link{ddsm-fr}
    \end{itemize}
  \end{itemize}
\end{proof}

\subsection{\texorpdfstring{Equivalence of \DDSM and the Intermediate Model \ODSM}{Equivalence of DDTSO and the Intermediate Model DTSO-opdl}}

\label{appendix:proof-ddsm-odsm-equivalence}

\begin{lemma}
  \label{lem:odsm-observable-trace-to-graph-traces}
  If $(G, \tpo) \observe[\ODSM]{t} (G', \tpo')$ for some observable trace $t$, then $t \in \traces (G', G.E)$.
\end{lemma}
\begin{proof}
  Suppose $t = l_1l_2\ldots l_n$.
  It can be easily proved by induction on $n$ that there is an enumeration $e_1, e_2, \ldots, e_n$ of $G'.E \setminus G.E$ such that $l_i = (\src(e_i), \lab (e_i))$ for all $1 \leqslant i \leqslant n$.
  In particular, since the function $\add$ only adds a non-initialization event, $e_i$ must be a non-initialization event as well, thus $G'.E \cap \initset \subseteq G.E$.
  For any $1 \leqslant i, j \leqslant n$, if $(e_i, e_j) \in G'. \po$, we have $\src(i) = \src(j) \in \threadset$ and $\num(i) < \num(j)$.
  Therefore, $l_i$ must precede $l_j$ in $t$, i.e. $i < j$.
  If $(e_i, e_j) \in G'.\rf$, $e_i$ must have been added to the execution graph before $e_j$, i.e. $i < j$, because otherwise the second requirement in~\Cref{def:reads-from} would be violated when $e_j$ is added.
  Thus we have $t \in \traces(G', G.E)$.
\end{proof}

\begin{lemma}
  \label{lem:odsm-refines-ddsm}
  \ODSM $\preccurlyeq$ \DDSM
\end{lemma}
\begin{proof}
  Suppose the program state $q$ is reachable under the memory subsystem $\ODSM$,
  then there exists observable traces $t_1, t_2, \ldots, t_n$,
  failures $\Xi_1, \Xi_2, \ldots, \Xi_{n - 1} \subseteq \nodeset$,
  program states $q_1, q_1' \ldots, q_n, q_n' \in Q_P$,
  and memory states $(G_1, \tpo_1), (G_1', \tpo_1'), \ldots, (G_n, \tpo_n), (G_n', \tpo_n') \in Q_{\ODSM}$ such that:
  \begin{subequations}\label{eq:odsm-refines-ddsm-proof-witness}
    \begin{align}
      q_1 \in Q_{0, P}, (G_1, \tpo_1) \in Q_{0, \ODSM} \text{ and } q_n' = q
      \label{eq:odsm-refines-ddsm-proof-witness-a} \\
      (q_{i}, (G_{i}, \tpo_{i})) \observe[P \times \ODSM]{t_i} (q_{i}', (G_i', \tpo_i'))
      \text{ for each } 1 \leqslant i \leqslant n
      \label{eq:odsm-refines-ddsm-proof-witness-b} \\
      (q_i', (G_i', \tpo_i')) \xrightarrow{\Xi_i}_{P \times \ODSM} (q_{i+1}, (G_{i+1}, \tpo_{i+1}))
      \text{ for each } 1 \leqslant i < n
      \label{eq:odsm-refines-ddsm-proof-witness-c}
    \end{align}
  \end{subequations}
  Using \Cref{prop:product-lts} and the definition of the failure transitions of the synchronized system $P \times \ODSM$,
  \eqref{eq:odsm-refines-ddsm-proof-witness-b} and \eqref{eq:odsm-refines-ddsm-proof-witness-c} are equivalent to:
  \begin{subequations}\label{eq:odsm-refines-ddsm-proof-decomp}
    \begin{align}
      q_{i} \observe[P]{t_i} q_i' \text{ and }
      (G_i, \tpo_i) \observe[\ODSM]{t_i} (G_i', \tpo_i')
      \text{ for each } 1 \leqslant i \leqslant n
      \label{eq:odsm-refines-ddsm-proof-decomp-a}\\
      q_{i}' \xrightarrow{\Xi_i}_{P} q_{i + 1} \text{ and }
      (G_i', \tpo_i') \xrightarrow{\Xi_i}_{\ODSM} (G_{i+1}, \tpo_{i+1})
      \text{ for each } 1 \leqslant i < n
      \label{eq:odsm-refines-ddsm-proof-decomp-b}
    \end{align}
  \end{subequations}
  We apply~\Cref{lem:odsm-observable-trace-to-graph-traces} to \eqref{eq:odsm-refines-ddsm-proof-decomp-a} to obtain:
  \begin{equation}
    \label{eq:odsm-refines-ddsm-proof-traces}
      t_i \in \traces(G_i', G_i.E)
      \text{ for each } 1 \leqslant i \leqslant n
  \end{equation}
  \eqref{eq:odsm-refines-ddsm-proof-traces}, \eqref{eq:odsm-refines-ddsm-proof-decomp-a} and~\Cref{prop:graph-trace-1} then entail that $G_i'$ is generated by $P$ from initial state $q_i$ and event set $G_i.E$ to final state $q_i'$.
  In particular, since $(G_1, \tpo_1) \in Q_{0, \ODSM}$, we have $G_1.E = E_0 = \{(\bot, 0, \writeE(x, 0)) \mid x \in \variables\}$.
  From~\eqref{eq:odsm-refines-ddsm-proof-decomp-b} and the failure transition of \ODSM, we have for $1 \leqslant i < n$, $G_{i+1}.E$ = $\nabla(G_{i}', \Xi_i)$.

  Note that for any initial state $(G, \tpo) \in Q_{0, \ODSM}$, $G$ is \DDSM-consistent w.r.t. $\tpo$.
  All transitions of \ODSM preserve \DDSM-consistency.
  By induction, $G_i'$ is \DDSM-consistent for each $1 \leqslant i \leqslant n$.
  Therefore, $q$ is reachable under \DDSM.
\end{proof}

\begin{lemma}
  \label{lem:execution-graph-odsm-trace}
  If $t \in \traces(G, E)$ where the execution graph $G$ is \DDSM-consistent w.r.t. the strict order $\tpo$, then $(G|_E, \tpo|_E) \observe[\ODSM]{t} (G, \tpo)$, where $G|_E = (G.E \cap E, G.V \cap E, G.P \cap E, G.\rf|_E, G.\mo|_E)$.
\end{lemma}
\begin{proof}
  Since $t \in \traces(G, E)$,
  we have $G.E \cap \initset \subseteq E$,
  $t=l_1 l_2 \ldots l_n$ and for each $1 \leqslant i \leqslant n$, $l_i = (\src (e_i), \lab (e_i))$, where $e_1, e_2, \ldots, e_n$ is an enumeration of $G.E \setminus E$, and for any $1 \leqslant i, j \leqslant n$, if $(e_i, e_j) \in G. \po \cup G.\rf $, then $i < j$.
  Let $G_i = G|_{E \cup \{e_1, e_2, \ldots, e_i\}}$ and $\tpo_i = \tpo|_{E \cup \{e_1, e_2, \ldots, e_i\}}$ for each $1 \leqslant i \leqslant n$.
  In particular, $G_0 = G|_E$ and $\tpo_0 = \tpo|_E$.

  We first need to prove that $G_i$ is a well-defined execution graph for all $0 \leqslant i \leqslant n$, i.e. the constraints in~\Cref{def:execution-graph} still hold.
  Notice that for any sets $A, B$ and $C$, we have $A \subseteq B$ entails $A \cap C \subseteq B \cap C$.
  Besides, if $r$ is a strict total order on $A$, $r|_B$ is then a strict total order on $A \cap B$.
  It follows directly that:
  \begin{itemize}
    \item $G_i.E \cap (\initset \cup \readE \cup \RMW \cup \RexE \cup \fenceE) \subseteq G_i.V \subseteq G_i.E$
    \item $G_i.E \cap \initset_\bot \subseteq G_i.P \subseteq G_i.V \cap (\writeE \cup \RMW \cup \readE \cup \RexE)$
    \item $G_i.\mo$ is a modification order on $G_i.E$.
  \end{itemize}
  Besides, since $(e_i, e_j) \in G.\rf$ entails $i < j$, we have $G_i.\rf$ is a reads-from relation on $G_i.E$ per~\Cref{def:reads-from}.
  Thus $G_i$ is a well-defined execution graph.

  We then prove that $G_i$ is \DDSM-consistent w.r.t. $\tpo_i$ for all $0 \leqslant i \leqslant n$, i.e. all axioms in~\Cref{fig:ddsm-axioms} still hold for $G_i$ and $\tpo_i$.
  \link{ddsm-total}, \link{ddsm-mo}, \link{ddsm-rf}, \link{ddsm-po} and \link{ddsm-visible} follow directly from the same reasoning above.

  For \link{ddsm-fr}, suppose $(r, w) \in G_i.\fr(\tpo_i)$, then there is $w' \in G_i.E$ such that $(w', r) \in G_i.\rf$ and $(w', w) \in \tpo_i$.
  By definition, $(w', r) \in G.\rf$ and $(w', w) \in \tpo$, and $(r, w) \in G.\fr(\tpo) \subseteq \tpo$.
  Besides, $r, w \in G_i.E$, thus $(r, w) \in \tpo_i$.
  \link{ddsm-coherence} can be proved analogously.

  For \link{ddsm-persist-flush}, suppose $w \in \domain([G_i.E_x]; \tpo_i ; [G_i.V \cap \flushE_x])$, there is $e \in \flushE_x \cap G_i.V$ such that $(w, e) \in \tpo_i \subseteq \tpo$.
  Since $e \in G.V$, we have $w \in G.P$.
  By definition of $G|_E$, it follows that $w \in G_i.P$.
  \link{ddsm-persist-tpo} can be proved analogously.

  Besides, notice that for each $1 \leqslant i \leqslant n$, the following holds:
  \begin{itemize}
    \item $G_i.E = G_{i-1}.E \cup \{e_i\} \in \add(G_{i-1}.E, \src(e_i), \lab(e_i))$
    \item $G_{i-1}.\rf \subseteq G_i.\rf$
    \item $G_{i-1}.V \subseteq G_i.V$
    \item $G_{i-1}.P \subseteq G_i.P$
  \end{itemize}
  Therefore, $(G_{i-1}, \tpo_{i-1}) \xrightarrow{l_i}_{\ODSM} (G_{i}, \tpo_i)$.
  By induction on $n$, we have $(G|_E, \tpo|_E) \observe[\ODSM]{t} (G, \tpo)$.
\end{proof}

\begin{lemma}
  \label{lem:ddsm-refines-odsm}
  \DDSM $\preccurlyeq$ \ODSM
\end{lemma}
\begin{proof}
  Suppose the program state $q$ is reachable under the declarative model \DDSM. From~\Cref{def:ddsm}, there exist execution graphs $G_1, \ldots, G_n \in \egraph$, program states
  $ q_1, \ldots, q_{n}, q_1', \ldots, q_{n}' \in Q_P$ and failures $\Xi_1, \Xi_2, \ldots, \Xi_{n - 1} \subseteq \nodeset$
  such that
  \begin{enumerate}
    \item $q_1 \in Q_{0, P}$ and $q_{n}' = q$

    \item $G_1$ is generated by $P$ from initial state $q_1$ and event set $E_0$ to final state $q_1'$, where $E_0 = \{(\bot, 0, \writeE(x, 0)) \mid x \in \variables\}$

    \item For all $1 < i \leqslant n$, $G_i$ is generated by $P$ from initial state $q_{i}$ and event set $\nabla(G_{i-1}, \Xi_{i-1})$ to final state $q_{i}'$.

    \item For all $1 \leqslant i \leqslant n$, $G_i$ is $\DDSM$-consistent

    \item For all $1 \leqslant i < n$, $q_{i}' \xrightarrow{\Xi_{i}}_{P} q_{i+1}$
  \end{enumerate}

  It follows from \Cref{lem:po-rf-acyclic} that $G_i.\po \cup G_i.\rf$ is a strict partial order.
  By~\Cref{prop:graph-trace-2,prop:traces-nonempty}, there exist observable traces $t_1, t_2, \ldots, t_n$ such that
  $q_i \observe[P]{t_i} q_i'$ for each $1 \leqslant i \leqslant n$, $t_1 \in \traces(G_1, E_0)$, and $t_i \in \traces(G_i, \nabla(G_{i-1}, \Xi_{i-1}))$ for $1 < i \leqslant n$.

  Since $G_i$ is \DDSM-consistent, it is \DDSM-consistent w.r.t. some strict order $\tpo_i$.
  We then apply~\Cref{lem:execution-graph-odsm-trace} to obtain:
  \begin{subequations}
  	\label{eq:ddsm-refines-odsm-proof-transition}
  	\begin{align}
  		(G_1|_{E_0}, \tpo_1|_{E_0}) \observe[\ODSM]{t_1} (G_1, \tpo_1)
  		\label{eq:ddsm-refines-odsm-proof-transition-a}
  		\\
  		\forall 1 < i \leqslant n.
  		(G_i|_{\nabla(G_{i-1}, \Xi_{i-1})}, \tpo_i|_{\nabla(G_{i-1}, \Xi_{i-1})}) \observe[\ODSM]{t_i} (G_i, \tpo_i)
  		\label{eq:ddsm-refines-odsm-proof-transition-b}
  	\end{align}
  \end{subequations}
  For any $1 < i \leqslant n$, suppose $G_i'$ is the execution graph such that $G_i'.E = \nabla(G_{i-1}, \Xi_{i-1}), G_i'.V = G_i'.E \cap \initset, G_i'.P = G_i'.E \cap \initset_\bot, G_i'.\mo = G_i|_{\nabla(G_{i-1}, \Xi_{i-1})}.\mo, G_i'.\rf = G_i|_{\nabla(G_{i-1}, \Xi_{i-1})}.\rf$.
  It is straightforward to verify that $G_i'$ is a valid execution graph.
  We can show that $G_i'$ is \DDSM-consistent w.r.t. $\tpo_i|_{\nabla(G_{i-1}, \Xi_{i-1})}$ similarly to the proof for~\Cref{lem:execution-graph-odsm-trace}.
  Therefore, $(G_{i-1}, \tpo_{i-1}) \xrightarrow{\Xi_{i-1}}_{\ODSM} (G_i', \tpo_i|_{\nabla(G_{i-1}, \Xi_{i-1})})$.
  By definition of the silent transitions in \ODSM, we have
  \begin{equation}
    \forall 1 < i \leqslant n.
  	(G_i', \tpo_i|_{\nabla(G_{i-1}, \Xi_{i-1})}) \xrightarrow{\varepsilon}_{\ODSM}
    (G_i|_{\nabla(G_{i-1}, \Xi_{i-1})}, \tpo_i|_{\nabla(G_{i-1}, \Xi_{i-1})})
  	\label{eq:ddsm-refines-odsm-proof-failure-transition}
  \end{equation}

  From \eqref{eq:ddsm-refines-odsm-proof-transition-a}, \eqref{eq:ddsm-refines-odsm-proof-transition-b}, \eqref{eq:ddsm-refines-odsm-proof-failure-transition} and~\Cref{prop:product-lts}, we have
  \begin{subequations}
    \begin{align}
      (q_1, G_1|_{E_0}, \tpo_1|_{E_0}) \observe[P \times \ODSM]{t_1} (q_1', G_1, \tpo_1)
      \label{eq:ddsm-refines-odsm-proof-synchroninzed-transition-a}
      \\
      \forall 1 < i \leqslant n.
      (q_i, G_i|_{\nabla(G_{i-1}, \Xi_{i-1})}, \tpo_i|_{\nabla(G_{i-1}, \Xi_{i-1})}) \observe[P \times \ODSM]{t_i} (q_i', G_i, \tpo_i)
      \label{eq:ddsm-refines-odsm-proof-synchroninzed-transition-b}
      \\
      \forall 1 < i \leqslant n.
      (q_{i-1}', G_{i-1}, \tpo_{i-1})
      \xrightarrow{\Xi_{i-1}; \ \varepsilon}_{P \times \ODSM}
      (q_i, G_i|_{\nabla(G_{i-1}, \Xi_{i-1})}, \tpo_i|_{\nabla(G_{i-1}, \Xi_{i-1})})
      \label{eq:ddsm-refines-odsm-proof-synchroninzed-transition-c}
    \end{align}
  \end{subequations}
  In particular, $G_1|_{E_0}.E = E_0 = \{(\bot, 0, \writeE(x, 0)) \mid x \in \variables\}$, thus $(G_1|_{E_0}, \tpo_1|_{E_0}) \in Q_{0, \ODSM}$.
  Since $q_n' = q$, we conclude that $q$ is reachable under \ODSM.
\end{proof}

\begin{corollary}
  The operational model \ODSM and declarative model \DDSM are equivalent.
  \label{corollary:odsm-ddsm-equivalence}
\end{corollary}

\subsection{\texorpdfstring{{Equivalence of \DSM and the Intermediate Model \ODSM}}{Equivalence of DTSO and the Intermediate Model DTSO-opdl}}

\label{appendix:proof-dsm-odsm-equivalence}

The next step is to prove that \ODSM and \DSM simulate each other.
The following simulation relation is utilized to establish a correspondence between \DSM and \ODSM memory states.

\begin{definition}
  \label{def:dsm-odsm-simulation-relation}
  $(B, C, m) \sim (G, \tpo)$ iff the following holds:
  \begin{enumerate}
    \item $G$ is \DDSM-consistent w.r.t. $\tpo$.
    \item $\forall \tau \in \threadset$. $B(\tau) = l_1 l_2 \ldots l_n$ iff there are $e_1, e_2, \ldots, e_n \in \writeE \cup \flushE$ such that for each $1 \leqslant i \leqslant n$, $l_i = \lab(e_i)$, $e_1 e_2 \ldots e_n$ is an enumeration of $G.E_\tau \setminus G.V$ and for any $1 \leqslant i, j \leqslant n$, if $(e_i, e_j) \in G.\po$, then $i < j$.
    \item $
      C = \lambda \eta. \lambda x.
      \begin{cases}
        \bot & \eta \not\in G.\theta(x) \\
        \valw(G.\zeta(x)) & \eta \in G.\theta(x)
      \end{cases}
    $
    \item $m = \lambda x. \valw(G.\mu(x))$
  \end{enumerate}
\end{definition}

\begin{lemma}
  \label{lem:dsm-odsm-failure-simulation}
  If $(B, C, m) \sim (G, \tpo)$, then for any $B', C', m', G', \tpo'$ and $\Xi$ such that $(B, C, m) \xrightarrow{\Xi}_{\DSM} (B', C', m')$ and $(G, \tpo) \xrightarrow{\Xi}_{\ODSM} (G', \tpo')$, $(B', C', m') \sim (G', \tpo')$ holds.
\end{lemma}
\begin{proof}
  From the definition of \ODSM failure transition, we have
  \begin{itemize}
    \item $G'.E = \nabla(G, \Xi)$
    \item $G'.V = G'.E \cap \initset$
    \item $G'.P = G'.E \cap \initset_\bot$
    \item $G'$ is \DDSM-consistent w.r.t. $\tpo'$
  \end{itemize}
  We now prove that $(B', C', m') \sim (G', \tpo')$, i.e. the conditions (1)-(4) in~\Cref{def:dsm-odsm-simulation-relation} are true.
  \begin{itemize}
    \item Condition (1) trivially holds.
    \item Condition (2): For each $\tau \in \threadset$,
    if $\node(\tau) \in \Xi$, we know $B'(\tau) = \varepsilon$ from the definition of $\operatorname{reset}_B$ in~\Cref{fig:dsm-rules}.
    Besides, per~\Cref{def:preserved-events} there is no $e \in \nabla(G, \Xi)$ such that $e \in G.E_\tau \setminus G.V$. Condition (2) is thus vacuously true.

    Otherwise, $\node(\tau) \not\in \Xi$, and $B'(\tau) = B(\tau) = l_1l_2\ldots l_n$.
    The simulation $(B, C, m) \sim (G, \tpo)$ entails that there are $e_1, e_2, \ldots, e_n \in \writeE \cup \flushE$ such that for each $1 \leqslant i \leqslant n$, $l_i = \lab(e_i)$, $e_1 e_2 \ldots e_n$ is an enumeration of $G.E_\tau \setminus G.V$ and for any $1 \leqslant i, j \leqslant n$, if $(e_i, e_j) \in G.\po$, then $i < j$.
    Per~\Cref{def:preserved-events}, $e_1, e_2, \ldots, e_n \in \nabla(G, \Xi) = G'.E $. Since $G'.V = G'E \cap \initset$, we have $e_1, e_2, \ldots, e_n \in G'.E_\tau \setminus G'.V$.
    Therefore, $e_1 e_2 \ldots e_n$ is enumeration of $G'.E_\tau \setminus G'.V$, and we have
    for any $1 \leqslant i, j \leqslant n$, if $(e_i, e_j) \in G'.\po$, then $(e_i, e_j) \in G.\po$, thus $i < j$.

    \item Condition (3): For each $\eta \in \pnodeset$,
    if $\eta \in \Xi$, we know $C'(\eta) = \lambda x. \bot$ from the definition of $\operatorname{reset}_C$ in~\Cref{fig:dsm-rules}.
    Per~\Cref{def:preserved-events}, there is no $e \in \nabla(G, \Xi)$ such that $\eta \in \src(e)$.
    Since $G'.\zeta(x) \in G'.V =  G'.E \cap \initset$ and $G'.\rf = \emptyset$.
    It follows that $\eta \not\in G'.\theta(x)$ for any $x \in \variables$, thus Condition (3) holds.

    Otherwise, $\eta \not\in \Xi$ and $C'(\eta) = C(\eta) = \lambda x.
    	\begin{cases}
    		\bot              & \eta \not\in G.\theta(x) \\
    		\valw(G.\zeta(x)) & \otherwise
    	\end{cases}
    $.
    For any $x \in \variables$,
    \begin{itemize}
    	\item If $\eta \in G.\theta(x)$, then per~\Cref{def:preserved-events} we have $(S, 0, \writeE(x, \valw(G.\zeta(x)))) \in \nabla(G, \Xi)$ and $\eta \in S$.
      $G'.V = G'.E \cap \initset$, thus $G'.\zeta(x) = (S, 0, \writeE(x, \valw(G.\zeta(x))))$.
      Since $G'.P = G'.E \cap \initset_\bot$, it follows that $(S, 0, \writeE(x, \valw(G.\zeta(x)))) \in \operatorname{fill}(x) \setminus G'.P$, thus $\eta \in G'.\theta(x)$ and $\valw(G'.\zeta(x)) = \valw(G.\zeta(x))$.
    	\item If $\eta \not\in G.\theta(x)$, from the same reasoning above, we have $\eta \not\in G'.\theta(x)$.
    \end{itemize}
    Therefore, we have $C'(\eta) = \lambda x.
    	\begin{cases}
    		\bot               & \eta \not\in G'.\theta(x) \\
    		\valw(G'.\zeta(x)) & \otherwise
    	\end{cases}
    $ and Condition (3) holds.

    \item Condition (4): For each $x \in \variables$, if $\region(x) \in \Xi \land \volatile(\region(x))$, we have $m'(x) = 0$ from the definition of $\operatorname{reset}_m$ in~\Cref{fig:dsm-rules}.
    Besides, $(\bot, 0, \writeE(x, 0)) \in \nabla(G, \Xi)$ per~\Cref{def:preserved-events}. Since $G'.P = G'.E \cap I_\bot$, we have $G'.\mu(x) = (\bot, 0, \writeE(x, 0))$. Thus $m'(x) = 0 = \valw(G'.\mu(x))$.

    Otherwise, we have $m'(x) = m(x) = \valw(G.\mu(x))$. Since $(\bot, 0, \writeE(x, \valw(G.\mu(x)))) \in \nabla(G, \Xi) = G'.E$ and $G'.P = G'.E \cap I_\bot$, we have $G'.\mu(x) = (\bot, 0, \writeE(x, \valw(G.\mu(x))))$, it follows that $m'(x) = \valw(G'.\mu(x))$.
  \end{itemize}
  Therefore, $(B', C', m') \sim (G', \tpo')$.
\end{proof}

\begin{lemma}
  If $(B, C, m) \sim (G, \tpo)$ and $(B, C, m) \observe[\DSM]{t} (B', C', m')$, then there exist $G', \tpo'$ such that $(G, \tpo) \observe[\ODSM]{t} (G', \tpo')$ and $(B', C', m') \sim (G', \tpo')$.
  \label{lem:dsm-odsm-trace-simulation}
\end{lemma}
\begin{proof}
  From $(B, C, m) \observe[\DSM]{t} (B', C', m')$, we have
  $(B, C, m) \xrightarrow{t'}_{\DSM} (B', C', m')$ for some failure-free trace $t'$ such that $t = \obs(t')$.
  By applying~\Cref{thm:instrumentation-trace-correspondence,thm:idsm-instruments-dsm}, we have $(\instrumented{B}, \instrumented{C}, \instrumented{m}, S) \xrightarrow{\iT}_{\iDSM} (\instrumented{B}', \instrumented{C}', \instrumented{m}', S')$ where
  $\iT = \gamma(t'), (B, C, m) = \gamma((\instrumented{B}, \instrumented{C}, \instrumented{m}, S))$ and $(B', C', m') = \gamma((\instrumented{B}', \instrumented{C}', \instrumented{m}', S'))$.

  We first construct the execution graph $G'$ and the strict order $\tpo'$ from the instrumented trace $\iT$.

  \textbf{Event Set}.
  Let $\operatorname{base}(\tau) \triangleq \operatorname{max} (\{\num(e) \mid e \in G.E_\tau\})$.
  For each $1 \leqslant i \leqslant |\iT|$, if $\iT(i) = (\tau, l, s)$, we define $e_i \triangleq (\tau, \operatorname{base}(\tau) + i, l)$ and include it in $G'.E$.
  Besides, $G'.E$ includes all events in $G.E$.

  For a given serial number $s \in \mathbb{N}$ such that $\iT(i) = (\alpha, s)$ for some index $i$, we write $\origin(s)$ for the event in $G'.E$ obtained by the following procedures.

  \begin{enumerate}
    \item If there is an index $1 \leqslant i \leqslant |\iT|$ such that $\iT(i) = (\_, l, s)$, then $\origin(s) = e_i$.
    \item Otherwise, for each $\tau \in \threadset$,
    there is the enumeration of $G.E_\tau \setminus G.V$,
    $e_{i_1} e_{i_2} \ldots e_{i_n}$, which correspond to $B(\tau) = l_1l_2\ldots l_n$.
    Since \iDSM is a $\gamma$-instrumentation of \DSM, we have $\instrumented{B}(\tau)$ = $(l_1, s_1)(l_2, s_2) \ldots (l_n, s_n)$ for some $s_1, s_2, \ldots, s_n \in \mathbb{N}$.
    If there is an index $1 \leqslant j \leqslant n$ such that $s_{j} = s$, we have $\origin(s) = e_{i_j}$.
    \item Otherwise, if there are $\eta \in \pnodeset$ and $x \in \variables$ such that $\instrumented{C}(\eta)(x) = (v, s)$, then we have $\origin(s) = G.\zeta(x)$.
    \item Otherwise, there must exist $x \in \variables$ such that $\instrumented{m}(x) = (v, s)$\footnote{Otherwise, $(\alpha, s)$ happens out-of-thin-air, which $\iDSM$ forbids.}
    , and we have $\origin(s) = G.\mu(x)$.
  \end{enumerate}

  \textbf{Visible Events}: $G'.V$ subsumes $G.V$.
    Other events are added to $G'.V$ as follows.
    For each $1 \leqslant i \leqslant |\iT|$, if $\iT(i) = (\_, l, \_)$ and $\type(l) \in \{\readE, \RMW, \RexE, \fenceE\}$, $e_i$ is added to $G'.V$.
    If $\iT(i) = (\alpha, s)$ instead, we add $\origin(s)$ to $G'.V$.

    \textbf{Reads-from}:
    Firstly, $G'.\rf$ subsumes $G.\rf$.
    For each $1 \leqslant i \leqslant |\iT|$, if $\iT(i) = (\tau, l, \_)$, $\type(l) \in \{\readE, \RMW, \RexE\}$ and $\location(l) = x$,
    we add additional event pairs for $e_i$ as follows.
    From the condition (2) of~\Cref{def:dsm-odsm-simulation-relation}, suppose $e_{i_1} e_{i_2} \ldots e_{i_n}$ is the enumeration of $G.E_\tau \setminus G.V$ corresponding to $B(\tau) = l_1l_2\ldots l_n$.
    Since $\instrumented{B}$ is a $\gamma$-instrumentation of $B$, we have $\instrumented{B}(\tau)$ = $(l_1, s_1)(l_2, s_2) \ldots (l_n, s_n)$ for some $s_1, s_2, \ldots, s_n \in \mathbb{N}$.
    \begin{itemize}
      \item Start by finding the last index $1 \leqslant j < i$ such that $\iT(j) = (\tau, l', \_), \type(l') = \writeE, \location(l') = x$, and there is no $j < k < i$ such that $\inum(\iT(j)) = \inum(\iT(k))$.
      If such index $j$ exists, we add $(e_j, e_i)$ to $G'.\rf$.
      If not, find the last index $1 \leqslant j \leqslant n$ such that $\type(l_j) = \writeE, \location(l_j) = x$,
      and there is no $1 \leqslant k \leqslant |\iT|$ such that $s_j = \inum(\iT(k))$.
      If such index $j$ exists, we add $(e_{i_j}, e_i)$ to $G'.\rf$.
      \item Otherwise, find the last index $1 \leqslant j < i$ such that $\iT(j) = (\_, l', \_), \type(l') = \RMW, \location(l') = x$, or $\iT(j) = (\alpha, s)$ where $\alpha = (\_, \propW(x, \_))$.
      In the former case, add $(e_j, e_i)$ to $G'.\rf$.
      In the latter case, we add $(\origin(s), e_i)$ to $G'.\rf$.
      \item At last, if all procedures above fail, we resort to adding $(G.\zeta(x), e_i)$ to $G'.\rf$.
    \end{itemize}
    It is straightforward to verify that $G'.\rf$ is indeed a reads-from relation on $G'.E$ that satisfies the requirements in~\Cref{def:reads-from}.

  \textbf{Total Store Order:}
  We now construct the strict order $\tpo'$ for $G'$.
  For any $e_1, e_2 \in G.V$ we have $(e_1, e_2) \in \tpo'$ if $(e_1, e_2) \in \tpo$.
  That is, $\tpo'$ is consistent with $\tpo$ on $G.V$.
  For any $e \in G'.V \setminus G.V$, we define $\tp(e)$ as follows.
  \begin{itemize}
    \item If $\type(e) \in \{\RMW, \readE, \RexE, \fenceE\}$, by the definition of execution graphs in~\Cref{def:execution-graph}, $e \not\in G.E$. Therefore, there must be an index $1 \leqslant i \leqslant |\iT|$ such that $e = e_i$. Let $\tp(e) = i$.
    \item Otherwise, $\type(e) \in \{\writeE, \flushE \}$. Since $e \not\in G.V$ and $e \in G'.V$, from the construction of $G'.V$ above we know there must be an index $1 \leqslant i \leqslant |\iT|$ such that $\iT(i) = (\alpha, s)$ where $\alpha = (\_, \propW(\_, \_))$ or $(\_, \propFL(\_))$, and $e = \origin(s)$. Let $\tp(e) = i$.
  \end{itemize}
  Then for any $e_1, e_2 \in G'.V \setminus G.V$, we have $(e_1, e_2) \in \tpo'$ if $\tp(e_1) < \tp(e_2)$.
  Besides, we also have $(e_1, e_2) \in \tpo'$, if $e_1 \in G.V$ and $e_2 \in G'.V \setminus G.V$.

  At last, we extend $\tpo'$ to be total on $G'.E$.
  In particular, for those events $e \in G'.E \setminus G'.V$, we have $(e', e) \in \tpo'$ for all $e' \in G'.V$.
  The invisible stores and flushes in $G'.E \setminus G'.V$ are totally ordered w.r.t. $G'.\po$.

  \textbf{Modification Order}:
  We take $G'.\mo$ to be $\displaystyle\bigcup_{x \in \variables} [\writeE_x \cup \RMW_x]; \tpo'; [\writeE_x \cup \RMW_x]$.
  Clearly, since $\tpo'$ is total on $\writeE_x \cup \RMW_x$ for any $x \in \variables$ (see the proof for~\link{ddsm-total} below), $G'.\mo$ is indeed a modification order on $G'.E$ per~\Cref{def:modification-order}.

  \textbf{Persisted Events}:
  $G'.P$ subsumes $G.P$.
  Other events are added to $G'.P$ as follows.
  For each $1 \leqslant i \leqslant |\iT|$, if $\iT(i) = (\alpha, \_)$, and $\alpha = \persist(x, \_)$ or $\alpha = (\_, \propFL(x, \_))$, then
  \begin{itemize}
    \item For each $1 \leqslant j < i$, if $\iT(j) = (\tau, l, \_)$ and $\location(l) = x, \type(l) \in \{\readE, \RexE, \RMW\}$, we add $e_j$ to $G'.P$.
    \item For each $1 \leqslant j < i$, if $\iT(j) = (\alpha, s)$ and $\alpha = (\_, \propW(x, \_))$, we add $\origin(s)$ to $G'.P$.
    \item For each $e \in G.V_x \cap (\writeE \cup \readE \cup \RMW \cup \RexE)$, we add $e$ to $G'.P$.
  \end{itemize}

  We now need to prove that our construction is valid.
  Firstly, it is straightforward to verify from the operational semantics that $G'$ is a valid execution graph, satisfying all requirements in~\Cref{def:execution-graph}.
  Here we prove that $G'$ is \DDSM-consistent w.r.t. $\tpo'$, i.e. all the axioms in~\Cref{fig:ddsm-axioms} hold.
  \begin{enumerate}
    \item \link{ddsm-total}: $\tpo'$ is total on $G.V \setminus \readE$ since $\tpo$ is total on $G.V \setminus \readE$.
    The function $\tp$ is defined for any event in $G'.V \setminus G.V$, and so $\tpo'$ is total on $G'.V \setminus G.V$. $\tpo'$ is total on $G'.E \setminus G'.V$ by construction. Besides, $(e_1, e_2) \in \tpo'$ whenever $e_1 \in G.V$, $e_2 \in G'.V \setminus G.V$ or $e_1 \in G'.V$, $e_2 \in G'.E \setminus G'.V$. Therefore, $\tpo$ is total on $G'.E \setminus \readE$.
    \item \link{ddsm-mo}: $G'.\mo \subseteq \tpo'$ follows directly from the construction.
    \item \link{ddsm-rf}: For any $(w, r) \in G'.\rf$, if $(w, r) \in G.\rf$, then since $G$ is \DDSM-consistent w.r.t. $\tpo$, we have $(w, r) \in \tpo \cup G.\po$.
    \begin{itemize}
      \item If $(w, r) \in G.\po$, then $(w, r) \in G'.\po$ as well.
      \item Otherwise, suppose $(w, r) \in \tpo$, since $r \in G.V$, from \link{ddsm-visible}, we have $w \in G.V \subseteq G'.V$. It follows from the construction that $(w, r) \in \tpo'$
    \end{itemize}
    Now we consider the case where $(w, r) \in G'.\rf \setminus G.\rf$. In that case, $r \in G'.V \setminus G.V$ and $(w, r)$ is added to $G'.\rf$ with the aforementioned procedures.
    We only need to consider the case where $(w, r) \not\in G'.\po$.
    It can be easily verified from the operational semantics that if $w \in G'.V \setminus G.V$, we have $\tp(w) < \tp(r)$ and $(w, r) \in \tpo'$.
    Otherwise, $w \in G.V$ and $(w, r) \in \tpo'$ by construction.
    Therefore, \link{ddsm-rf} holds.
    \item \link{ddsm-po}: Suppose $(e_1, e_2) \in G'.\po$,
      \begin{itemize}
        \item If $e_1, e_2 \in G.V$, then $(e_1, e_2) \in G.\po$. From \link{ddsm-po} we have $(e_1, e_2) \in \tpo \subseteq \tpo'$.
        \item If $e_1 \in G.V$ and $e_2 \in G'.V \setminus G.V$, then we have $(e_1, e_2) \in \tpo'$ by construction.
        Similarly, if $e_1 \in G'.V$ and $e_2 \in G'.E \setminus G'.V$, we have $(e_1, e_2) \in \tpo'$.
        \item If $e_1, e_2 \in G'.E \setminus G'.V$, since $(e_1, e_2) \in G'.\po$, we have $(e_1, e_2) \in \tpo'$.
        \item If $e_1, e_2 \in G'.V \setminus G.V$, by the operational semantics, it is clear that $\tp(e_1) < \tp(e_2)$, unless $e_1 \in \writeE \cup \flushE$ and $e_2 \in \readE$. It entails that $(e_1, e_2) \in \tpo'$ if $(e_1, e_2) \in G'.\po \setminus ((\writeE \cup \flushE) \times \readE)$.
      \end{itemize}
      Therefore, we have \link{ddsm-po} holds.
  \item \link{ddsm-fr}: Suppose $(r, w) \in G'.\fr(\tpo')$, then there is $w' \in \writeE \cup \RMW$ such that $(w', r) \in G'.\rf$, $(w', w) \in \tpo'$ and $\location(w') = \location(r) = \location(w) = x$.

  If $r \in G.V$, then the construction of $G'.\rf$ entails that $(w', r) \in G.\rf$. In that case, if $w \in G'.E \setminus G.V$, $(r, w) \in \tpo'$ follows directly from the construction. Suppose $w \in G.V$ instead, then $(w', w) \in \tpo$ follows from the construction of $\tpo'$. Therefore, we have $(r, w) \in G.\fr(\tpo)$.
  Since $G$ is \DDSM-consistent w.r.t. $\tpo$, we have $(r, w) \in \tpo \subseteq \tpo'$.

  Now consider the case where $r \not\in G.V$. We have $r \in G'.V \setminus G.V$, since by definition read event is always added to $V$. $(w', r)$ is then added to $G'.\rf$ using the procedures above.
  \begin{itemize}
    \item If $w \in G.V$, then since $(w', w) \in \tpo'$, we know $w' \in G.V$ and $(w', w) \in \tpo$. In particular, this entails that $G.\zeta(x) \neq w'$, because $(w', w) \in G.\mo$.
    In that case, from the construction of $\rf$ above, we know there is an index $j$ such that $\iT(j) = (\alpha, s), \alpha = (\_, \propW(x, \_))$ and $w' = \origin(s)$.
    However, this contradicts with the definition of $\origin(s)$ since $w' \in G.V$ and $G.\zeta(x) \neq w'$ ($w'$ can't be $G.\mu(x)$ either because in that case there can't be a corresponding \propW transition in \iT according to the operational semantics.).
    \item If $w \in G'.E \setminus G.V$, $(r, w) \in \tpo'$ follows directly from the construction of $\tpo'$.
    \item Otherwise, we have $w \in G'.V \setminus G.V$. The construction of $G'.V$ entails that there is an index $i$ such that $\iT(i) = (\alpha, s), \alpha = (\_, \propW(x, \_))$ and $w = \origin(s)$.
    Suppose $r = e_j$, we have $j < i$, because otherwise it contradicts with the construction of $G'.\rf$ and the fact that $(w', r) \in G'.\rf$.
    In other words, $tp(r) < tp(w)$, and we have $(r, w) \in \tpo'$.
  \end{itemize}

  \item \link{ddsm-coherence}:
  Suppose $(r, w) \in G'.\fr(\tpo')$, then there is $w' \in \writeE \cup \RMW$ such that $(w', r) \in G'.\rf$, $(w', w) \in \tpo'$ and $\location(w') = \location(r) = \location(w) = x$.

  If $r \in G.V$, then similarly to the proof above, we have $(w', r) \in G.\rf$ and $w' \in G.V$. If $w \in G.V$, we have $(r, w) \in G.\fr(\tpo)$ and $(w, r) \not\in G.\po$ therefore $(w, r) \not\in G'.\po$. Otherwise, if $w \in G'.E \setminus G.V$, then $(w, r) \not\in G'.\po$ follows directly from the construction of the event sets.

  Now we consider the case where $r \in G'.V \setminus G.V$.
  If $w \in G.V$, then we have $w' \in G.V$ and $w' \neq G.\zeta(x)$, which contradicts with the definition of $\origin$.
  If $w \in G'.V \setminus G.V$, suppose $r = e_j$, then $j < \tp(w)$.
  Suppose $(w, r) \in G'.\po$, then from the definition of $G'.\rf$, it must be the case that $\tid(w') = \tid(w)$ and $(w, w') \in G'.\po$. However, since the store buffer is FIFO, we have $\tp(w') > \tp(w)$ which contradicts with the fact that $(w', w) \in \tpo'$.
  Therefore, $(w, r) \not\in G'.\po$

  \item \link{ddsm-visible}: Suppose $(e_1, e_2) \in \tpo'$ and $e_2 \in G'.V$. We have $e_1 \in G'.V$ followed directly from the construction of $\tpo'$.

  \item \link{ddsm-persist-tpo}: Suppose $(e_1, e_2) \in \tpo'$ where $e_1, e_2 \in G'.E_x \cap (\writeE \cup \RMW \cup \readE \cup \RexE)$ and $e_2 \in G'.P$.
  \begin{itemize}
    \item If $e_2 \in G.P_x$, we have $(e_1, e_2) \in \tpo$ and $e_1 \in G.E_x \cap (\writeE \cup \RMW \cup \readE \cup \RexE)$, thus $e_1 \in G.P_x \subseteq G'.P_x$.
    \item If $e_2 \in G.V_x \setminus G.P_x$, by construction of $G'.P$, there is a \persist or \propFL transition in $\iT$.
    In that case, since \link{ddsm-visible} holds, $e_1 \in G.V_x$ and we have $e_1 \in G'.P$ by construction.
    \item If $e_2 \in G'.P_x \setminus G.V_x$, we have that there is $1 \leqslant j < i \leqslant |\iT|$, such that
    $\iT(i) = (\alpha, \_)$, and $\alpha = \persist(x, \_)$ or $\alpha = (\_, \propFL(x, \_))$,
    $\iT(j) = (\tau, l, \_)$ and $\type(l) \in \{\readE, \RexE, \RMW\}$ or
    $\iT(j) = (\alpha, s)$ and $\alpha = (\_, \propW(x, \_))$.
    From the definition of $\tpo'$, we have either $e_1 \in G.V$ or $\tp(e_1) = k$ where $1 \leqslant k < j$.
    In either case, we have $e_1 \in G'.P$.
  \end{itemize}

  \item \link{ddsm-persist-flush}: Suppose $(e_1, e_2) \in \tpo'$ where $e_1 \in G'.E_x \cap (\writeE \cup \RMW \cup \readE \cup \RexE)$ and $e_2 \in G.V \cap \flushE_x$.
  \begin{itemize}
    \item If $e_2 \in G.V_x$, we have $e_1 \in G.V_x$ followed from \link{ddsm-visible}. Therefore, $e_1 \in G.P \subseteq G'.P$.
    \item If $e_2 \in G'.V_x \setminus G.V_x$, from the definition of $G'.V$, we have that there is $1 \leqslant i \leqslant |\iT|$, such that
    $\iT(i) = (\alpha, s)$, $\alpha = (\_, \propFL(x, \_))$ and $e_2 = \origin(s)$.
    In particular, $\tp(e_2) = i$.
    From the definition of $\tpo'$, we have either $e_1 \in G.V$ or $\tp(e_1) = k$ where $1 \leqslant k < i$.
    In either case, we have $e_1 \in G'.P$.
  \end{itemize}

  \end{enumerate}

  The next step is to prove that $(B', C', m') \sim (G', \tpo')$, in particular the condition (2)-(4) in~\Cref{def:dsm-odsm-simulation-relation}.

  \begin{itemize}
    \item Condition (2):
    For any $\tau \in \threadset$, suppose $B'(\tau) = l_1l_2\ldots l_n$, then $\instrumented{B'} (\tau) = (l_1, s_1)(l_2, s_2)\ldots (l_n, s_n)$ for some $s_1, s_2, \ldots, s_n \in \mathbb{N}$.
    It follows from the operational semantics that there is no $1 \leqslant i \leqslant |\iT|$ and $1 \leqslant j \leqslant n$ such that $\iT(i) = (\alpha, s_j)$.

    For each $l_i$ in $B'(\tau)$, we find a corresponding event $e_{k_i}$ in $G'.E$ as follows.
    If $l_i \in B(\tau)$, then since $(B, C, m) \sim (G, \tpo)$, there is an event $e_{k_i} \in G.E_\tau \setminus G.V$ such that $l_i = \lab(e_{k_i})$.
    Since $G.E \subseteq G'.E$, $e_{k_i}$ is also an event of $G'$.
    Otherwise, $l_i$ is added to the store buffer during the execution.
    It follows from the operational semantics that there must be an index $k_i$ such that $\iT(k_i) = (\tau, l_i, s)$, and the corresponding event in $G'.E$ is $e_{k_i}$.
    In either case, we know that $e_{k_i} \in G'.E \setminus G'.V$ from the construction of the set $G'.V$.

    To show that $e_{k_1} e_{k_2} \ldots e_{k_n}$ is an enumeration of $G'.E_\tau \setminus G'.V$, we note that if $e \in G'.E_\tau \setminus G'.V$, then from the construction, either $e \in G.E_\tau \setminus G.V$ or there is $1 \leqslant i \leqslant |\iT|$ such that $\iT(i) = (\tau, \lab(e), s)$.
    In either case, there is no corresponding $\propW$ transitions in $\iT$.
    From the operational semantics, $\lab(e)$ must be in the store buffer $B'(\tid(e))$.
    It follows that $e_{k_1} e_{k_2} \ldots e_{k_n}$ is an enumeration of $G'.E_\tau \setminus G'.V$.
    Besides, for any $1 \leqslant i, j \leqslant n$, if $(e_{k_i}, e_{k_j}) \in G'.\po$, we have $\num(e_{k_i}) < \num(e_{k_j})$.
    From the definition of $e_i$, it follows that $i < j$.
    Therefore, condition (2) holds.

    \item Condition (3):
    For any $x \in \variables$, suppose $G'.\zeta(x) \neq G.\zeta(x)$, therefore $G'.\zeta(x) \in G'.V \setminus G.V$.
    It follows from the construction there is an index $i$ such that $1 \leqslant i \leqslant |\iT|$, and either $e_i = G'.\zeta(x)$, or $\iT(i) = (\alpha, s)$, $\alpha = (\tau, \propW(x, v))$ and $G'.\zeta(x) = \origin(s)$.
    Besides, for any $i < j \leqslant |\iT|$, $\iT(j)$ is not a \propW or a \RMW for x.
    For each $\eta \in \pnodeset$
    \begin{itemize}
      \item If $\eta \neq \node(\tau)$, then from the operational model, $C'(\eta)(x) = \bot$ if and only if for any index $j$ where $i < j \leqslant |\iT|$, $\iT(j) = (\tau', \readE(x, v), \_)$ with $\eta = \node(\tau')$ and there is no $j < k \leqslant |\iT|$ such that $\iT(k) = (\alpha, s)$ and $\alpha = (\_, \persist(x, v))$, $e_j$ corresponds to a~\link{DSM-LRead} transition.
      In that case, if a read $r$ reads from a store buffer (i.e. it is a~\link{DSM-LRead} transition), then $(G'.\zeta(x), r) \not\in G'.\rf$ (since they belong to different threads) and $r \not\in \operatorname{fill}(x)$.
      Otherwise, we have $(G'.\zeta(x), r) \in G'.\rf$ since it is the last visible write.
      From the construction of $G'.P$ and our assumption above, we have $r \in G'.P$.
      Therefore, $\eta \not\in G'.\theta(x)$.

      If the condition above does not hold, we have $C'(\eta)(x) = v = \valw(G'.\zeta(x))$ followed from the operational semantics.
      In this case, there is some remote read $e_j$ with no \persist transition after it, thus $e_j \not\in G'.P$ by construction, and $\eta \in G'.\theta(x)$.
      Therefore, we have the simulation relation holds in this case.
      \item Otherwise, $\eta \neq \node(\tau)$.
      From the operational model, $C'(\eta)(x) = \bot$ if and only if there is an index $j$ such that $i < j \leqslant |\iT|$, $\iT(j) = (\alpha, s)$ with $\alpha = (\_, \persist(x, v))$,
      and for any index $k$ where $j < k \leqslant |\iT|$, $\iT(k) = (\tau', \readE(x, v), \_)$ with $\eta = \node(\tau')$, $e_k$ corresponds to a~\link{DSM-LRead} transition.
      In that case $e_k$ can't read from $G'.\zeta(x)$ since it already persists.
      Similarly, we can prove that $\eta \not\in G'.\theta(x)$ since $G'.\zeta(x) \in G.P$ and for any read $r$ with $(G'.\zeta(x), r) \in G'.\rf$, $r \in G'.P$.

      If the condition does not hold,
      we have $C'(\eta)(x) = v = \valw(G'.\zeta(x))$ followed from the operational semantics.
      Either there is no \persist transition after $i$, so that $G'.\zeta(x) \not\in G'.P$, or there is some remote read $e_j$ with no \persist transition after it, and
      we have $e_j \not\in G'.P$ by construction.
      It follows that $\eta \in G'.\theta(x)$.
      Therefore, we proved that the simulation relation holds in this case.

    \end{itemize}
    The case that $G'.\zeta(x) = G.\zeta(x) \in G.V$ can be proven similarly.
    \item Condition (4):
    Since $(B, C, m) \sim (G, \tpo)$, we have for any $x \in \variables$, $m(x) = \valw(G.\mu(x))$. Suppose $i$ is the last index such that $1 \leqslant i \leqslant |\iT|$, $\iT(i) = (\alpha, s)$ and $\alpha = (\_, \persist(x, v))$. If $i$ does not exist, $m'(x) = m(x)$ and $G'.P = G.P$, therefore $m'(x) = \valw(G'.\mu(x))$.
    Otherwise, $m'(x) = v$ and $e = \origin(s) \in G'.P$.
    From the construction of $G'.P$, for all $(e', e) \in \tpo'$, $e' \in G'.P$ as well, thus $e = G'.\mu(x)$ and $\valw(e) = v$.
    It follows that $m'(x) = \valw(G'.\mu(x))$.
  \end{itemize}
  At last, we need to prove that $(G, \tpo) \observe[\ODSM]{t} (G', \tpo')$.
  We note that $t \in \traces (G', G.E)$ follows directly from construction of $G'.E$, and since $G'$ is \DDSM-consistent w.r.t. $\tpo'$, we can apply~\Cref{lem:execution-graph-odsm-trace} and get
  \[
  (G'|_{G.E}, \tpo'|_{G.E}) \observe[\ODSM]{t} (G', \tpo')
  \]
  We also have $(G, \tpo) \xrightarrow{\varepsilon} (G'|_{G.E}, \tpo'|_{G.E})$ since from the construction $G.E = G'|_{G.E}.E, G.\rf = G'|_{G.E}.\rf, G.V \subseteq G'|_{G.E}.V, G.P \subseteq G'|_{G.E}.P$.
  Therefore, $(G, \tpo) \observe[\ODSM]{t} (G', \tpo')$.
\end{proof}

\begin{theorem}
  $\DSM \preccurlyeq \ODSM$.
  \label{thm:dsm-refines-odsm}
\end{theorem}
\begin{proof}
  This theorem follows directly from~\Cref{lem:odsm-failure-nonempty,lem:dsm-odsm-trace-simulation,lem:dsm-odsm-failure-simulation,lem:refinement-criterion}.
\end{proof}

\begin{lemma}
  If $(B, C, m) \sim (G, \tpo)$ and $(G, \tpo) \observe[\ODSM]{t} (G', \tpo')$, then there exist $B', C', m'$ such that $(B, C, m) \observe[\DSM]{t} (B', C', m')$ and $(B', C', m') \sim (G', \tpo')$.
  \label{lem:odsm-dsm-trace-simulation}
\end{lemma}
\begin{proof}
  Suppose $(\instrumented{B}, \instrumented{C}, \instrumented{m}, S)$ is an \iDSM state corresponding to $(B, C, m)$.
  From~\Cref{thm:instrumentation-trace-correspondence}, we can prove by constructing an instrumented trace $\iT$ such that $(\instrumented{B}, \instrumented{C}, \instrumented{m}, S) \xrightarrow{\iT}_{\iDSM} (\instrumented{B}', \instrumented{C}', \instrumented{m}', S')$, and showing (1) $(B', C', m') \sim (G', \tpo')$ where $(B', C', m')$ is the corresponding \DSM state and (2) $\obs(\gamma(\iT)) = t$.

  Let $\mathcal{S}$ be an injective function from $G'.E$ to $\mathbb{N}$. We use this function to assign serial number of transition labels.
  For each event $e \in G'.E$, we define three possible transition labels of $e$ as follows:
  \begin{itemize}
    \item when $e$ is issued by a thread: $i(e) = (\tid(e), \lab(e), \mathcal{S}(e))$.
    \item when $e$ is propagated from the store buffer to the cache (only defined for $\writeE \cup \flushE)$: $c(e) = \begin{cases}
      ((\tid(e), \propW(\location(e), \valw(e))), \mathcal{S}(e)) & \type(e) = \writeE \\
      ((\tid(e), \propFL(\location(e))), \mathcal{S}(e)) & \type(e) = \flushE
    \end{cases}$
    \item when $e$ persists to the main memory (only defined for $\writeE \cup \RMW$): $p(e) = (\persist(x, v), \mathcal{S}(e))$
  \end{itemize}
  The next step is to construct the set of transition labels in $\iT$. Let:
  \begin{itemize}
    \item $E_i = G'.E \setminus G.E$
    \item $E_c = (G'.V \setminus G.V) \cap (\writeE \cup \flushE)$
    \item $E_{p,1} = (G'.P \setminus G.P) \cap (\writeE \cup \RMW)$
    \item $E_{p,2} = \{e \in G'.E \mid \exists r. (e, r) \in G'.\rf \land r \in (G'.P \setminus G.E) \cap (\readE \cup \RexE) \}$
    \item $E_p = E_{p, 1} \cup E_{p, 2}$
  \end{itemize}
  And the label set is defined as
  \[
  L = \{i(e) \mid e \in E_i\} \cup \{c(e) \mid e \in E_c\} \cup \{p(e) \mid e \in E_p\}
  \]
  Note that in \iDSM a store might have multiple corresponding \persist transitions, but we only need the last one, and thus we only have one such label in $L$.

  The trace $\iT$ is an enumeration of $L$. Let $R$ be the union of the following relations:
  \begin{itemize}
    \item $R_1 = \{(i(e), c(e)) \mid e \in E_c\}$
    \item $R_2 = \{(c(e), p(e)) \mid e \in E_p\}$
    \item $R_3 = \{(i(e_1), i(e_2)) \mid (e_1, e_2) \in [E_i]; G'.\po; [E_i]\}$
    \item $R_4 = \{(c(e_1), c(e_2)) \mid (e_1, e_2) \in [E_c]; \tpo'; [E_c]\}$
    \item $R_5 = \{(i(e_1), c(e_2)) \mid (e_1, e_2) \in [\RMW \cup \RexE \cup \fenceE]; \tpo'; [E_c]\}$
    \item $R_6 = \{(c(e_1), i(e_2)) \mid (e_1, e_2) \in [E_c]; \tpo'; [\RMW \cup \RexE \cup \fenceE]\}$
    \item $R_7 = \{(c(e_1), i(e_2)) \mid (e_1, e_2) \in [E_c]; G'.\rf \setminus G'.\po\}$
    \item $R_8 = \{(i(e_1), i(e_2)) \mid (e_1, e_2) \in [\RMW]; G'.\rf \setminus G'.\po\}$
    \item $R_9 = \{(i(e_1), c(e_2)) \mid (e_1, e_2) \in  G'.\fr(\tpo'); [E_c]\}$
    \item $R_{10} = \{(i(e_1), i(e_2)) \mid (e_1, e_2) \in  G'.\fr(\tpo'); [\RMW]\}$
    \item $R_{11} = \{(p(e_1), c(e_2)) \mid \exists x \in \variables. (e_1, e_2) \in  [E_{p_x}]; \tpo'; [\flushE_x] \}$
    \item $R_{12} = \{(p(e_1), p(e_2)) \mid (e_1, e_2) \in [E_p]; \tpo'; [E_p]\}$
  \end{itemize}
  And $\iT$ is any enumeration of $L$ w.r.t. $R$.

  To show that $\iT$ is indeed an enumeration, we have to prove that $R$ is acyclic.
  Notice that $R_3$ is acyclic since $\po$ is acyclic.
  Without loss of generality, we can assume any $R_3$ edge within a $R$-cycle follows a non-$R_3$ edge since $R_3$ is transitive.
  Therefore, the preceding edge must be $R_6, R_7, R_8$ or $R_{10}$, and the $R_3$ edge thus starts from an event $e \in \readE \cup \RexE \cup \fenceE \cup \RMW$.
  As a result, any $R$-cycle entails a $G'.\ppo \cup G.\rfe \cup \tpo' \cup G'.\fr(\tpo')$ cycle, which contradicts with~\Cref{lemma:ddsm-acyclic-rfe-ppo}.
  $R$ is thus acyclic.

  It is straightforward to use induction on $\iT$ to prove that it is a valid $\iDSM$ trace, and
  $(\instrumented{B}, \instrumented{C}, \instrumented{m}, S) \xrightarrow{\iT}_{\iDSM} (\instrumented{B}', \instrumented{C}', \instrumented{m}', S')$
  for some $\instrumented{B}', \instrumented{C}', \instrumented{m}'$ and $S'$.
  In particular, we assume a prefix of $\iT$, $\iT'$ is valid, and it is shown that it can be extended with a label following $R$.
  For any trace $\iT'$, the intermediate memory state can be constructed from the trace as follows:
  \begin{itemize}
    \item instrumented store buffers $\instrumented{B}'$: for each $\tau \in \threadset$, and $e \in G'.E \cap (\writeE_x \cup \flushE_x)$,
    \begin{itemize}
      \item If $i(e) \in \iT'$ and $c(e) \not\in \iT'$, we add an entry $(\lab(e), \inum(i(e)))$ to $\instrumented{B}'(\tau)$.
      \item If $e \in G.E \setminus G.V$ and $c(e) \not\in \iT'$, from the simulation relation, there is a corresponding entry in $\instrumented{B}$, we add this entry to $\instrumented{B}'(\tau)$.
    \end{itemize}
    For two such events $e_1$ and $e_2$, the entry of $e_1$ (if any) precedes that of $e_2$ iff $(e_1, e_2) \in G'.\po$.
    \item instrumented caches $\instrumented{C}'$:
    For each $\eta \in \pnodeset$ and $x \in \variables$, let $e \in \writeE \cup \RMW$ be the event such that
    $w(e)$ is the last label in $\iT'$ of the form $((\tau, \propW(x, v)), \_)$ or $(\tau, \RMW(x, \_, v), \_)$, where $w(e) = c(e)$ if $\type(e) = \writeE$ and $w(e) = i(e)$ if $\type(e) = \RMW$.
    If there is no such label, let $e$ be $G.\zeta(x)$.
    Let $f(x) = \{e\} \cup \{r \mid (e, r) \in G'.\rf \land (r \in G.E \lor i(r) \in \iT') \}$.
    We construct a set of nodes $\theta(x)$ as follows.
    For each $e' \in f(x)$, if $e' \not\in G.P$ and $i(e')$ precedes $p(e)$ (if any) in $\iT'$, we add $\owner(e')$ to $\theta(x)$.
    Then $\instrumented{C}'(\eta)(x) = \bot$ if $\eta \not\in \theta(x)$, otherwise $\instrumented{C}'(\eta)(x) = (\valw(e), \mathcal{S}(e))$.
    \item instrumented main memory $\instrumented{m}'$:  for each $x \in \variables$, let $e \in E_p \cap E_x$ where $p(e)$ is the last label in $\iT'$ of the form $(\persist(x, \_), \_)$.
    If there is no such label, let $e$ be $G.\mu(x)$.
    Then $\instrumented{m}' = \lambda x. \valw(e)$.
    \item $S'$ is the set of all serial numbers of the instrumented labels in $\iT'$.
  \end{itemize}
  The simulation $(B', C', m') \sim (G', \tpo')$ then follows directly from the memory state above.
\end{proof}

\begin{theorem}
  $\ODSM \preccurlyeq \DSM$.
  \label{thm:odsm-refines-dsm}
\end{theorem}
\begin{proof}
  This theorem follows directly from~\Cref{lem:dsm-failure-nonempty,lem:odsm-dsm-trace-simulation,lem:dsm-odsm-failure-simulation,lem:refinement-criterion}.
\end{proof}

Finally, we conclude that \DDSM and \DSM is equivalent.

\begin{corollary}
  The operational model \DSM and the declarative model \DDSM are equivalent.
\end{corollary}
\begin{proof}
  By~\Cref{thm:odsm-refines-dsm,thm:dsm-refines-odsm,corollary:odsm-ddsm-equivalence}.
\end{proof}

\section{\texorpdfstring
  {Proofs for~\Cref{sec:variants}}
  {Proofs for Section 6}
 }

\label{appendix:proof-variants}

\subsection{CXL0}

\Cref{thm:cxl0-refines-dsm} follows from the theorem below.

\begin{theorem}
  \CXL $\preccurlyeq$ \DSM
\end{theorem}
\begin{proof}
  We use~\Cref{corollary:forward-simulation} to establish refinement.
  Since \CXL and \DSM memory state sets are the same, we simply choose the equivalence relation on the memory state set (i.e. $\DSM.Q$ or $\CXL.Q$) as the simulation relation $\sim$.

  Condition (1) and (3) clearly hold as \CXL and \DSM have the same initial state and the same failure transitions.

  For Condition (2), suppose $q \xrightarrow{l}_{\CXL} q'$, from~\Cref{thm:instrumentation-trace-correspondence}, we have $q'' \xrightarrow{l}_{\instrumented{\CXL}} q'''$ where $q = \gamma(q'')$ and $q' = \gamma(q''')$.
  If $l$ does not correspond to a \link{iDSM-MReadNT} transition, we have $q'' \xrightarrow{l}_{\iDSM} q'''$ as well.
  Otherwise, suppose $l = (\_, \readE(x, v), s)$ and it reads from a write with serial number $s'$ (i.e. the $s'$ in the premise of \link{iDSM-MReadNT}), we have $q'' \xrightarrow{l}_{\iDSM} \xrightarrow{\persist(x, v), s'}_{\iDSM} q'$, since after the first transition, the memory state is the same except for the cache $C$.
  The additional silent transition \persist after it always writes back the cache under \DSM.

  Therefore,  we have $\CXL \preccurlyeq \DSM$.
\end{proof}

\section{Addtional Alternative Models}

\label{appendix:more-variants}

\subsection{Strict Persistency}

\label{sec:appendix-proofs-sp}

\begin{figure*}[t]
	\raggedright\textbf{Memory Transitions:} \quad $(\sbuffer \times \memory) \xrightarrow{\plabel}(\sbuffer \times \memory)$
	\begin{mathpar}
		\inferrule{
		v = \operatorname{get}(B(\tau), m, x)
		}{
			(B, m) \xrightarrow{\tau,\, \readE(x, v)} (B, m)
		} \ (\target{SP-Read}{\textsc{Read}})
		\and
		\inferrule{
			B' = B[\tau \mapsto B(\tau) \cdot l] \\\\
			\type(l) \in \{ \writeE, \flushE \}
		}{
			(B, m) \xrightarrow{\tau,\, l} (B', m)
		} \ (\target{SP-WFlush}{\textsc{Write/Flush}})
		\and
		\inferrule{
			\operatorname{get}(\varepsilon, m, x) = v_1 \\\\
			B(\tau) = \varepsilon \quad m' = m[x \mapsto v_2]
		}{
			(B, m) \xrightarrow{\tau,\, \RMW(x, v_1, v_2)} (B, m')
		} \ (\target{SP-RMW}{\textsc{RMW}})
		\and
		\inferrule{
			\operatorname{get}(\varepsilon, m, x) = v \\\\ B(\tau) = \varepsilon
		}{
			(B, m) \xrightarrow{\tau,\, \RexE(x, v)} (B, m)
		} \ (\target{SP-RMWFail}{\textsc{RMW-Fail}})
		\and
		\inferrule{
			B(\tau) = \varepsilon
		}{
			(B, m) \xrightarrow{\tau,\, \fenceE} (B, m)
		} \ (\target{SP-Fence}{\textsc{Fence}})
	\end{mathpar}
	\splitline
	\begin{mathpar}
		\inferrule{
			B(\tau) = \writeE(x, v) \cdot b \\\\ B' = B[\tau \mapsto b] \quad m' = m[x \mapsto v]
		}{
			(B, m) \xrightarrow{\varepsilon} (B', m')
		} \ (\target{SP-PropW}{\textsc{Prop-W}})
		\and
		\inferrule{
			B(\tau) = \flushE(x) \cdot b \\\\ B' = B[\tau \mapsto b]
		}{
			(B, m) \xrightarrow{\varepsilon} (B', m)
		} \ (\target{SP-PropFL}{\textsc{Prop-FL}})
	\end{mathpar}
	\splitline
	\[
		\operatorname{get} (b, m, x) = \left\{ \begin{array}{cc}
			v     & b = b_1 \cdot \writeE (x, v) \cdot b_2 \wedge \writeE (x, \_) \in b_2 \\
			m (x) & \otherwise
		\end{array} \right.
	\]
	\splitline
	\textbf{Failure Transitions:}
	\[
		\inferrule{
		}{
		(B, m) \xrightarrow{\Xi} (\operatorname{reset}_B(B, \Xi), \operatorname{reset}_m(m, \Xi))
		}\quad\text{where}
	\]
	\[
		\operatorname{reset}_B (B, \Xi) = \lambda \tau . \left\{ \begin{array}{cc}
			\varepsilon & \node (\tau) \in \Xi \\
			B (\tau)    & \otherwise
		\end{array} \right.
	\]
	\[
		\operatorname{reset}_m (m, \Xi) = \lambda x . \left\{ \begin{array}{cc}
			0    & \region(x) \in \Xi \land \volatile(\region(x)) \\
			m(x) & \otherwise
		\end{array} \right. \]
	\bottomline
	\caption{Transition rules for the \SP memory subsystem}
	\Description{Transition rules for the \SP memory subsystem}
	\label{fig:sp-rules}
\end{figure*}

CXL supports a mechanism called Global Persistent Flush (GPF), which enables automatic flushing of dirty cache-line on power failure~\cite{CXL40Specification2025}.
Although this solution is not reliable as it does not tolerate other types of system failures,
some existing works rely on GPF or similar mechanisms (e.g. eADR~\cite{gogtePrimerMemoryPersistency2022}) and assume a strict persistency model~\cite{leeVerifyingCrashConsistency2025, shanDistributedSharedPersistent2017}.
Strict Persistency is a model where the persist order of memory operations is the same as the visibility order~\cite{pelleyMemoryPersistency2014}.
It is more intuitive for developers, and thus often utilized by compilers for providing language-level persistency models~\cite{leeVerifyingCrashConsistency2025, kolliLanguagelevelPersistency2017,zhangHybridPersistCompilerSupport2025,bansalStaticPersistCompilerSupport2023,sohCompilerAssistedCrashConsistency2025}.

We can obtain an alternative model with strict persistency semantics, denoted by \SP, by discarding all intermediate buffers (i.e. caches in the case of DSM), so that writes are propagated to the main memory immediately upon leaving the store buffers.
The absence of non-deterministic cache-line write-back ensures reordering of memory stores persistence no longer exists.

Formally, the memory subsystem $\SP$ is defined as an LTS with
$Q = \sbuffer \times \memory$, $Q_0 = \{ (\lambda \tau . \varepsilon, \lambda x. 0) \}$ and $\Sigma = \plabel$.
Its labeled and failure transitions over pairs of the form $(B, m)$ are given in~\Cref{fig:sp-rules}.

\begin{theorem}\label{thm:sp-refines-dsm}
  $\SP \preccurlyeq \DSM$.
\end{theorem}

\begin{proof}
  For each memory configuration $q = (B, m)$ of \SP and $q' = (B', C', m')$ of \DSM, the simulation relation is defined by
  $q \sim q' \Leftrightarrow B = B' \wedge m = m' \wedge \forall \eta. \forall x. C' (\eta) (x) = \bot$.
  The initial states of \DSM and \SP clearly satisfy this relation.
  It can also be easily shown that the simulation relation is preserved upon any system failure.

  For every event label $l \in \labelset $, $q, q' \in Q_{\SP}$ and $q'' \in Q_{\DSM}$,
  assume that $q \xrightarrow{l}_{\SP} q'$ and $q \sim q''$,
  we have $\instrumented{q''} \xrightarrow{l}_{\iDSM} \instrumented{q_i}$ and $\instrumented{q_i} = (\instrumented{B}, \instrumented{C}, \instrumented{m})$.
  If there is $x \in \variables$ and $\eta \in \pnodeset$ such that $\instrumented{C}(\eta)(x) = (v, s)$, then we can add a \persist transition such that $\instrumented{q_i} \xrightarrow{\persist(x, v), s} \instrumented{q'''}$.
  It follows that $q'' \xrightarrow{l}_{\DSM} \xrightarrow{\varepsilon^\ast}_{\DSM} q'''$ for some $q''' \in Q_{\DSM}$ and $q' \sim q'''$.

  It then follows from~\Cref{corollary:forward-simulation} that $\SP \preccurlyeq \DSM$.
\end{proof}

\begin{corollary}
  $\SP \prec \DSM$
\end{corollary}
\begin{proof}
Consider the sequential program $a = x ; b = y ; x = 1 ; y = 1$. It is impossible to observe $\langle a \mapsto 0, b \mapsto 1 \rangle$ under \SP, but this state is reachable under \DSM.
Therefore, we have $\SP \prec \DSM$.
\end{proof}

\end{document}